\documentclass[12pt]{article}

\usepackage[margin=1in]{geometry}
\usepackage[T1]{fontenc}
\usepackage[utf8]{inputenc}
\usepackage{lmodern}
\usepackage{microtype}
\usepackage{setspace}
\usepackage{amsmath,amssymb,amsthm,mathtools,bm}
\usepackage{mathrsfs}
\usepackage{enumitem}
\usepackage{booktabs}
\usepackage{array}
\usepackage{multirow}
\usepackage{hyperref}
\usepackage[nameinlink,noabbrev, capitalize]{cleveref}
\usepackage{graphicx}
\usepackage{xcolor}
\usepackage{caption}
\usepackage{natbib}
\usepackage{tikz}
\usepackage{subcaption}
\usepackage{comment}
\usetikzlibrary{calc, intersections}

\hypersetup{
  colorlinks=true,
  citecolor=blue!60!black,
  linkcolor=blue!60!black,
  urlcolor=blue!60!black
}

\title{Robust Advice from Artificial Intelligence\thanks{We thank Piotr Dworczak, Matthias Fahn, Jie Gong, Enrique Ide, Dominik Karos, Jiangtao Li, Jin Li, Alex Smolin, Udayan Vaidya, Yanhui Wu, our discussant Eduard Talam\'as,
and the participants of several seminars and conferences for their useful comments and suggestions. All mistakes are, of course, our own.}}
\author{Ricardo Alonso\thanks{Department of Management, London School of Economics and CEPR. \emph{e-mail}:
r.alonso@lse.ac.uk.},$~$ Tan Gan\thanks{Department of Management, London School of Economics. \emph{e-mail}:
t.gan2@lse.ac.uk.} $~$ and Ju Hu\thanks{National School of Development, Peking University. \emph{e-mail}:
juhu@nsd.pku.edu.cn.}}
\date{\today}

\newtheorem{proposition}{Proposition}
\newtheorem{lemma}{Lemma}
\newtheorem{corollary}{Corollary}

\theoremstyle{definition}
\newtheorem{definition}{Definition}
\usepackage{accents}
\newcommand{\ubar}[1]{\underaccent{\bar}{#1}}

\newcommand{\R}{\mathbb{R}}
\newcommand{\co}{\mathrm{co}}
\newcommand{\supp}{\mathrm{supp}}
\newcommand{\argmax}{\mathop{\mathrm{arg\,max}}}

\newcommand{\cav}{\mathrm{cav}}
\newcommand{\vlow}{\underline v}
\newcommand{\vhigh}{\overline v}
\newcommand{\D}{\Delta}

\newcommand{\uexpert}{u_\rho}

\usepackage{color}
\usepackage[normalem]{ulem}
\usepackage{cancel}

\begin{document}
\maketitle

\begin{abstract}

We study how privately informed experts use AI advice. We model AI as a certified but under-specified recommender system: a black box with a minimum performance guarantee. Experts maximize worst-case expected payoffs using their private signals and AI advice. We characterize when they ignore AI, combine its advice with their signals, or delegate to it. Recasting this problem as a choice of reliance on AI, we derive optimal robust strategies and identify the best/worst expert matches. Equally-skilled experts can obtain different guaranteed gains from the same AI, so separate human and AI benchmarks need not predict their combined performance.

\medskip{}



\end{abstract}

\newpage

\section{Introduction}

Artificial intelligence is increasingly used to advise experts, and in some cases even to replace them. Radiologists read images with model-generated predictions, lawyers use large language models to summarize records and draft arguments, and loan officers approve loans helped by ML-based fraud detection systems. However, the AI systems deployed by hospitals, law firms or banks offer recommendations with a known performance guarantee rather than a statistical description of their recommendation rule. This poses the following question: how should these professionals combine their own reading with this certified advice when the precise data model generating it remains hidden?

To answer this question, this paper develops a theory of advice-taking by a privately informed decision maker (DM) from a \emph{certified but under-specified} recommender system. This theory is well suited to analyzing human-AI interactions as the mapping from inputs to outputs for the typical AI model is learned through large-scale pre-training, and subsequent adaptations, rather than specified through parametric estimations of a probabilistic data model. Foundation models trained on population data deliver generality but make it difficult for users to know ``how the model works,'' ``when it fails,'' or even its full set of capabilities \citep{BommasaniEtAl2021}.\footnote{More generally, the interpretability literature emphasizes that these models do not provide the kind of transparency that lets a user recover a stable decision rule from first principles \citep{Lipton2018,Rudin2019}.} In practice, then, a user typically observes the model's recommendation but not a meaningful description of the decision rule that generated it.

In our finite state and action model, a DM (she) receives a private signal $s$ about the state of the world $\theta$ and also observes an action recommendation from the AI, $\hat{a}$. She understands the statistical structure $\rho$  of her signal, but she does not know the AI's mapping from states to recommendations; she only knows that the recommendation is conditionally independent of her own signal and, additionally, that the AI offers a ``certified guarantee'' as mechanically selecting $\hat{a}$ guarantees a minimum expected payoff $\ubar{u}$. Facing the AI's under-specified recommendation rule, the DM evaluates its usage conservatively: her \emph{robust decision problem} is to choose a strategy---i.e., a decision rule based on both the outcome of her signal and the recommendation $\hat{a}$---that maximizes her worst-case expected payoff over all AI rules consistent with the AI's guarantee.

That same AI training process motivates our modeling of the AI's ``certificate'' as a minimum utility guarantee rather than a signal structure that is known within some bounds, as in the literature on robust statistical inference.\footnote{See, for example, \cite{Lavine1991Sensitivity,PericchiPerez1994Posterior,Basu1999Posterior,WatsonHolmes2016Approximate,GiacominiKitagawaUhlig2019Estimation}.} Contemporary language and foundation models are trained first on generic objectives---for example next-token prediction---and fine-tuned using demonstrations, rankings, or preference-based reward models intended to improve typical task performance \citep{ChristianoEtAl2017,OuyangEtAl2022,AchiamEtAl2023}. Interpreting such training as yielding a lower bound on expected utility is therefore a natural modeling step: the DM maps published evaluation metrics into her own payoff function and interprets it as a conservative guarantee of what she can achieve when following it.

We first derive thresholds on the AI's guarantee $\ubar{u}$ that bound the different modes of human-AI interaction. To derive these thresholds, we reformulate the robust decision problem as an information design problem where an adversarial designer chooses a Bayes-plausible recommendation, subject to a lower bound on the expected payoff obtained when obeying that recommendation. If $\uexpert$ denotes the DM's standalone payoff when unassisted by the AI, these thresholds are obtained by estimating both the maximum guarantee that the AI can meet while offering information that does not change the DM's decisions---providing the lower threshold $\vlow\leq \uexpert$---and the minimum guarantee supported on interim beliefs where the DM selects a constant action, irrespective of her private information---which is the higher threshold $\vhigh\geq \uexpert$.

 Proposition \ref{prop:ICD} formally characterizes these thresholds which
 partition the AI's guarantee space into three regions. For low guarantees
 (i.e., $\ubar{u}\leq \vlow$) the AI's advice does not improve decision making,
 and the expert should ``\emph{ignore}'' it; for high guarantees ($\ubar{u}\geq
 \vhigh$) certified advice is so valuable that the expert should forego her
 private information and simply ``\emph{delegate}'' to the AI. Only when $\vlow< \ubar{u} < \vhigh$ can both sources of information be
 profitably ``\emph{combined}.'' If this region exists, i.e., if $\vlow <
 \vhigh$, human-AI interaction yields higher value than their standalone
 performance: AI is \emph{complementary}. If, however, $\vlow = \vhigh$, one of
 the sources is redundant---the expert should either ignore or delegate to the
 AI---and AI is \emph{substitutive}.

A strategy tells the DM how to use AI advice, i.e., which action to take given her own signal and the AI's recommendation $\hat{a}$, and induces an expected payoff in every state $w^{\hat{a}}(\theta)$ for each
recommendation $\hat{a}$. While the previous analysis determines the existence of synergies with the AI, it does not describe the DM's optimal strategy. To solve this problem, in
Section \ref{sec:reliance} we introduce the concept of
\emph{affine hedges}: these are payoff vectors that take the form $w^{\hat{a}}(\theta)=\kappa(\theta)+\lambda u(\hat{a},\theta)$, with $\lambda\geq0$.
%A strategy tells the DM which action to take given her own
%signal and the AI's recommendation $\hat{a}$, and, for each
%recommendation $\hat{a}$, induces an expected payoff in every state $w^{\hat{a}}%(\theta)$. It is an \emph{affine hedge}
%when that payoff takes the form $w^{\hat{a}}(\theta)=\kappa(\theta)+\lambda u(\hat{a},\theta)$, with $\lambda\geq 0$. 
We call $\lambda$ the \emph{reliance}, the fraction of the AI's certified
performance that the DM imports into her own payoff, and $\kappa$ the
\emph{baseline}, the recommendation-independent payoff that her expertise
can secure.

Affine hedges have two important properties. First, they are \emph{detail free} in that they can (partially) guard the DM against variations in the actual AI rule without needing to statistically interpret the AI's recommendation as they bound the DM's payoff by $\mathbb{E}[\kappa(\theta)]+\lambda \ubar{u}$. Second, the affine hedge that maximizes this bound provides a solution to the DM's robust decision problem. This allows us to reformulate the DM's problem as an optimal ``reliance'' problem: find what fraction of the AI's promised payoff she should optimally import (``rely on'') into her final payoff---see Proposition \ref{prop:dual}. 
%This reformulation shows that the DM faces a trade-off between ``reliance'' and ``security:'' increasing the weight $\lambda$ on the AI's recommendation also reduces the maximum recommendation-independent payoff she can obtain. 
The optimal reliance $\lambda ^*$ has a clear economic interpretation: it represents the marginal value to the DM of an increase in the AI's guarantee $\ubar{u}$---see Proposition \ref{prop:V_u}. Thus, $\lambda ^*$ provides the rate at which improvements in AI guarantee translate into improvements in human-AI guarantee.

One of our main findings is that \emph{the value of AI depends on the form of expertise}. This is showcased in our running example, in which the DM solves a symmetric classification problem: she must determine which of $N$ potential categories the current problem/task/candidate belongs to, and her private signal singles out one of the categories. For example, a doctor must diagnose an illness and suggest a treatment; a lawyer must identify the applicable law; or a customer-support worker must suggest a solution for the client's problem. We differentiate between two types of experts. For a \emph{prescriptive} expert the signal ``nominates'' a favored category; i.e., one that is more likely to be correct. For a \emph{proscriptive} expert the signal ``vetoes'' a disfavored category; i.e., points out one that is unlikely to be correct.

We show that a prescriptive expert finds AI \emph{substitutive}, while a proscriptive expert finds the same AI \emph{complementary}---see Sections \ref{subsec.pres_v_pro} and \ref{subsec.Pres-v-Pros_Value}. The intuition is that the AI is trained to \emph{perform the task}: in this case, to name the category it judges most likely. A prescriptive expert's signal provides a competing nomination that is hard to compare on a case by case basis. A proscriptive expert's signal is a different instrument: it excludes a category. Exclusion and
nomination are then complementary operations that can be robustly combined by the expert. In fact, we show that a ``\emph{defer-or-veto}'' strategy---so that the DM follows the AI unless overruled by her own signal---is an optimal affine hedge, thus providing a simple, detail-free way of heeding the AI advice. We expand this example in Section \ref{subsec:graded} by allowing the expert to nominate/exclude multiple categories and confirm that, among experts with equal standalone performance, those that exclude fewer categories obtain a larger value from the AI.
%: they rely more on the AI while making their infrequent veto more valuable.

Because the form of expertise shapes complementarities in human--AI interaction, we next identify which expert(s) is the best/worst match for the AI. While the worst match is given by any expert that finds the AI substitutive, we show that \emph{specialized} experts---those that can perfectly identify the state for a fraction of problems they face while obtaining no information for the rest---provide the best match as it is straightforward for them to combine their signal with the AI recommendation---see Proposition \ref{prop:best-expertise}.

A key implication of this ``form determines value'' finding is that experts with the same standalone productivity that consult the same AI may behave completely differently, and, more importantly, obtain different value from the same AI guarantee.  This also has implications for firms in which AI augments human productivity, as the introduction of  AI can create substantial heterogeneity in performance among otherwise similarly skilled experts---i.e., those with similar standalone values.

In Section \ref{sec:extensions} we revisit our key assumptions. We show that allowing for correlation between the DM's signal and the AI recommendation reduces the robust value of AI advice to the point of making AI \emph{substitutive} when arbitrary correlation is allowed---see Proposition \ref{prop:correlated}. We also show that our methodology and insights extend naturally to the case where the AI is certified on a performance metric different from the DM's payoff function---see Proposition \ref{prop:dual-misaligned}---or certified to meet multiple criteria---see Proposition \ref{prop:dual-multicriteria}---although optimal reliances must now be reinterpreted as shadow conversion rates used to translate the AI certificate into units of the DM's payoff.

The rest of the paper is organized as follows. We next review the literature and Section \ref{sec:illustration} provides a stylized example of complementary and substitutive AI. Section \ref{sec:model} sets out the model. Section \ref{sec:value} characterizes the modes of human-AI interaction and Section \ref{sec:reliance} derives optimal robust strategies. Section \ref{sec:Expertise} explores our finding that ``form determines value'' and Section \ref{sec:extensions} revisits some of our key assumptions. We summarize some empirical implications of our model in Section \ref{sec:Applications} and conclude in Section \ref{sec:Conclusion}. All proofs
are relegated to the appendices. 

\paragraph{Literature review}
The paper speaks to four literatures. First, the paper joins a recent theoretical literature on how a decision maker
should use an AI system. \citet{DworczakSmolin2026} study a decision maker receiving a report from an AI adviser that truthfully reports its signal with a known probability and otherwise
sends a message chosen adversarially. Their decision maker
knows the adviser's signal structure and can act on a truthful report directly;
the risk is that the adversarial adviser exploits this by reporting an extreme
belief. The optimal rule guards against this with a trust region: beliefs inside
it are acted on at face value and beliefs outside it are replaced by the nearest
belief on its boundary. Our DM does not know the AI's signal structure, and its
recommendation is an action rather than a belief, so she cannot interpret it in a
Bayesian manner. What she has instead is a certificate that obeying the
recommendation is worth at least $\ubar{u}$. Her robust strategy therefore takes
the form of an exposure rather than an interpretation: a weight on the AI's
certified performance. \citet{FudenbergLiang2026} study a different margin, asking
how informative the inputs given to an AI of uncertain alignment should be; our DM
does not choose the AI's inputs, only how much to rely on its recommendation.
\citet{LiLiLuoZhang2024} show that an uninterpretable AI can be more persuasive and  improve diagnostic accuracy when doctors have career
concerns.  \citet{GaricanoLiWu2026} show that AI narrows the boundaries of
jobs whose tasks can be cheaply unbundled but improves performance inside jobs whose
tasks cannot while \citet{ide2025artificial} show how AI restructures teams among knowledge workers; instead, we take the job as given and ask how the expert should use
the AI's advice.

Second, the paper belongs to the literature on robust design, which
leaves the information structure unspecified and ranks strategies or mechanisms by
their worst-case performance over feasible structures.
\citet{deOliveiraIshiiLin2026} study an agent who understands each of several
sources in isolation but knows nothing about their correlation. Our ambiguity runs
the other way: the DM knows her own signal, takes the AI's recommendation to be
conditionally independent of it, but is uncertain instead about the recommendation
rule---she only knows that it meets a certified payoff floor. That difference is motivated by different economic applications and the resulting implications are also
consequential, since Section~\ref{sec:extensions} shows that
allowing arbitrary correlation here would eliminate complementarity
altogether. 
\citet{DworczakPavan2022} and \citet{HuWeng2021} place robustness on the sender's
side: the sender designs information that performs well against contingencies or
receiver types she cannot pin down. We invert the roles: the receiver, who is uncertain about the AI's rule, is
the one who evaluates conservatively and the
object of ambiguity is the map from states into recommendations rather than what
the receiver privately knows. See also the broader literature on robust design as in
\citep{BergemannMorris2005, Frankel2014,
Carroll2015, Carroll2017, CarrascoEtAl2018,   BrooksDu2021,
BrooksDu2024, HeLi2022, DurandardVaidyaXu25, AlonsoGanHu2026}.

Third, the analysis builds on Bayesian persuasion and information design,
beginning with \citet{KamenicaGentzkow2011} and surveyed by
\citet{BergemannMorris2019} and \citet{Kamenica2019}. We use these tools to
represent the DM's robust problem, interpreting the AI as a sender who chooses a
Bayes-plausible posterior distribution. The novel feature here is that only
a performance guarantee is known, which limits the set of available distributions.

Fourth, the paper contributes to the rapidly growing empirical literature on
human--AI collaboration. In radiology, \citet{AgarwalMoehringRajpurkarSalz2023}
find that AI predictions need not improve average performance when radiologists
possess contextual information unavailable to the model. In customer support,
\citet{BrynjolfssonLiRaymond2025} find that generative AI raises productivity and
disproportionately helps less experienced workers. In professional writing and
consulting, \citet{NoyZhang2023} and \citet{DellAcquaEtAl2026} document large
productivity gains but also a ``jagged frontier'' along which AI can mislead users
on some tasks. In legal services, \citet{ChienKim2024} report substantial
perceived productivity gains among legal-aid professionals using generative tools.
The model in this paper provides a tractable normative language to explain those
findings: whether experts ignore, combine, or delegate depends on the
strength of the guarantee relative to two endogenous thresholds generated by the
expert's own information structure.

\section{An Illustration: Nomination and Veto}\label{sec:illustration}

Consider an engineer who uses an AI system to diagnose a software failure with three equally likely causes, $\theta_0$, $\theta_1$, and $\theta_2$, and who cares only about selecting the correct one. The AI names a cause and is certified to be correct at least $40\%$ of the time, but this certificate is only an average guarantee: it reveals neither which recommendations are reliable nor where the AI's errors occur. The engineer also has information, from tests or from her knowledge of the system, which we assume to be conditionally independent of the AI's recommendation. This information can take one of two forms, ``this is the most likely cause'' or ``this cause is unlikely.'' We call the first form of expertise \emph{prescriptive} and the second \emph{proscriptive}. Although the two forms can be equally valuable to an unassisted engineer, they need not be equally valuable when assisted by AI.

\paragraph{Prescriptive Expertise: Two Competing Nominations.}
Suppose that the engineer's information names the true cause with probability $40\%$ and each of the other two causes with probability $30\%$, so that following her signal yields an accuracy of $40\%$. The AI supplies a second nomination, certified to be as accurate as hers, but because the engineer does not know how the AI generates its recommendations, she cannot combine both nominations in a way that guarantees an accuracy above $40\%$. 

To see this, suppose that the AI is correct $40\%$ of the time whatever the true cause and spreads its errors equally across the other two causes, so that its recommendation is a conditionally independent copy of the engineer's signal and meets the certificate. The engineer cannot improve by switching from her own nomination: when the two nominations agree, her nomination becomes more likely to be correct, and when they disagree, the two nominated causes are equally likely. Hence, even an engineer who knew this recommendation rule could not achieve an accuracy above $40\%$, let alone an engineer who is uncertain about the recommendation system. As we show in Section~\ref{subsec.pres_v_pro}, this logic extends to every level of the certificate: the best accuracy that the prescriptive engineer can guarantee with the AI's assistance---her human-AI guarantee---is the higher of her standalone accuracy and the AI's certified accuracy, so that AI is \emph{substitutive}.

\paragraph{Proscriptive Expertise: A Recommendation and a Veto.}
Suppose instead that the engineer's information flags a cause as unlikely: it mistakenly flags the true cause with probability $20\%$ and correctly flags each of the other two with probability $40\%$, so that selecting an unflagged cause again yields an accuracy of $40\%$. This engineer thus knows which cause to distrust but not which of the remaining two to select. The AI fills precisely this gap: she can follow its recommendation unless it names the flagged cause, in which case she vetoes it and selects one of the two remaining causes with equal probability. Although the veto is fallible, this \emph{defer-or-veto} rule raises the accuracy that the engineer can guarantee without requiring her to know the AI's pattern of errors.

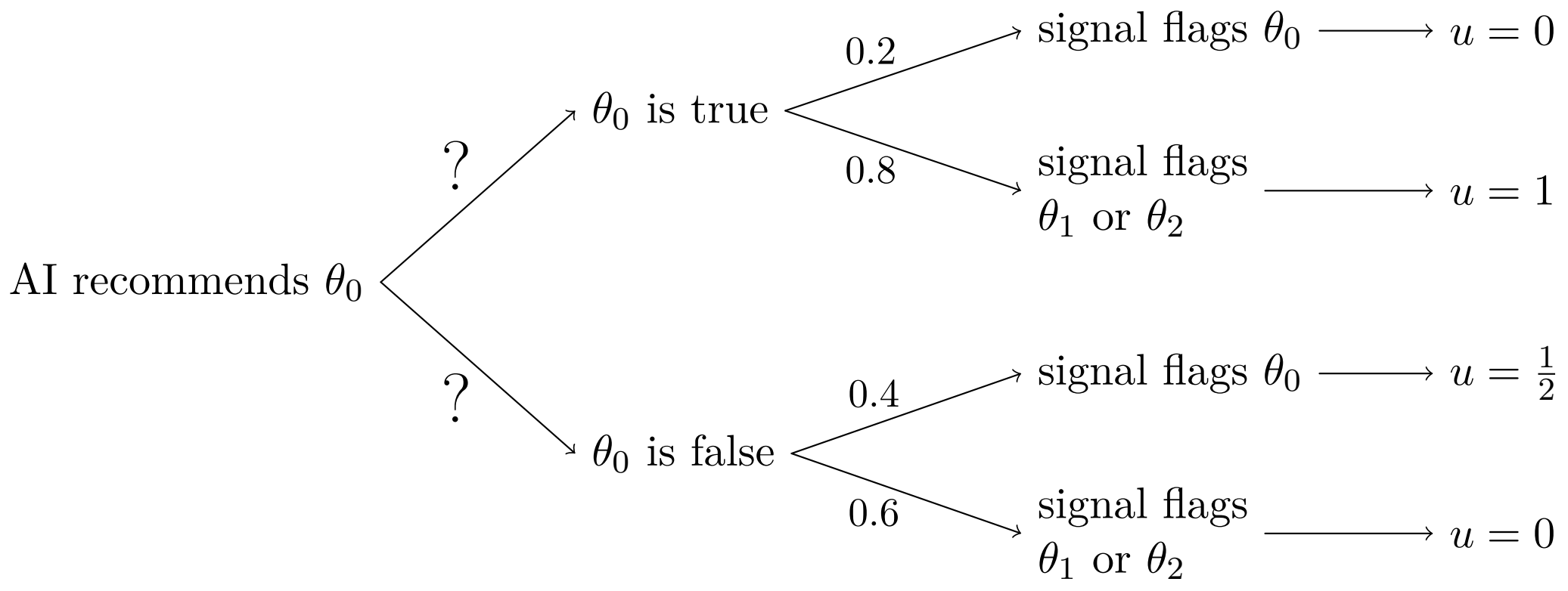
\begin{figure}[t]
\centering

\begin{tikzpicture}[
    line cap=round,
    line join=round,
    every node/.style={font=\small},
    leaf/.style={anchor=west, align=left},
    prob/.style={midway, inner sep=1.5pt, font=\footnotesize},
]
  % Root and the two states; their probabilities depend on the AI's unknown rule.
  \node[anchor=east] (R) at (0,0) {AI recommends $\theta_0$};
  \node[anchor=west] (T) at (1.7, 1.5) {$\theta_0$ is true};
  \node[anchor=west] (F) at (1.7,-1.5) {$\theta_0$ is false};
  \draw[->] (R.east) -- (T.west) node[prob, above left, font=\Large] {?};
  \draw[->] (R.east) -- (F.west) node[prob, below left, font=\Large] {?};
  % The engineer's signal in each state and her payoff under defer-or-veto.
  \node[leaf] (T0)  at (5.6, 2.2) {signal flags $\theta_0$};
  \node[leaf] (T12) at (5.6, 0.8) {signal flags\\ $\theta_1$ or $\theta_2$};
  \node[leaf] (F0)  at (5.6,-0.8) {signal flags $\theta_0$};
  \node[leaf] (F12) at (5.6,-2.2) {signal flags\\ $\theta_1$ or $\theta_2$};
  \draw[->] (T.east) -- (T0.west)  node[prob, above left] {$0.2$};
  \draw[->] (T.east) -- (T12.west) node[prob, below left] {$0.8$};
  \draw[->] (F.east) -- (F0.west)  node[prob, above left] {$0.4$};
  \draw[->] (F.east) -- (F12.west) node[prob, below left] {$0.6$};
  \foreach \n/\y/\u in {T0/2.2/0, T12/0.8/1, F0/-0.8/\tfrac{1}{2}, F12/-2.2/0}{
    \node[anchor=west] (u\n) at (9.2,\y) {$u=\u$};
    \draw[->] (\n.east) -- (u\n.west);
  }
\end{tikzpicture}
\caption{Defer-or-Veto after the AI Recommends $\theta_0$. Question marks denote probabilities that depend on the AI's unknown recommendation rule, and $u$ is the engineer's payoff.}
\label{fig:defer-veto-tree}
\end{figure}

To see why, condition on whether the AI is correct, as Figure~\ref{fig:defer-veto-tree} does for a recommendation of $\theta_0$. If the AI names the true cause, the engineer's signal leaves it unflagged with probability $80\%$, and she succeeds by following it; if the AI names a wrong cause, her signal flags it with probability $40\%$, and she then succeeds with probability one-half by vetoing it. By conditional independence, these success probabilities, $0.8$ after a correct recommendation and $0.4\times\tfrac{1}{2}=0.2$ after a wrong one, hold under every recommendation rule. Symmetry and uniform randomization imply that these payoffs do not depend on which wrong cause the AI names. Her accuracy is therefore an affine function of the AI's accuracy: if the AI is correct with probability $q$, the engineer is correct with probability
\[
  0.8\,q+0.2\,(1-q)=0.2+0.6\,q .
\]
Since every recommendation rule consistent with the certificate has $q\geq 0.4$, the defer-or-veto rule guarantees an accuracy of at least $44\%$, which exceeds both her standalone accuracy and the AI's certified accuracy, so that AI is \emph{complementary}. 

This example illustrates one of our central insights: the form of expertise, and not only its accuracy, determines the value of AI advice. An engineer may recognize an inconsistency in the code without identifying the fault, and such knowledge can filter AI proposals. Evaluating human-AI interaction only
through unassisted success rates misses this complementarity: equally accurate users
can obtain different productivity gains from the same AI.\footnote{This is a point emphasized in \cite{haupt2025ai} when advocating for ``centaur evaluations'' which benchmark AI systems by their performance when used by humans.} The example raises three questions. When does AI complement or substitute for an expert? How do robustly optimal strategies generalize the defer-or-veto rule? And, holding standalone performance fixed, which type of expert is the best match for the AI?

\section{Model}\label{sec:model}

\paragraph{Notation:}
 For any set $D$, let $\mathrm{cl}D$ be its closure; $\mathrm{co}D$ and $\overline{\mathrm{co}}D\equiv\mathrm{cl}(\mathrm{co}D)$  be its convex hull and its closure; $v+D$ and $\lambda D$ be the Minkowski sum $\{v\}+D$ and the dilation of $D$ by $\lambda \in\mathbb{R}$; and $D^{c}$ its complement. For $f: \mathbb{R}^{n} \rightarrow \mathbb{R}$, we let $\mathrm{co} f$ and $\mathrm{cav} f$ be the convex envelope---i.e., the greatest convex minorant---and concave envelope---i.e., the least concave majorant---of $f$. For $W\subset \mathbb{R}^n$, we let $\mathrm{co}_{W} f$ and $\mathrm{cav}_{W} f$ be the convex/concave envelopes when restricted to $\mathrm{co}W$. Finally, we let $\partial f (x)$ denote the subdifferential of $f$ at $x\in \mathbb{R}^{n}$ when $f$ is convex, and its superdifferential when $f$ is concave.

\paragraph{Preferences}
A decision maker (DM, she) faces a decision problem under uncertainty: she chooses action $a\in A$, where $A$ is finite, and obtains payoff $u(a,\theta)\in\R$ with $\theta\in\Theta$, where the state space $\Theta$ is finite and the prior $\pi\in\D(\Theta)$ has full support. We write $u^a\in\R^{|\Theta |}$ for the statewise payoff vector induced by action $a$, and let
\[
W_0\equiv \co\{u^a:a\in A\},
\]
be the set of payoffs attainable when the DM has no information. We define the benchmarks, 
\[
u_0\equiv \max_{a\in A}\sum_{\theta\in\Theta}\pi(\theta)u(a,\theta),
\qquad
u_F\equiv \sum_{\theta\in\Theta}\pi(\theta)\max_{a\in A}u(a,\theta).
\]
Thus, $u_0$ is the DM's maximum expected payoff when uninformed and $u_F$ her expected payoff under full information. We maintain the assumption that $u_0<u_F$.

\paragraph{DM's expertise and AI}
Before acting, the DM observes the realization of a signal $s\in S$, where $S$ is finite, that is generated according to the information structure $\rho:\Theta\to\D(S)$. 

Conditional on the state, the DM also receives a recommendation $\hat a\in A$ from an AI system. The AI uses an unknown recommendation rule $r:\Theta\to\D(A)$, and the DM's signal and AI's  recommendation are conditionally independent given the state.\footnote{We relax this assumption in Section \ref{sec:extensions} where we allow for different levels of correlation between $\hat{a}$ and $s$.}

We view the AI system as a certified but under-specified recommender system: the DM does not know $r$, but she regards the AI's advice as ``certified'' in the sense that mechanically following its recommendation would yield an ex ante expected payoff of at least $\ubar{u}\in[u_0,u_F]$. Let
\[
\mathcal R(\ubar{u})
=
\Bigl\{
r:\Theta\to\D(A):
\sum_{\theta\in\Theta}\sum_{\hat{a}\in A}\pi(\theta)r(\hat{a}\mid\theta)u(\hat{a},\theta)\ge \ubar{u}
\Bigr\}
\]
denote the set of AI rules consistent with that minimum payoff guarantee.

\paragraph{Robust decision problem}
After receiving the AI's recommendation $\hat a$ and observing her signal $s$, the DM selects an action. We posit that, given her uncertainty about the AI's recommendation rule, she adopts a robust approach, combining $\hat a$ and $s$ to maximize her worst-case expected payoff. Blindly following the AI's certified advice always guarantees $\ubar{u}$ while eschewing the AI advice and using her signal yields
\[
\uexpert \equiv \sum_{s \in S} \max_{a \in A} \sum_{\theta \in \Theta}  \pi(\theta) \rho(s\mid\theta) u(a,\theta).
\]
Therefore, her worst-case payoff is bounded below by $\max \{\uexpert, \ubar{u}\}$. In a nutshell, her max-min objective function results from the DM behaving as if the recommendation rule $r$ is chosen from the admissible set $\mathcal{R}(\ubar{u})$ in a way that minimizes her utility.

To analyze how the DM optimally combines $\hat a$ and $s$, it will prove convenient to express decision rules in terms of the statewise payoff vectors they induce. To this end, a (pure) signal-contingent decision rule is a mapping $f:S\to A$ dictating how the DM uses her signal $s$ to select an action $f(s)\in A$---we refer to such $f$ as a decision rule for short. Let $\mathcal F\equiv A^S$ be the set of such rules. For each $f\in\mathcal F$, define the payoff vector $v_f \in \mathbb{R}^{|\Theta|}$ by
\[
v_f(\theta)\equiv \sum_{s\in S}\rho(s\mid\theta)u(f(s),\theta),\qquad \theta\in\Theta.
\]

The set of payoff vectors attainable by randomizing over decision rules is
\[
W_\rho\equiv \co\{v_f:f\in\mathcal F\}\subset\R^{|\Theta |}.
\]
%Because $\mathcal F$ is finite, this is a convex polytope: nonempty, convex and compact. 
For example, we can express $\uexpert$, the DM's expected payoff when she ignores the AI and optimally uses her private signal, as
\[
\uexpert\equiv \max_{w\in W_\rho}\sum_{\theta\in\Theta}\pi(\theta)w(\theta).
\]

A \emph{strategy} for the DM, $\sigma:A\rightarrow \Delta(\mathcal F)$, specifies a (possibly mixed) decision rule to be used for each AI recommendation $\hat a\in
A$. Equivalently, a strategy can be represented as a collection of payoff
vectors $(w^{\hat a})_{\hat a \in A} \in (W_{\rho})^{|A|}$,
where $w^{\hat a} \in W_\rho$ is the statewise payoff vector induced by the DM's
(randomized) decision rule following recommendation $\hat a$. We can then write the DM's ex ante payoff under strategy $(w^{\hat a})_{\hat a \in A} $ and recommendation rule $r$ as 
\[
\sum_{\theta\in\Theta, \hat a \in A} \pi(\theta) r(\hat a | \theta) w^{\hat a}(\theta).
\]
Because the DM is uncertain about $r$ and evaluates strategies robustly, she chooses
$(w^{\hat a})_{\hat a \in A} \in (W_{\rho})^{|A|}$ to maximize her worst-case payoff over $r\in\mathcal
R(\ubar{u})$. Therefore, the \emph{DM's robust decision problem} is
\begin{equation}
V(\ubar{u})
=
\max_{(w^{\hat a})_{\hat a \in A}}\ \min_{r\in\mathcal R(\ubar{u})}
\sum_{\theta\in\Theta, \hat a \in A}\pi(\theta)r(\hat a\mid\theta)w^{\hat a}(\theta).
\label{p:primal}
\end{equation}
The value function $V$ is the expert's maxmin value of accessing the AI's recommendation. Alternatively, we can interpret $V(\ubar{u})$ as the \emph{human-AI guarantee} resulting from the assistance of an AI with guarantee $\ubar{u}$.

 To facilitate a belief-based analysis of this decision problem, we introduce the following value functions. For an interim belief $p\in\D(\Theta)$, define
\begin{align*}
  \varphi_{0}(p)	& \equiv \, \max_{w \in W_0} \, \sum_{\theta \in \Theta} p(\theta)
  w(\theta), \\
  \varphi_{\rho}	(p) & \equiv \, \max_{w \in W_{\rho}} \, \sum_{\theta \in \Theta}
  p(\theta) w(\theta).
\end{align*}
The value function $\varphi_0(p)$ is the DM's maximal expected payoff when she
receives no information as a function of her belief $p$, whereas $\varphi_{\rho}(p)$ is her maximal expected
payoff when she relies only on her signal $s$. In particular, under the prior
$p=\pi$, $\varphi_0(\pi)=u_0$ and $\varphi_{\rho}(\pi)=u_{\rho}$ as defined
previously. Geometrically, $\varphi_0$ and
$\varphi_{\rho}$ are the support functions of the convex sets $W_{0}$ and $W_{\rho}$ and, as upper envelopes of linear functions, are piecewise linear and convex, and, trivially, $\varphi_\rho\ge \varphi_0$ pointwise as $W_0 \subseteq W_\rho $.

\paragraph{An AI-aided classification problem}
To illustrate our methods and results, we will use the following stylized classification problem as a running example. The DM needs to correctly classify a problem/task/candidate in one of $N\geq 3$ mutually exclusive categories, so $A=\Theta$ and $| \Theta |=N$ with $u(a,\theta)=\textbf{1}\{a=\theta\}$, and her signal is given by the symmetric information structure
\[
\rho(s|\theta)\equiv\left\{ \begin{array}{cc}
1-\alpha & if\ s=\theta,\\
\frac{\alpha}{N-1} & if\ s\neq\theta.
\end{array}\right.
\]
This setup admits two different interpretations. The DM is a \emph{prescriptive} expert when $1-\alpha>1/N$, as the signal points out a category that is more likely to be correct. If instead $1-\alpha<1/N$, the DM is a \emph{proscriptive} expert as her signal singles out some category that is more likely to be incorrect and should be avoided. 

\paragraph{Discussion of Assumptions}

We model AI systems as certified but under-specified recommender systems whose advice guarantees a minimum payoff level. This modeling is consistent with how these systems are trained: the mapping from inputs to outputs is learned through large-scale pre-training and subsequent adaptation rather than specified through parametric estimation of a probabilistic data model. Moreover, foundation models are trained first on generic proxy objectives---for example next-token prediction---and fine-tuned using demonstrations, rankings, or preference-based reward models intended to improve performance on specific tasks \citep{ChristianoEtAl2017,OuyangEtAl2022,AchiamEtAl2023}. Interpreting such evidence as a lower bound on the expected utility of decision makers performing those tasks is a natural modeling step.

Nevertheless, in many situations the DM engages with the AI having no prior knowledge of the AI's specific training or of its guarantee. In these cases, continuous evaluation of its performance according to the DM's utility function allows the DM to form a lower bound on the payoff she can obtain when mechanically following its recommendation. Our framework then offers a normative approach to combine the DM's own signal with the AI's recommendation that requires minimum assumptions on the unknown AI system. This sets our approach apart from alternative approaches in the literature on robust statistical inference that posit that the recommendation rule is known with some error---see \citet{WatsonHolmes2016Approximate,GiacominiKitagawaUhlig2019Estimation}.

\section{The Value of Robust Advice from AI} \label{sec:value}

We start by studying when AI advice is valueless, complementary, or substitutive. To this end, we reformulate the robust decision problem \eqref{p:primal} as a constrained persuasion problem.

\subsection{Reformulation as a Bayesian Persuasion Problem}

Because the objective in \eqref{p:primal} is bilinear in $((w^{\hat a})_{\hat a \in A},r)$ and the feasible sets are convex and compact, Sion's minimax theorem allows the order of maximization and minimization to be swapped. Thus, we obtain the equivalent problem
\begin{equation}
   V(\ubar{u}) = \min_{r \in \mathcal{R}(\ubar{u})} \, \max_{(w^{\hat{a}})_{\hat a \in A}} \, \sum_{\theta, \hat{a}} \pi(\theta) r(\hat a | \theta) w^{\hat a}(\theta).
    \label{p:persuasion}
\end{equation}

Problem \eqref{p:persuasion} is a persuasion problem: given a feasible recommendation rule $r\in \mathcal{R}(\ubar{u})$, the DM treats it as an additional conditionally independent information source and selects an optimal recommendation-contingent decision rule $f_{\hat a}$---equivalently, a recommendation-contingent payoff vector $w^{\hat a}$. This is the inner maximization in (\ref{p:persuasion}). The outer
minimization describes the DM's robust interpretation of the AI's advice: the AI is seen as if selecting $r\in \mathcal{R}(\ubar{u})$ to minimize
the DM's ex ante expected payoff, anticipating her optimal response. 

We can further translate \eqref{p:persuasion} into an information design problem in which a designer (the AI system) selects the information revealed to a privately informed receiver (the DM) to minimize her expected utility under the caveat that the AI is adversarial but useful: its recommendation used in isolation is certified to generate a minimum expected payoff $\ubar{u}$. 
%The following lemma formalizes this equivalence by moving from %recommendation rules to Bayes-plausible distributions of posterior beliefs.

\begin{lemma}\label{lem:bp}
For every $\ubar{u}\in[u_0,u_F]$, define
\begin{equation}
B(\ubar{u})=\min_{\mu\in\D(\D(\Theta))} \int \varphi_\rho(p)\,d\mu(p), \text{s.t.} \int p\,d\mu(p)=\pi, \int \varphi_0(p)\,d\mu(p)\ge \ubar{u}.
\label{eq:bp}
\end{equation}
Then, $V(\ubar{u})=B(\ubar{u})$.
\end{lemma}

The second constraint in \eqref{eq:bp} is the payoff-guarantee requirement---so following the AI's recommendation yields at least $\ubar{u}$ to a non-expert DM. There is a difference in interpretation, however, between \eqref{p:persuasion} and \eqref{eq:bp}. In  \eqref{p:persuasion}, the
guarantee is stated in terms of the payoff obtained by
\emph{mechanically following the recommended action}. In \eqref{eq:bp}, the payoff  guarantee is obtained by  \emph{choosing an optimal action at each induced posterior} while foregoing her private information. 
Nevertheless, the equivalence is maintained: any feasible $r\in \mathcal{R}(\ubar{u})$ generates a Bayes-plausible distribution $\mu_r$ that satisfies the payoff guarantee, so $B(\ubar{u})\leq V(\ubar{u})$. Conversely, every feasible distribution $\mu$ for \eqref{eq:bp} can be converted into a feasible recommendation rule $r_\mu \in \mathcal{R}(\ubar{u})$, so $V(\ubar{u})\leq B(\ubar{u})$.\footnote{This can be done by nominating the best action at each belief and pooling all realizations with the same action. Pooling cannot increase the DM's payoff, so the minimum across distributions yields $V(\ubar{u})\leq B(\ubar{u})$.} These two results imply that both \eqref{p:persuasion} and \eqref{eq:bp} are equivalent.

\subsection{"Ignore, Combine, Delegate"}\label{subsec:ICD}

For each signal-contingent rule $f\in\mathcal F$, let
\[
\D_f\equiv \Bigl\{p\in\D(\Theta):
\sum_\theta p(\theta)v_f(\theta)\ge \sum_\theta p(\theta)v_{f'}(\theta)\ \text{for all } f'\in\mathcal F
\Bigr\},
\]
be the set of interim beliefs under which $f$ is optimal. For instance, if $ p \in \Delta_a$ then the DM always selects action $a$ regardless of the realization of her signal.

When is AI advice valueless? when is the DM's expertise redundant? Considering the first question, an additional source of information that does not change the DM's decisions cannot improve her expected utility. Translated to our belief-based representation, this means that any source of information leading to interim beliefs in $\Delta_{f}$ cannot generate any value for a DM that follows $f$ under her prior. Thus, define the ``\emph{no-rule-switch}'' region $L$ as the set of beliefs at which \emph{every} rule that is optimal at the prior remains optimal, i.e.,
\[
L\equiv \bigcap_{f:\,\pi\in\D_f}\D_f.
\]

Considering the second question, let $H$ be the set of beliefs where a constant decision rule is optimal for the DM,\footnote{The set $H$ is nonempty because it contains all degenerate posteriors. In fact, we have $H= \{p\in\D(\Theta):\varphi_\rho(p)=\varphi_0(p)\}$ so private information has no value at any $p \in H$. }
\[
H\equiv \cup_{a\in A} \Delta_{a} .
\]

The following proposition uses these two sets and Lemma \ref{lem:bp} to characterize when the DM does not benefit from the AI's recommendation, and when her expertise is redundant.

\begin{proposition}[``Ignore, Combine, Delegate'']\label{prop:ICD}
Define 
\begin{align}
\vlow &\equiv \cav_L\varphi_0 (\pi),\label{v_L}\\
\vhigh & \equiv \mathrm{co}_H \varphi_0 (\pi). \label{v_H}
\end{align}
where $\cav_L\varphi_0$ denotes the concavification of $\varphi_0$ restricted to the domain $L$, and $\mathrm{co}_H \varphi_0 (\pi)$ is the convexification of $\varphi_0$ restricted to the domain $H$. Then, the DM optimally
\begin{enumerate}[label=(\roman*)]
\item \label{I} ignores the AI advice if $\ubar{u} \leq \vlow$,
\item \label{C} combines both signals if $\vlow < \ubar{u} < \vhigh$, 
\item \label{D} and delegates to the AI if $\vhigh \leq \ubar{u}$.
\end{enumerate}

\end{proposition}

Part \ref{I} shows that AI advice is valueless---in the sense that $V(\ubar{u})=\uexpert$---if and only if $\ubar{u} \leq \vlow$, where $\vlow=\cav_L\varphi_0 (\pi)$ is the highest payoff guarantee that the AI can meet while keeping all induced beliefs in the ``no-rule-switch'' region $L$. Below that point, the AI can satisfy its guarantee while never causing the DM to revise how she uses her signal. If instead $\ubar{u}>\vlow$, meeting the guarantee necessarily induces some belief(s) outside $L$, where a rule-switch occurs, yielding a strict improvement. An important requirement when computing $\vlow$ is that the supporting beliefs must all be in the intersection $L\equiv \bigcap_{f:\,\pi\in\D_f}\D_f$. This is intuitive: while all optimal decision rules under the prior yield the same expected payoff, different information may lead to a rule-switch for some but not for others. Therefore, to keep the AI valueless, the AI signal should yield no gain for \emph{all} prior-optimal decision rules. 

Part \ref{D} together with \eqref{v_H} shows that the DM is willing to always follow the AI's recommendation (``delegate to the AI'')---implying that $V(\ubar{u})=\ubar{u}$---only if it leads to interim beliefs in $H$ so that she optimally foregoes her private information. The minimum expected payoff achieved with a recommendation supported on beliefs in $H$ is precisely
\begin{align*}
\vhigh \equiv & \min_{\mu\in\D(\D(\Theta))} \int \varphi_0(p)\,d\mu(p) \quad\text{subject to}\quad \int p\,d\mu(p)=\pi, \ \supp\mu\subseteq H, 
\end{align*}

which equals $\mathrm{co}_H \varphi_0 (\pi)$.\footnote{Since $\varphi_\rho$ is convex and equals $\varphi_0$ on $H$, we must have $\uexpert\le \vhigh\le u_F$.} Therefore, a robust approach requires the DM to delegate to the AI only if its payoff guarantee is at least $\vhigh$. 

In summary, the proposition partitions the guarantee space into three economically distinct regions. First, if $\ubar{u}\le \vlow$, the DM should \emph{ignore the AI}, as it can satisfy its guarantee without inducing any change in the DM's signal-contingent decision rule. Second, if $\vlow<\ubar{u}<\vhigh$ the DM should strategically \emph{combine both signals} as AI's useful advice is improved when used in tandem with the DM's contextual or local information. Third, if $\ubar{u}\ge \vhigh$ the DM should \emph{delegate} to the AI as the strong payoff guarantee makes mechanical reliance robustly optimal.

\subsection{When is AI complementary and when is it substitutive?}

A key policy question is whether experts can judiciously combine their expertise with AI's advice, or, conversely, whether one of the sources of information becomes redundant. To capture this idea, we introduce the following definition.

\begin{definition}
AI is \emph{complementary} if for some $\ubar{u}$ we have $V(\ubar{u})>\max \{ u_{\rho},\ubar{u} \}$; otherwise, AI is \emph{substitutive}.
\end{definition}

AI is complementary if there is some performance guarantee $\ubar{u}$ for which the worst-case combination of both signals strictly outperforms their respective standalone use.
%We can use Proposition \ref{prop:ICD} to elucidate when AI is complementary and when it is %substitutive.

\begin{proposition}\label{prop:comp-sub}

We have $V(\ubar{u})>\max \{ u_{\rho},\ubar{u} \}$ if and only if $\ubar{u}\in(\vlow,\vhigh)$. The following are equivalent conditions for substitutive AI.
\begin{enumerate}[label=(\roman*)]
    \item\label{itm:eq_thresholds} $\vlow=\vhigh$;
 \item\label{itm:novalueatu_rho} $V(\uexpert)=\uexpert$; and
 \item\label{itm:priorgeometry} $\pi\in\mathrm{co}(L\cap H)$.

\end{enumerate}
\end{proposition}

Proposition \ref{prop:ICD} shows that if both thresholds coincide, the ``combine'' region disappears and the DM either ignores the AI or delegates to the AI. Therefore, AI is substitutive in this case. Condition \ref{itm:novalueatu_rho} provides a simple test. Since $\vlow\leq \uexpert \leq \vhigh$, if $\vlow=\vhigh$ then the AI cannot be valuable when its guarantee does not exceed the benchmark $\uexpert$. This proposition establishes that the converse is also true: if the AI offers no improvement at the benchmark $u_\rho$, then the DM cannot robustly combine both pieces of advice. Condition \ref{itm:priorgeometry} explains the logic behind this statement: if $\pi \in
\mathrm{co}(L \cap H)$, then the AI can construct a signal supported on the intersection of $L$
and $H$. Because these beliefs are in $L$, the DM's payoff from such signal creates a lower bound for $\ubar{v}$;  as the beliefs are also in $H$, the same payoff creates an upper bound for $\bar{v}$. Since $\ubar{v} \leq \bar{v}$ by definition, this forces $\ubar{v} = \bar{v}$. 

\subsection{Prescriptive vs Proscriptive Experts}\label{subsec.pres_v_pro}

To showcase our methodology, we study the classification problem introduced in Section \ref{sec:model}. 

\begin{figure}[t]
\centering

% ============================================================
% (a)
% ============================================================
\begin{subfigure}[t]{0.32\textwidth}
\centering
\resizebox{\linewidth}{!}{%
\begin{tikzpicture}[
    x=.85cm,y=.85cm,
    line cap=round,
    line join=round,
    every node/.style={font=\scriptsize},
    tri/.style={black,line width=.8pt},
    orange boundary/.style={orange!85!black,line width=1.1pt},
    scale = 1.2
]

\coordinate (A) at (0,0);
\coordinate (B) at (4.2,0);
\coordinate (C) at (2.1,3.64);

\coordinate (P) at (2.1,1.28);
\coordinate (L) at ($(A)!0.51!(C)$);
\coordinate (R) at ($(B)!0.51!(C)$);
\coordinate (D) at (2.1,0);

\draw[tri] (A)--(B)--(C)--cycle;

\draw[orange boundary] (L)--(P)--(R);
\draw[orange boundary] (P)--(D);

\fill[black] (P) circle (1.2pt);

\node[left=2pt]  at (A) {$\theta_0$};
\node[right=2pt] at (B) {$\theta_1$};
\node[above=2pt] at (C) {$\theta_2$};

\node[anchor=west] at ($(P)+(0.06,-0.14)$) {$\pi$};

\node at (2.10,2.25) {$a^*=\theta_2$};
\node at (1.18,0.60) {$a^*=\theta_0$};
\node at (3.12,0.60) {$a^*=\theta_1$};

\end{tikzpicture}
}
\caption{$a^*(p)$}
\label{fig:prescriptive_a}
\end{subfigure}
\hfill
% ============================================================
% (b)
% ============================================================
\begin{subfigure}[t]{0.32\textwidth}
\centering
\resizebox{\linewidth}{!}{%
\begin{tikzpicture}[
    x=.85cm,y=.85cm,
    line cap=round,
    line join=round,
    every node/.style={font=\scriptsize},
    tri/.style={black,line width=.8pt},
    aux/.style={black!50,line width=.28pt},
    boundary/.style={blue!35!black,line width=.9pt},
    scale=1.2
]

\coordinate (A) at (0,0);
\coordinate (B) at (4.2,0);
\coordinate (C) at (2.1,3.64);

% ------------------------------------------------------------
% Endpoints of the SIX auxiliary lines.
%
% Each auxiliary line starts at a vertex and ends on the
% opposite side of the simplex.
% ------------------------------------------------------------

% On the left side AC
\coordinate (L0) at ($(A)!0.30!(C)$);
\coordinate (L2) at ($(A)!0.70!(C)$);

% On the right side BC
\coordinate (R1) at ($(B)!0.30!(C)$);
\coordinate (R2) at ($(B)!0.70!(C)$);

% On the base AB
\coordinate (D0) at ($(A)!0.30!(B)$);
\coordinate (D1) at ($(A)!0.70!(B)$);

% ------------------------------------------------------------
% The six vertex-generated lines
% ------------------------------------------------------------

% These two generate Delta_{theta_0}
\path[name path=Aone] (B)--(L0);
\path[name path=Atwo] (C)--(D0);

% These two generate Delta_{theta_1}
\path[name path=Bone] (A)--(R1);
\path[name path=Btwo] (C)--(D1);

% These two generate Delta_{theta_2}
\path[name path=Cone] (A)--(R2);
\path[name path=Ctwo] (B)--(L2);

% ------------------------------------------------------------
% e_i are GENERATED as intersections
% ------------------------------------------------------------
\path[name intersections={of=Aone and Atwo, by=E0}];
\path[name intersections={of=Bone and Btwo, by=E1}];
\path[name intersections={of=Cone and Ctwo, by=E2}];

% ------------------------------------------------------------
% First draw ALL SIX auxiliary lines.
% Their portions inside the gray regions will subsequently
% be covered by the gray fill.
% ------------------------------------------------------------
\draw[aux] (B)--(L0);
\draw[aux] (C)--(D0);

\draw[aux] (A)--(R1);
\draw[aux] (C)--(D1);

\draw[aux] (A)--(R2);
\draw[aux] (B)--(L2);

% ------------------------------------------------------------
% Gray regions GENERATED by the line intersections
% ------------------------------------------------------------
\fill[black!12]
    (A)--(D0)--(E0)--(L0)--cycle;

\fill[black!12]
    (B)--(D1)--(E1)--(R1)--cycle;

\fill[black!12]
    (C)--(L2)--(E2)--(R2)--cycle;

% Outer simplex
\draw[tri] (A)--(B)--(C)--cycle;

% Dark boundaries of the three gray regions
\draw[boundary]
    (A)--(D0)--(E0)--(L0)--cycle;

\draw[boundary]
    (B)--(D1)--(E1)--(R1)--cycle;

\draw[boundary]
    (C)--(L2)--(E2)--(R2)--cycle;

% Prior
\coordinate (P) at (2.10,1.08);
\fill[blue!40!black] (P) circle (1.3pt);

% Labels
\node[left=2pt]  at (A) {$\theta_0$};
\node[right=2pt] at (B) {$\theta_1$};
\node[above=2pt] at (C) {$\theta_2$};

\node at (0.76,0.46) {$\Delta_{\theta_0}$};
\node at (3.44,0.46) {$\Delta_{\theta_1}$};
\node at (2.10,2.62) {$\Delta_{\theta_2}$};

\node[xshift = -6, yshift=-2] at (E0) {$e_0$};
\node[xshift = 6, yshift=-3] at (E1) {$e_1$};
\node[below=1pt] at (E2) {$e_2$};

\node[anchor=west] at ($(P)+(0.07,-0.12)$) {$\pi$};

\end{tikzpicture}
}
\caption{set $H$}
\label{fig:prescriptive_H}
\end{subfigure}
\hfill
% ============================================================
% (c)
% ============================================================
\begin{subfigure}[t]{0.32\textwidth}
\centering
\resizebox{\linewidth}{!}{%
\begin{tikzpicture}[
    x=.85cm,y=.85cm,
    line cap=round,
    line join=round,
    every node/.style={font=\scriptsize},
    tri/.style={black,line width=.8pt},
    aux/.style={black!50,line width=.28pt},
    boundary/.style={blue!35!black,line width=.9pt},
    scale=1.2
]

\coordinate (A) at (0,0);
\coordinate (B) at (4.2,0);
\coordinate (C) at (2.1,3.64);

% Same six endpoints as in panel (b)
\coordinate (L0) at ($(A)!0.30!(C)$);
\coordinate (L2) at ($(A)!0.70!(C)$);

\coordinate (R1) at ($(B)!0.30!(C)$);
\coordinate (R2) at ($(B)!0.70!(C)$);

\coordinate (D0) at ($(A)!0.30!(B)$);
\coordinate (D1) at ($(A)!0.70!(B)$);

% Same six lines
\path[name path=Aone] (B)--(L0);
\path[name path=Atwo] (C)--(D0);

\path[name path=Bone] (A)--(R1);
\path[name path=Btwo] (C)--(D1);

\path[name path=Cone] (A)--(R2);
\path[name path=Ctwo] (B)--(L2);

% The three e_i
\path[name intersections={of=Aone and Atwo, by=E0}];
\path[name intersections={of=Bone and Btwo, by=E1}];
\path[name intersections={of=Cone and Ctwo, by=E2}];

% The other three vertices of the central hexagon
\path[name intersections={of=Aone and Bone, by=X01}];
\path[name intersections={of=Btwo and Ctwo, by=X12}];
\path[name intersections={of=Cone and Atwo, by=X20}];

% Draw all six vertex-generated lines
\draw[aux] (B)--(L0);
\draw[aux] (C)--(D0);

\draw[aux] (A)--(R1);
\draw[aux] (C)--(D1);

\draw[aux] (A)--(R2);
\draw[aux] (B)--(L2);

% ------------------------------------------------------------
% Central region.
%
% It is now generated ENTIRELY by intersections of the same
% six auxiliary lines.  No vertex of this polygon is chosen
% independently.
% ------------------------------------------------------------
\fill[orange!55]
    (E0)--(X01)--(E1)--(X12)--(E2)--(X20)--cycle;

\draw[boundary]
    (E0)--(X01)--(E1)--(X12)--(E2)--(X20)--cycle;

% Outer simplex
\draw[tri] (A)--(B)--(C)--cycle;

% Labels
\node[left=2pt]  at (A) {$\theta_0$};
\node[right=2pt] at (B) {$\theta_1$};
\node[above=2pt] at (C) {$\theta_2$};

\node[xshift = -6, yshift=-2] at (E0) {$e_0$};
\node[xshift = 6, yshift=-3] at (E1) {$e_1$};
\node[below=1pt] at (E2) {$e_2$};

\node at (2.10,1.17) {$\Delta_{f^*}$};

\end{tikzpicture}
}
\caption{set $\Delta_{f^*}$}
\label{fig:prescriptive_Deltaf}
\end{subfigure}

\caption{Classification under a Prescriptive Expert}
\label{fig:prescriptive}
\end{figure}
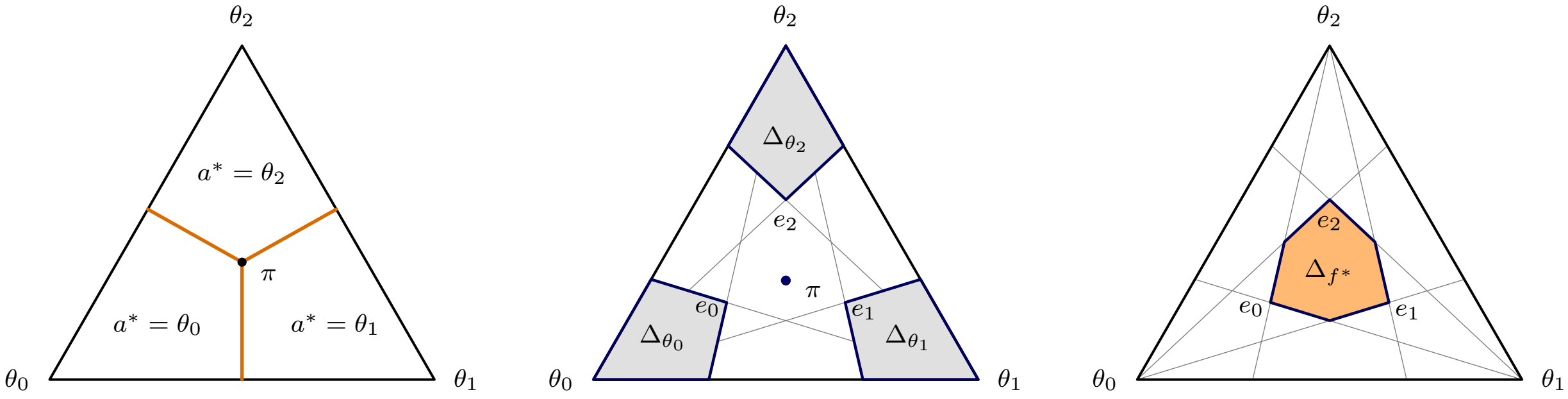

\paragraph{AI is substitutive for a prescriptive expert}
Suppose that $1-\alpha>1/N$ so the expert is prescriptive: the signal $s=\theta$ is a strong indication that the state is $\theta$. Figure \ref{fig:prescriptive_a} shows the optimal actions as a function of the DM's posterior when there are three different classes, and Figure \ref{fig:prescriptive_H} depicts the sets $\Delta_\theta$. 
\begin{comment}
    how will the DM classify the problem after signal $s$?
The DM selects $a^{\ast}(s;\pi)=\theta$ iff
\begin{enumerate}
\item Her private signal recommends it---i.e., $s=\theta$---and
$(1-\alpha)\pi(\theta)\ge\frac{\alpha}{N-1}\pi(\theta^{\prime})$ for  $\theta^{\prime}\neq\theta$
\item Her private signal does not recommend it---i.e., $s=\theta^{\prime}\neq\theta$---but
$\frac{\alpha}{N-1}\pi(\theta)\ge(1-\alpha)\pi(\theta^{\prime})$
and $\frac{\alpha}{N-1}\pi(\theta)\ge\frac{\alpha}{N-1}\pi(\theta^{\prime\prime})$
for $\theta^{\prime\prime}\neq\theta^{\prime}$.
\end{enumerate}

Figure \ref{fig:prescriptive_a} shows the different decision rules as a function of the DM's posterior belief. 
\end{comment}
We have $p\in \Delta_{\theta}$
if and only if the DM assigns at least as high probability
to $\theta$ when her signal recommends any other state, i.e., for
every $\theta^{\prime}\neq\theta$, 
\[
\frac{\alpha}{N-1}p(\theta)\geq(1-\alpha)p(\theta^{\prime}).
\]
Defining $\gamma\equiv\frac{(1-\alpha)(N-1)}{\alpha} > 1$, 
%(with $\gamma\equiv\infty$ if $\alpha=0$), 
we have 
$\Delta_{\theta}=\{p:p(\theta)\geq\gamma\max_{\theta^{\prime}\neq\theta}p(\theta^{\prime})\}$
and $H=\cup_{\theta \in \Theta} \Delta_{\theta}.$ 
Of interest is the belief $e_{\theta}\in \Delta_{\theta}$ that is closest to the uniform belief $p(\theta)=1/N$:\footnote{Formally, $e_\theta(\theta)=\frac{\gamma}{N-1+\gamma} = 1-\alpha$ and $e_\theta(\theta^\prime)=\frac{1}{N-1+\gamma}=\frac{\alpha}{N-1}$
for $\theta^{\prime}\neq\theta$.} when the prior is uniform$, \pi(\theta)=1/N$, the minimum utility achieved by the DM in $\Delta_{\theta}$ is $1-\alpha$, so $\vhigh = 1-\alpha$. Figure \ref{fig:prescriptive_H} depicts the set $H$, depicting the beliefs $e_{\theta}$ that support the value $\vhigh$.

%\begin{figure}\label{fig:prescriptive}
%\includegraphics[scale=0.65]{\string"CH graphs (baseline)\string".pdf}
%\caption{Classification under a Prescriptive Expert: (a) $a^{*}(p);$ (b) set $H$;
%(c) set $\Delta_{f^*}$}
%\end{figure}

When the prior is uniform, the DM optimally follows its private signal---i.e., sets $f^*(s)=s$. Therefore $L=\Delta_{f^*}$, where $\Delta_{f^*}$ are the interim beliefs that are not high enough to overturn the private signal, i.e., 
\[
 \Delta_{f^*}=\cap_{\theta,\theta^{\prime},\theta\neq\theta^{\prime}}\{p(\theta)\leq\gamma p(\theta^{\prime})\}=\{p:\max_{\theta,\theta^{\prime}}\frac{p(\theta)}{p(\theta^{\prime})}\leq\gamma\}.
\]
Figure \ref{fig:prescriptive_Deltaf} depicts the set $\Delta_{f^*}$. Critically, $e_{\theta}$ satisfies
$e_{\theta}\in\Delta_{f^{*}}$. Therefore Proposition \ref{prop:comp-sub}.\ref{itm:priorgeometry} holds and $\vlow=\vhigh$: the prescriptive expert finds \emph{AI substitutive}. The intuition is that the DM faces \emph{two competing nominations} as the AI's recommendation performs the same role as her own signal, i.e., to single out a favored category. In this case there is no intermediate region as any guarantee $\ubar{u}<u_\rho=1-\alpha$ can be satisfied with a recommendation in the ``no-rule-switch'' region $\Delta_{f^{*}}$, and any $\ubar{u}>u_\rho$ can be satisfied with recommendations in $H$ so that the DM's expertise is redundant. Therefore, she optimally either ignores the AI or delegates to it.

\begin{figure}[t]
\centering

% ============================================================
% (a)  optimal decision rules
% ============================================================
\begin{subfigure}[t]{0.48\textwidth}
\centering
\begin{tikzpicture}[
    x=.85cm,y=.85cm,
    line cap=round,
    line join=round,
    every node/.style={font=\scriptsize},
    tri/.style={black,line width=.8pt},
    median/.style={orange!85!black,line width=1.1pt},
    boundary/.style={blue!35!black,line width=.9pt},
    scale=1.5
]

\coordinate (A) at (0,0);
\coordinate (B) at (4.2,0);
\coordinate (C) at (2.1,3.64);

% points where p_a = gamma' p_b meets the boundary (gamma' = 7/3 here)
\coordinate (L0) at ($(A)!0.30!(C)$);
\coordinate (L2) at ($(A)!0.70!(C)$);
\coordinate (R1) at ($(B)!0.30!(C)$);
\coordinate (R2) at ($(B)!0.70!(C)$);
\coordinate (D0) at ($(A)!0.30!(B)$);
\coordinate (D1) at ($(A)!0.70!(B)$);

% side midpoints and the uniform prior
\coordinate (M01) at ($(A)!0.5!(B)$);
\coordinate (M02) at ($(A)!0.5!(C)$);
\coordinate (M12) at ($(B)!0.5!(C)$);
\coordinate (P)   at (barycentric cs:A=1,B=1,C=1);

% inner vertices of the three constant-rule cells
\coordinate (E0) at (barycentric cs:A=7,B=3,C=3);
\coordinate (E1) at (barycentric cs:A=3,B=7,C=3);
\coordinate (E2) at (barycentric cs:A=3,B=3,C=7);

% the three cells on which a constant rule is optimal
\fill[black!12] (A)--(D0)--(E0)--(L0)--cycle;
\fill[black!12] (B)--(D1)--(E1)--(R1)--cycle;
\fill[black!12] (C)--(L2)--(E2)--(R2)--cycle;

% the three loci p_i = p_j; all three pass through the uniform prior
\draw[median] (E0)--(M12);
\draw[median] (E1)--(M02);
\draw[median] (E2)--(M01);

\draw[boundary] (A)--(D0)--(E0)--(L0)--cycle;
\draw[boundary] (B)--(D1)--(E1)--(R1)--cycle;
\draw[boundary] (C)--(L2)--(E2)--(R2)--cycle;

\draw[tri] (A)--(B)--(C)--cycle;

\fill[blue!40!black] (P) circle (1.3pt);

\node[left=2pt]  at (A) {$\theta_0$};
\node[right=2pt] at (B) {$\theta_1$};
\node[above=2pt] at (C) {$\theta_2$};

\node at (barycentric cs:A=0.820,B=0.090,C=0.090) {$f\equiv\theta_0$};
\node at (barycentric cs:A=0.090,B=0.820,C=0.090) {$f\equiv\theta_1$};
\node at (barycentric cs:A=0.090,B=0.090,C=0.820) {$f\equiv\theta_2$};

% the beliefs that generate H, and with it the upper threshold
\fill[blue!35!black] (E0) circle (1.0pt);
\fill[blue!35!black] (E1) circle (1.0pt);
\fill[blue!35!black] (E2) circle (1.0pt);
\node at (barycentric cs:A=0.62,B=0.19,C=0.19) {$\tilde e_0$};
\node at (barycentric cs:A=0.19,B=0.62,C=0.19) {$\tilde e_1$};
\node at (barycentric cs:A=0.19,B=0.19,C=0.62) {$\tilde e_2$};

\node at (barycentric cs:A=0.56,B=0.32,C=0.12) {$f_{01}$};
\node at (barycentric cs:A=0.32,B=0.56,C=0.12) {$f_{10}$};
\node at (barycentric cs:A=0.12,B=0.56,C=0.32) {$f_{12}$};
\node at (barycentric cs:A=0.12,B=0.32,C=0.56) {$f_{21}$};
\node at (barycentric cs:A=0.32,B=0.12,C=0.56) {$f_{20}$};
\node at (barycentric cs:A=0.56,B=0.12,C=0.32) {$f_{02}$};

\end{tikzpicture}
\caption{optimal rules $f^{*}(p)$}
\label{fig:proscriptive_f}
\end{subfigure}
\hfill
% ============================================================
% (b)  the no-rule-switch region L
% ============================================================
\begin{subfigure}[t]{0.48\textwidth}
\centering
\begin{tikzpicture}[
    x=.85cm,y=.85cm,
    line cap=round,
    line join=round,
    every node/.style={font=\scriptsize},
    tri/.style={black,line width=.8pt},
    aux/.style={black!50,line width=.28pt},
    obound/.style={orange!85!black,line width=1.0pt},
    bbound/.style={blue!45!black,line width=1.0pt},
    scale=1.5
]

\coordinate (A) at (0,0);
\coordinate (B) at (4.2,0);
\coordinate (C) at (2.1,3.64);

\coordinate (L0) at ($(A)!0.30!(C)$);
\coordinate (L2) at ($(A)!0.70!(C)$);
\coordinate (R1) at ($(B)!0.30!(C)$);
\coordinate (R2) at ($(B)!0.70!(C)$);
\coordinate (D0) at ($(A)!0.30!(B)$);
\coordinate (D1) at ($(A)!0.70!(B)$);

\coordinate (M01) at ($(A)!0.5!(B)$);
\coordinate (M02) at ($(A)!0.5!(C)$);
\coordinate (M12) at ($(B)!0.5!(C)$);
\coordinate (P)   at (barycentric cs:A=1,B=1,C=1);

\coordinate (E0) at (barycentric cs:A=7,B=3,C=3);
\coordinate (E1) at (barycentric cs:A=3,B=7,C=3);
\coordinate (E2) at (barycentric cs:A=3,B=3,C=7);

% two of the cells on which a rule optimal at the prior remains optimal
\fill[orange!45] (P)--(M01)--(D0)--(E0)--cycle;
\fill[blue!22]   (P)--(M12)--(R2)--(E2)--cycle;

% the remaining cell boundaries, kept faint
\draw[aux] (D0)--(E0)--(L0);
\draw[aux] (D1)--(E1)--(R1);
\draw[aux] (L2)--(E2)--(R2);
\draw[aux] (E0)--(M12);
\draw[aux] (E1)--(M02);
\draw[aux] (E2)--(M01);

\draw[obound] (P)--(M01)--(D0)--(E0)--cycle;
\draw[bbound] (P)--(M12)--(R2)--(E2)--cycle;

\draw[tri] (A)--(B)--(C)--cycle;

\fill[black] (P) circle (1.5pt);

\node[left=2pt]  at (A) {$\theta_0$};
\node[right=2pt] at (B) {$\theta_1$};
\node[above=2pt] at (C) {$\theta_2$};

\node at (barycentric cs:A=0.56,B=0.37,C=0.12) {$\Delta_{f_{01}}$};
\node at (barycentric cs:A=0.12,B=0.37,C=0.56) {$\Delta_{f_{21}}$};

\node[anchor=east,fill=white,inner sep=1pt] at ($(P)+(-0.13,0.13)$) {$\pi$};

\node[anchor=west,fill=white,inner sep=1pt] at ($(P)+(0.13,-0.13)$) {$L$};

\end{tikzpicture}
\caption{set $L$}
\label{fig:proscriptive_L}
\end{subfigure}

\caption{Classification under a Proscriptive Expert. }
\label{fig:proscriptive}
\end{figure}
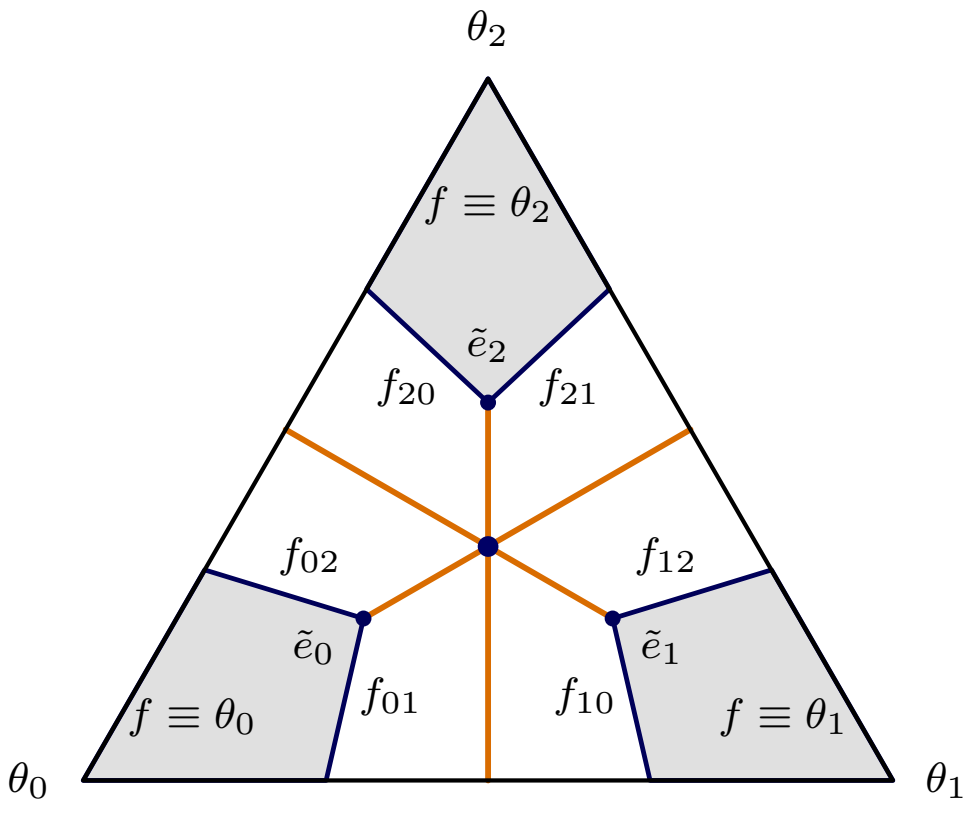
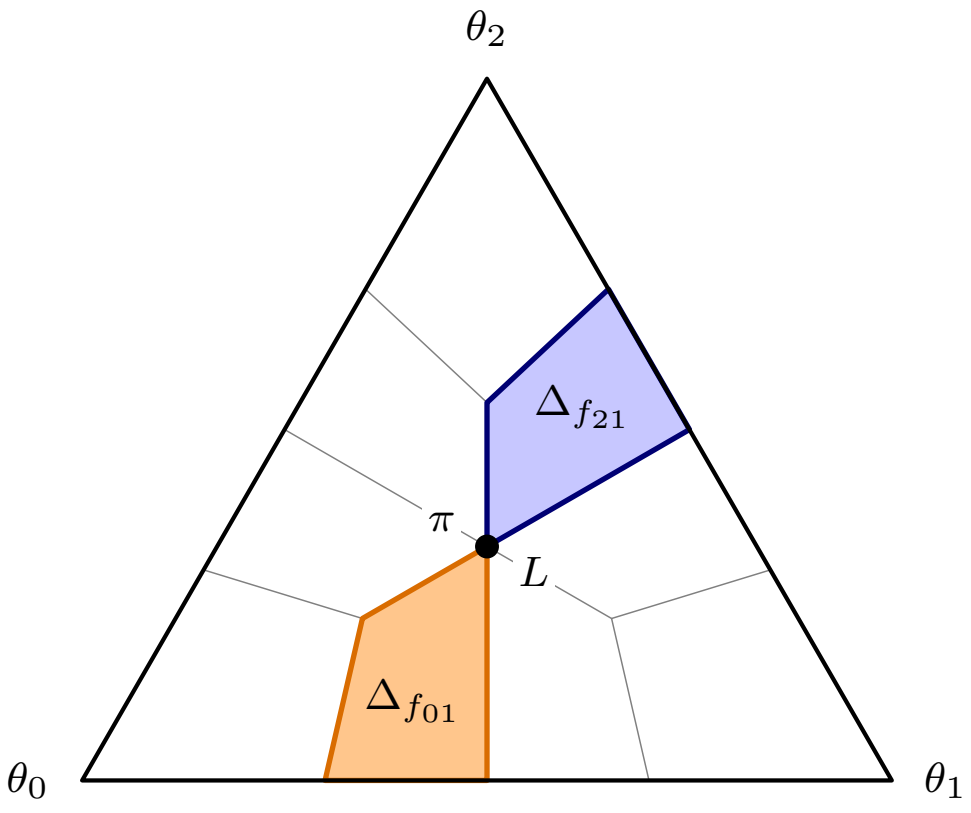

\paragraph{AI is complementary for a proscriptive expert}
Suppose instead that $1-\alpha<1/N$, so that the expert is proscriptive: $s=\theta$ now points to a category ``to be avoided.''
\begin{comment}
 Given prior $\pi$, how will the DM classify the problem after signal $s$? The
DM selects $a^{\ast}(s;\pi)=\theta$ iff
\begin{enumerate}
\item Her private signal does not single it out---i.e., $s=\theta^{\prime}\neq\theta$---and
it has the highest prior among $\theta^{\prime\prime}\neq\theta^{\prime}$
that is $\pi(\theta)\ge\pi(\theta^{\prime})$ for $\theta^{\prime\prime}\neq\theta^{\prime}$.
\item Her private signal singles it out as unlikely---i.e., $s=\theta$---but
$(1-\alpha)\pi(\theta)\ge\frac{\alpha}{N-1}\pi(\theta^{\prime})$
for $\theta^{\prime}\neq\theta$.
\end{enumerate}
\end{comment}
Therefore, $ p \in \Delta_{\theta}$
when the DM assigns a higher posterior
to $\theta$ even when her signal recommends avoiding it; i.e., even when $s=\theta$. Therefore, $p \in \Delta_{\theta}$ if and only if for
every $\theta^{\prime}\neq\theta$, 
\[
(1-\alpha)p(\theta)\geq\frac{\alpha}{N-1}p(\theta^{\prime}).
\]
Letting $\gamma^{\prime}\equiv\frac{\alpha}{(1-\alpha)(N-1)} > 1$, 
%(with $\gamma^{\prime}\equiv\infty$ if $\alpha=1$), 
we have $\Delta_{\theta}=\{p:p(\theta)\geq \gamma^{\prime} \max_{\theta^{\prime}\neq\theta}p(\theta^{\prime})\}$. Figure \ref{fig:proscriptive} depicts the optimal decision rules for a proscriptive expert. In panel (a),
$f_{ab}$ selects $\theta_a$ unless the signal vetoes it, in which case it selects $\theta_b$. Each shaded cell corresponds to $\Delta_\theta$---i.e., the regions where
a constant rule is optimal---so that $H=\cup_{\theta \in \Theta} \Delta_{\theta}$. Note that for a prescriptive and proscriptive experts with $\gamma = \gamma^{\prime}$ the beliefs where their private information is of no use coincide---cf, Figures \ref{fig:prescriptive_H} and \ref{fig:proscriptive_f}.

% ================================================================
% Classification under a Proscriptive Expert
% ================================================================

There are several important features of a proscriptive expert. First, we have $\vlow=u_0=1/N$ so the AI adds value as soon as its guarantee makes it informative. To see this, note that there are multiple optimal decision rules at the uniform prior: the DM is indifferent between any rule that selects $a \neq s$. For any belief $p \neq \pi$, the DM is no longer indifferent, so some decision rule that was optimal under the uniform prior is now suboptimal, forcing a rule switch. For example, in figure \ref{fig:proscriptive_L},
$\Delta_{f_{01}}$ and $\Delta_{f_{21}}$ correspond to two prior-optimal rules; they meet only at $\pi$, implying that
$L=\{\pi\}$.

Second, we have $\vhigh>\vlow$ so \emph{AI is complementary for a proscriptive
expert}. The value $\vhigh$ is achieved on the beliefs $\tilde e_\theta$ that
are closest to the uniform prior---see Figure \ref{fig:proscriptive_f}---so
that
$\vhigh=\frac{\gamma^{\prime}}{\gamma^{\prime}+N-1}>\vlow$.\footnote{Formally,
$\tilde e_\theta(\theta)=\frac{\gamma^{\prime}}{\gamma^{\prime}+N-1}$ and
$\tilde e_\theta(\theta^\prime)=\frac{1}{\gamma^{\prime}+N-1}$ for
$\theta^{\prime} \neq \theta$.}  Third, since $\vlow=u_0<u_{\rho}$, the AI
complements the DM's expertise even when its guarantee \emph{is below her
standalone value}: she benefits from a recommendation that she could beat on
her own. The reason is that both signals perform complementary roles: the DM's
indicates which category to avoid, the AI's which category to select. This
``exclusion/nomination'' complementarity hints at a way to use the AI
recommendation: follow it as long as the own signal does not rule it out;
otherwise, overrule the AI and select one of the other categories at random. We
will confirm in Section \ref{subsec.Pres-v-Pros_Value} that this is indeed a
robustly optimal decision rule for a proscriptive expert whenever $\ubar{u} \leq
\vhigh$.

\section{Using AI: Affine Hedges and Optimal Reliance}\label{sec:reliance}

The previous section described when the DM should ignore the AI, when to combine the recommendation and her private signal, and when to fully delegate to the AI by studying the adversary's problem \eqref{p:persuasion}. That approach clarifies the potential synergies between DM and AI, but it says little
about how she should interpret each recommendation or how to combine it with her own signal. We now turn to these
questions.

We start by introducing a parametrized class of payoff vectors that bound the DM's payoff against variations in the AI's recommendation rule. We then recast the DM's robust decision problem \eqref{p:primal} as one of optimal reliance on AI and show that the DM's search for a robustly optimal strategy can be restricted to this parametrized class.

\subsection{Affine Hedges}

The inner minimization in \eqref{p:primal} is performed over the DM's expected payoff as she replaces each recommendation $\hat{a}$ by a signal-contingent plan of her own. We now introduce the class of affine hedges: payoff vectors that provide an affine bound to that expected payoff.

\begin{definition}\label{def:hedge}
Let
\[
W_\rho^-\equiv \{x\in\R^{\Theta}: \exists w\in W_\rho \text{ with } x\le w\},
\]
denote the downward closure of $W_\rho$, and fix $\lambda\ge0$ and $\kappa\in\R^{|\Theta|}$. A payoff vector
$(w^{\hat a})_{\hat a\in A}\in(W_\rho^-)^{|A|}$ is an \emph{affine hedge} with
\emph{baseline security} $\kappa$ and \emph{reliance} $\lambda$ if
\[
  w^{\hat a}(\theta)=\kappa(\theta)+\lambda\,u(\hat a,\theta),\qquad\text{for every }\hat a\in A,\theta \in \Theta. 
\]
The affine hedge is \emph{exact} whenever it corresponds to some feasible strategy; i.e., whenever $(w^{\hat a})_{\hat a\in A}\in(W_\rho)^{|A|}$. A strategy $(\overline{w}^{\hat a})$ \emph{clears} the hedge $(\kappa,\lambda)$ if
\begin{equation}\label{eq:clears}
  \kappa(\theta)+\lambda\,u(\hat a,\theta)\ \le\ \overline{w}^{\hat a} (\theta),\qquad\text{for every }\hat a\in A,\theta \in \Theta .
\end{equation}
\end{definition}

By the definition, there is always a strategy that clears an affine hedge; in many cases of interest, however, the affine hedge is exact and represents the payoffs of some feasible strategy. For instance, a DM that disregards the AI's advice with probability $1-\lambda$, and that delegates to the AI with probability $\lambda$, effectively deploys an exact affine hedge. More interestingly, the proscriptive expert's ``defer-or-veto'' strategy is also an exact affine hedge with 
\begin{equation}\label{affine-proscriptive}
  \kappa(\theta)=\frac{\alpha}{(N-1)^{2}}\,,
  \qquad
  \lambda=\frac{\alpha N(N-2)}{(N-1)^{2}} .
\end{equation}

%Because a positive affine transform preserves rankings, the transform %leaves the AI's best response, and hence the meaning of its certificate, %unchanged. 
A key property of affine hedges is that, by using any strategy that clears them, the DM can guard herself against variations in the AI’s recommendation rule. 

\begin{lemma}\label{lem:detailfree}
Suppose that strategy $\bar{w}^{\hat a}$ clears the $(\kappa,\lambda)$-affine hedge. Then, 
\[
   \sum_{\theta,\hat a}\pi(\theta)\,r(\hat a\mid\theta)\,\bar{w}^{\hat a}(\theta)\geq \pi\cdot\kappa+\lambda \sum_{\theta,\hat a}\pi(\theta)\,r(\hat a\mid\theta)\,u(\hat{a},\theta) \geq \pi\cdot\kappa+\lambda\,\ubar{u} .
\]
\end{lemma}

Strategies that clear affine hedges, and in particular exact affine hedges, allow the DM to retain (at least) a fraction $\lambda$ of the AI’s performance under \emph{any} feasible recommendation rule; in this sense, they are \emph{detail free}. This property has two implications. First, the DM's payoff depends on the AI's rule only through the one number she knows---the guarantee $\ubar{u}$---so she can compute a lower bound on what she will obtain without knowing anything about the AI. Second, she does not need to interpret a recommendation statistically: an exact hedge $(\kappa,\lambda)$ maps each pair $(\hat a,s)$ directly into a decision while securing a fraction $\lambda$ of the AI’s obedience payoff, even if the AI switches to any other feasible rule.

By partially insulating the DM from the details of the recommendation rule, affine hedges bound her exposure to AI quality by a linear function of the AI’s guarantee. If the AI performs above the level stated in its certificate, the DM’s payoff guarantee increases at least by a rate $\lambda$; if the certificate overstates the AI’s performance, her payoff guarantee decreases at most by the same rate. This \emph{graceful degradation} property ensures that discrepancies between validation and deployment produce proportional, rather than discontinuous, changes in performance.

\subsection{Robust Inference as Optimal Reliance}

Lemma \ref{lem:detailfree} shows that a $(\kappa,\lambda)$-hedge can be associated with a strategy that lets the DM incorporate (``rely on'') at least a fraction $\lambda$ of the AI's guarantee into her statewise payoff while retaining a recommendation-independent baseline $\pi\cdot\kappa$. The \emph{reliance floor} $\Gamma(\lambda)$ provides the maximum baseline guarantee among feasible $(\kappa,\lambda)$-hedges.

\begin{definition}\label{def:rel-floor}

For $\lambda\ge0$ the \emph{reliance floor} $\Gamma(\lambda)$ is 

\begin{equation} \label{eq:reliance_floor}
\Gamma(\lambda)\equiv \max_{\kappa\in \mathbb{R}^{|\Theta|}}\Bigl\{
\sum_{\theta \in \Theta} \pi(\theta)\kappa(\theta):
\kappa+\lambda W_0 \subset W_\rho^-
\Bigr\}.
\end{equation}
\end{definition}

The containment constraint $\kappa+\lambda W_0 \subset W_\rho^{-}$ captures the $(\kappa,\lambda)$-hedge's feasibility as the existence of a strategy that clears it requires $\kappa+\lambda u^{\hat a}\in W_\rho^-$. 
%To compute each feasible affine hedge, the DM must therefore fit a
%\emph{homothet} of $W_0$---a copy scaled by $\lambda$ and translated by
%$\kappa$---inside what her expertise can deliver. 
The reliance floor $\Gamma (\lambda)$ has a natural economic meaning: $\Gamma(\lambda)$ is the best recommendation-independent payoff that the DM can achieve when she puts weight $\lambda$ on the AI's guarantee $\ubar{u}$. For instance, $\Gamma (0)=u_\rho$---the DM's payoff when she ignores the AI---while $\Gamma (1)=0$ as delegating to the AI yields $\ubar{u}$. 

Affine hedges are useful because, by duality, the optimal hedge yields the value of the DM's problem \eqref{p:primal}. In fact, knowledge of $\Gamma (\lambda)$ is enough to characterize this value.

\begin{proposition}\label{prop:dual}
The value function $V:[u_0,u_F]\to\R$ is weakly increasing and convex, and
\begin{equation}
V(\ubar{u})=\sup_{0\leq \lambda \leq 1} \{\Gamma(\lambda)+\lambda\ubar{u}\}. \label{p:dual}
\end{equation}

\end{proposition}

This proposition provides a sharp interpretation of the DM's robust decision
problem as one of selecting the optimal weight (``reliance'') on AI's
advice---i.e., how much of the AI's promised payoff the DM chooses to import
into her continuation strategy. Equation (\ref{p:dual}) uses strong duality to
express the value function as a suitable dual of the DM's problem
(\ref{p:primal}). The inner minimization in \eqref{p:primal} is a linear
program, and for each $(w^a)_{a \in A} \in (W_{\rho})^{|A|}$, its LP dual is 
\[
 \max_{\lambda \geq 0, \kappa\in \mathbb{R}^{|\Theta|}}\Bigl\{
\sum_{\theta \in \Theta} \pi(\theta)\kappa(\theta)+\lambda\ubar{u}:
\kappa(\theta)+\lambda u(a,\theta) \leq w^a(\theta)
\Bigr\}.
\]
where $\lambda \geq 0$ is the Lagrange multiplier associated to the AI's guarantee. Combining the outer maximization in (\ref{p:primal}) with this dual, and using the definition (\ref{eq:reliance_floor}), yields the maximization problem (\ref{p:dual}). We can then obtain an easily interpretable, detail-free way of robustly using AI's advice from an optimal affine hedge, validating our claim that the DM can restrict her search to the lower-dimensional class of affine hedges.

  Note that the objective in \eqref{p:dual} can be written as $\Gamma(\lambda)
  + \lambda u_0 + \lambda (\ubar{u} - u_0)$. As $\lambda$ increases, the
  term $\Gamma(\lambda) + \lambda u_0$ is weakly decreasing, while the second
  term $\lambda (\ubar{u} - u_0)$ is increasing.\footnote{To see this, let
      $u^*\in W_0$ maximize $\pi\cdot u$, so that $\pi\cdot u^*=u_0$. For
      $0\leq\lambda_1<\lambda_2$, take any $\kappa_2$ feasible in
      \eqref{eq:reliance_floor} at $\lambda_2$, and define
      $\kappa_1=\kappa_2+(\lambda_2-\lambda_1)u^*$. For every $w\in W_0$,
\[
\kappa_1+\lambda_1w
=\kappa_2+\lambda_2\left[
\frac{\lambda_1}{\lambda_2}w+
\left(1-\frac{\lambda_1}{\lambda_2}\right)u^*
\right]\in W_\rho^-,
\]
where the inclusion follows from the convexity of $W_0$ and the feasibility of
$\kappa_2$. Thus, $\kappa_1$ is feasible at $\lambda_1$, and $ \pi\cdot\kappa_1
=\pi\cdot\kappa_2+(\lambda_2-\lambda_1)u_0$.
Taking the maximum over feasible baselines yields
$\Gamma(\lambda_1)+\lambda_1u_0
\geq\Gamma(\lambda_2)+\lambda_2u_0$.} This clarifies the trade-off
facing the DM: increasing reliance allows the DM to capture a larger
fraction of the AI's guaranteed performance above her outside option, but
weakly reduces the security she can obtain independently of the AI. Robust
advice-taking is therefore a problem of balancing \emph{reliance} against
\emph{security}.

%When $u_0\geq 0$, the reliance floor $\Gamma(\lambda)$ is weakly
%decreasing.\footnote{This follows as raising $\lambda$ enlarges the homothet
%  $\kappa+\lambda W_0$ that must fit inside
%$W_\rho^{-}$ and thus shrinks the set of baselines the DM's expertise can
%accommodate---see \eqref{eq:reliance_floor}.} This clarifies the trade-off
%facing the DM: increasing $\lambda$ lets the DM exploit the AI guarantee more
%aggressively, but tightens the set of feasible security vectors $\kappa$.
%Robust advice-taking is therefore a problem of balancing \emph{reliance}
%against \emph{security}.

Finally, our formalization provides clear guidelines for practitioners: it identifies a class of strategies---the exact affine hedges---that require
minimal assumptions on the AI to ensure a minimum performance. By
Lemma~\ref{lem:detailfree}, each set of parameters $(\kappa,\lambda)$ carries the
guarantee $\sum_{\theta \in \Theta}\pi(\theta)\kappa(\theta)+\lambda\ubar{u}$
against every recommendation rule consistent with the AI's promise, whatever the
AI's actual design.

\subsection{The Marginal Value of the AI guarantee}

Rapid technological advancements can lead to sharp increases in the AI's guarantee $\ubar{u}$. How much does a higher AI guarantee raise the ``human-AI guarantee'' $V(\ubar{u})$? The following proposition provides an answer by exploiting properties of the dual program.

\begin{proposition}\label{prop:V_u}
Let $\Lambda^{*} (\ubar{u}) \equiv \argmax_{0\leq \lambda \leq 1}\{\Gamma(\lambda)+\lambda\ubar{u}\}$ be the set of optimal reliances.
\begin{enumerate}[label=(\roman*)]

\item $\Lambda^{*}$ coincides with the restriction to $[0,1]$ of the subdifferential of $V$ at the AI's guarantee:
\[
\partial V(\ubar{u})\cap [0,1]=\Lambda^{*} (\ubar{u}).
\]

\item\label{thresholds} The thresholds $\vlow$ and $\vhigh$ satisfy
$\vlow = -\Gamma^{\prime}_{+}(0), \vhigh = -\Gamma^\prime_{-}(1)$.
Therefore, AI is substitutive if and only if $\Gamma (\lambda)$ is linear in $(0,1)$.

\end{enumerate}
\end{proposition}

This proposition shows that the optimal reliance $\lambda^*$ has a clear economic meaning: it is the shadow value of better AI certification. Moreover, increasing the guarantee makes the DM rely more heavily on AI advice as optimal reliance is non-decreasing in $\ubar{u}$. We can also recover the two thresholds $\vlow$ and $\vhigh$ delimiting the ``ignore, combine, delegate'' regions: $\vlow$ is the highest guarantee that makes zero reliance optimal, while $\vhigh$ is the lowest guarantee that makes full reliance $\lambda^*=1$ optimal. Finally, the representation of the value function in terms of the reliance floor allows us to qualitatively determine if AI is complementary or substitutive: as $\lambda=1$ corresponds to full delegation and $\lambda=0$ corresponds to ignoring the AI, if the reliance floor is linear, then for any $\lambda\in(0,1)$ ignoring the AI with probability $1-\lambda$ and delegating to it with probability $\lambda$ attains $\Gamma(\lambda)$, so the DM cannot profitably combine both signals. Therefore, AI is substitutive---see Part \ref{thresholds}.

\subsection{Interpreting AI Advice: Reliance Floor as Surplus of Expertise}

The reliance floor captures the DM's trade-off between reliance and security. It admits a closed-form belief-based expression that provides an alternative approach to solving \eqref{p:dual}.

\begin{proposition}[Reliance Floor]\label{prop:reliance_floor}
    $\Gamma$ satisfies
 \begin{align}
 \Gamma(\lambda)=\ & \min_{\mu:\ \int pd\mu(p)=\pi}\int\bigl(\varphi_\rho(p)-\lambda\,\varphi_0(p)\bigr)\,d\mu(p)=\mathrm{co}(\varphi_\rho -\lambda \varphi_0 )(\pi ).\label{eq:convex_envelope}
 \end{align}
\end{proposition}

Every recommendation rule induces a Bayes-plausible distribution $\mu$ of interim beliefs before the DM observes her signal. A DM making a decision solely on the basis of $\mu$ would obtain $\mathbb{E}_\mu (\varphi_{0} (p))$ while a DM that uses both signals obtains $\mathbb{E}_\mu (\varphi_\rho (p))$ instead. Therefore, \eqref{eq:convex_envelope} shows that the reliance floor $\Gamma(\lambda)$ is precisely the worst-case surplus that the DM's expertise delivers above a fraction $\lambda$ of the payoff obtained from the AI's signal alone when the AI can appeal to \emph{any} recommendation rule.
\begin{comment}
    To derive \eqref{eq:convex_envelope} formally, we express the convex sets $W_{0}$ and $W_\rho$ in \eqref{eq:reliance_floor} in terms of support functions to obtain \eqref{eq:support_functions}; standard representation results in convex analysis then gives \eqref{eq:convex_envelope} from \eqref{eq:support_functions}. Therefore, $\Gamma (\lambda)$ can be obtained from the convex envelope of the difference between the  value function $\varphi_{\rho}$ when the DM uses her signal and the fraction $\lambda$ when only following the AI recommendation.
\end{comment}

The solution to \eqref{eq:convex_envelope} also provides a direct means for the DM to interpret the AI signal. For an arbitrary $\lambda\in[0,1]$, any distribution of interim beliefs achieving the value $\mathrm{co}(\varphi_\rho -\lambda \varphi_0 )(\pi )$ need not satisfy the AI's guarantee; however, there is always a distribution that meets this guarantee with equality for the optimal $\lambda^*>0$ satisfying the first order condition of \eqref{p:dual}. Therefore, any recommendation rule inducing a distribution solving \eqref{eq:convex_envelope} with $\lambda=\lambda^*$ and meets the guarantee with equality provides a min-max interpretation of the AI's advice.

\subsection{Using AI advice in Classification Problems}\label{subsec.Pres-v-Pros_Value}
We illustrate our results by analyzing how proscriptive and prescriptive
experts optimally interpret and use AI, and the value they derive. To simplify
notation, let $[x]_{+}=\max\{x,0\}$ and order beliefs in ascending order
$p(\theta_1)\leq...\leq p(\theta_{N-1})\leq p(\theta_{N})$  so that
$\varphi_0(p)=\max_{\theta} p(\theta)=p(\theta_{N})$. This value is minimized
at the uniform prior $\pi(\theta)=1/N$ for all $\theta$.

\paragraph{Proscriptive expert} For a proscriptive expert we have
\[
\varphi_{\rho}(p)=\sum_{s} \max_{\theta}\rho (s|\theta)p(\theta)=\varphi_0(p)+[\frac{\alpha}{N-1}p(\theta_{N-1})-(1-\alpha)p(\theta_{N})]_{+},
\]
as the value of $s$ comes from discouraging the ex-ante optimal $\theta_N$ in favor of the ex ante second best $\theta_{N-1}$ after $s=\theta_N$. Function $\varphi_{\rho}(p)$ is uniquely minimized at the uniform prior .

\begin{figure}[t!]
\centering
\definecolor{RAproscriptive}{HTML}{0072B2}
\definecolor{RAprescriptive}{HTML}{D55E00}
\tikzset{
  ra axis/.style={->,black,line width=.45pt},
  ra guide/.style={densely dotted,gray!65,line width=.4pt},
  ra pro/.style={draw=RAproscriptive,line width=1.05pt,line cap=round},
  ra pre/.style={draw=RAprescriptive,line width=1.05pt,
    dash pattern=on 4pt off 3pt,line cap=butt},
  ra note/.style={font=\scriptsize,inner sep=2pt}
}
\pgfmathsetmacro{\RAstandalone}{7/20}
\pgfmathsetmacro{\RAlow}{1/5}
\pgfmathsetmacro{\RAhigh}{13/20}
\pgfmathsetmacro{\RAreliance}{(\RAhigh-\RAstandalone)/(\RAhigh-\RAlow)}
\pgfmathsetmacro{\RAfloor}{\RAstandalone-\RAreliance*\RAlow}

% One shared legend for the two panels.
\begin{tikzpicture}[font=\small,x=1cm,y=1cm]
  \draw[ra pro] (0,0) -- (.65,0);
  \node[anchor=west] at (.80,0) {Proscriptive expert};
  \draw[ra pre] (5,0) -- (5.65,0);
  \node[anchor=west] at (5.80,0) {Prescriptive expert};
\end{tikzpicture}
\par\medskip

\begin{subfigure}[t]{0.48\linewidth}
\centering
\begin{tikzpicture}[font=\small,x=1cm,y=1cm]
  % Identical plot boxes keep the axes and subcaptions aligned.
  \path[use as bounding box] (-.65,-.85) rectangle (6.05,4.75);
  \begin{scope}[x=5.2cm,y=10cm]
    \draw[ra axis] (0,0) -- (1.10,0)
      node[right,ra note] {$\lambda$};
    \draw[ra axis] (0,0) -- (0,.44)
      node[above,ra note] {$\Gamma(\lambda)$};
    \draw[ra guide] (\RAreliance,0) -- (\RAreliance,\RAfloor);

    \draw[ra pro] (0,\RAstandalone) -- (\RAreliance,\RAfloor)
      node[pos=.43,above,sloped,ra note,text=RAproscriptive]
        {slope $-\underline v$}
      -- (1,0)
      node[pos=.48,above,sloped,ra note,text=RAproscriptive]
        {slope $-\overline v$};
    \draw[ra pre] (0,\RAstandalone) -- (1,0)
      node[pos=.48,below,sloped,ra note,text=RAprescriptive]
        {slope $-u_\rho$};
    \fill[RAproscriptive] (\RAreliance,\RAfloor) circle (1.3pt);

    \node[left,ra note] at (0,\RAstandalone) {$u_\rho$};
    \node[below,ra note] at (\RAreliance,-.008) {$\lambda^*$};
    \node[below,ra note] at (1,-.008) {$1$};
  \end{scope}
\end{tikzpicture}
\caption{Reliance floor}
\label{fig:reliance}
\end{subfigure}\hfill
\begin{subfigure}[t]{0.48\linewidth}
\centering
\begin{tikzpicture}[font=\small,x=1cm,y=1cm]
  % Identical plot boxes keep the axes and subcaptions aligned.
  \path[use as bounding box] (-.65,-.85) rectangle (6.05,4.75);
  \begin{scope}[x=5.2cm,y=4.3cm]
    \draw[ra axis] (0,0) -- (1.04,0)
      node[right,ra note] {$\underaccent{\bar}{u}$};
    \draw[ra axis] (0,0) -- (0,1.0233)
      node[above,ra note] {$V(\underaccent{\bar}{u})$};
    \draw[ra guide] (\RAlow,0) -- (\RAlow,\RAstandalone);
    \draw[ra guide] (\RAstandalone,0) -- (\RAstandalone,\RAstandalone);
    \draw[ra guide] (\RAhigh,0) -- (\RAhigh,\RAhigh);

    % Draw the dashed curve second: blue remains visible between its dashes
    % where the curves coincide, without displacing either curve.
    \draw[ra pro] (0,\RAstandalone) -- (\RAlow,\RAstandalone)
      -- (\RAhigh,\RAhigh) -- (.92,.92);
    \draw[ra pre] (0,\RAstandalone) -- (\RAstandalone,\RAstandalone)
      -- (.92,.92);
    \fill[RAproscriptive] (\RAlow,\RAstandalone) circle (1.3pt);
    \fill[RAproscriptive] (\RAhigh,\RAhigh) circle (1.3pt);
    \fill[RAprescriptive] (\RAstandalone,\RAstandalone) circle (1.3pt);

    \node[left,ra note] at (0,\RAstandalone) {$u_\rho$};
    \node[below,ra note,text=RAproscriptive] at (\RAlow,-.018)
      {$\underline v$};
    \node[below,ra note,text=RAprescriptive] at (\RAstandalone,-.018)
      {$u_\rho$};
    \node[below,ra note,text=RAproscriptive] at (\RAhigh,-.018)
      {$\overline v$};
    \node[ra note,text=RAproscriptive,anchor=south east]
      at (.49,.64) {slope $\lambda^*$};
    \draw[->,RAproscriptive,line width=.4pt]
      (.46,.625) -- (.43,{\RAstandalone+\RAreliance*(.43-\RAlow)});
  \end{scope}
  \node[font=\scriptsize,text=RAprescriptive] at (2.65,-.63)
    {Prescriptive thresholds: $\underline v=\overline v=u_\rho$};
\end{tikzpicture}
\caption{Value function}
\label{fig:value}
\end{subfigure}

\caption{Reliance floor and value for proscriptive and prescriptive experts
with a common standalone value $u_\rho$.}
\label{fig:floor_value}
\end{figure}
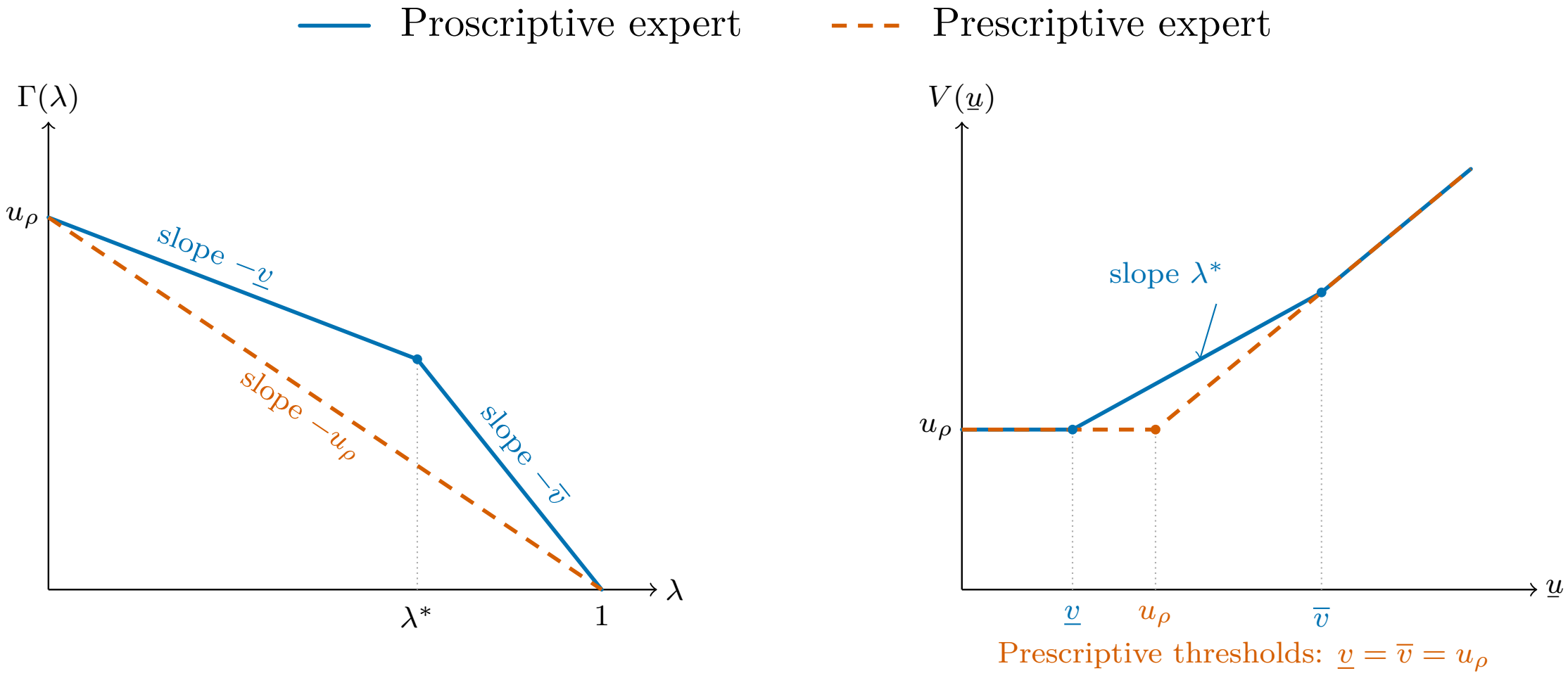

We can use \eqref{eq:convex_envelope} to derive the reliance floor
$\Gamma(\lambda)$. The function $\Psi(p;\lambda)\equiv\varphi_{\rho}(p)-\lambda
\varphi_{0} (p)$ is piecewise linear and there is a unique threshold $\lambda^*
= \frac{\alpha(N-2)N}{(N-1)^2}$ such that $\Psi(p;\lambda)$ is minimized at the
uniform prior iff $\lambda\le\lambda^*$, while every $\tilde{e}_\theta$, is a
minimizer for $\lambda\geq\lambda^*$.  These two observations characterize
$\Gamma(\lambda)=\mathrm{co}\Psi(\pi;\lambda)$: it is piecewise linear with
slope $-1/N(=-\vlow)$ for $\lambda<\lambda^*$---corresponding to the minimum in
\eqref{eq:convex_envelope} obtained at a distribution concentrated at uniform
prior $\pi(\theta)=1/N$ for all $\theta$---and slope
$-\gamma^{\prime}/(\gamma^{\prime}+N-1)(=-\vhigh)$ for $\lambda\geq \lambda^*$---corresponding to a distribution supported on $\tilde{e}_\theta$ that averages to the prior; see Figure \ref{fig:reliance}.

In summary, the value function is piecewise linear, with the slope in the combine region equal to the optimal reliance $\lambda^*$---see Figure \ref{fig:value}.
Note that $(\kappa^*,\lambda^*)$ coincide with the exact affine hedge represented by the strategy ``follow the AI unless overruled by own signal''---see \eqref{affine-proscriptive}. This confirms that this \emph{detail-free} strategy is robustly optimal for $\ubar u\le\vhigh$ and provides $\pi\cdot\kappa^*+\lambda^*\mathbb{E}_ru(\hat{a},\theta)$ regardless of the actual rule $r$ used by the AI.

\paragraph{Prescriptive expert} For a prescriptive expert, we have 
\[
\varphi_{\rho}(p)=\varphi_0(p)+\sum_{\theta\neq\theta_{N}}[(1-\alpha)p(\theta)-\frac{\alpha}{N-1}p(\theta_{N})]_{+}, 
\]
as the value of the private signal comes when it encourages $a=s\neq \theta_N$ instead of the ex ante best choice $\theta_{N}$. Importantly, this function is now minimized in the entire set $\Delta_{f^{*}}$---see Figure \ref{fig:prescriptive_Deltaf}---as $\varphi_{\rho}(p)=1-\alpha$ for any $p\in \Delta_{f^{*}}$. Since $e_{\theta}\in \Delta_{f^{*}}$, then the function $\Psi(p;\lambda)$ is piecewise linear and achieves its minimum at any belief $e_\theta$ when $\lambda\in(0,1)$. Therefore, $\Gamma(\lambda)$ is linear---with slope $-(1-\alpha)$---confirming that AI is substitutive---see Figure \ref{fig:reliance}. In fact, this analysis shows that  $\Gamma(\lambda)$ is linear for any prior belief in the convex hull $\mathrm{co}\{(e_\theta),\theta\in\Theta\}$, and AI is substitutive for any prescriptive expert with a prior in this region.

Finally, consider a prescriptive and proscriptive experts with the same standalone value $\uexpert\in(1/N,1/(N-1))$.\footnote{This requires that $\gamma=(N-1)\uexpert/(1-\uexpert)$ while $\gamma^\prime =\uexpert/(1-(N-1)\uexpert).$} If they consult the same AI, they behave completely differently, and, more importantly, they achieve a different value from the same guarantee---i.e., the same AI guarantee generates different human-AI guarantees---see Figure \ref{fig:value}. This asymmetry follows from the nature of AI advice: the AI is trained to
\emph{perform the task}; in this case, to name the category it
judges most likely. A prescriptive expert's signal provides a competing nomination so the expert and the AI are doing redundant work. A proscriptive expert's
signal is a different instrument: it excludes a category. Exclusion and
nomination are then complementary operations that can be easily combined. The fact that equally skilled experts may use AI differently is one of our key contributions which we expand on in the next Section.

\section{The Role of Expertise in the Robust Use of AI}\label{sec:Expertise}

The thresholds $\vlow$ and $\vhigh$ and optimal hedge $(\kappa^*,\lambda^*)$ describe formally when and how a DM should use AI advice. We now apply this framework to develop one of our central insights: \emph{the value of AI varies with the form of expertise}. Two
DMs whose expertise delivers the same unassisted payoff
$\uexpert$ can stand in entirely different relationships when assisted by the same AI---e.g., one
ignores it or delegates to it, the other combines with it over a wide range of
guarantees. While this was true for our prescriptive expert and proscriptive expert in Sections \ref{subsec.pres_v_pro} and \ref{subsec.Pres-v-Pros_Value}, we next examine which features of a DM’s signal allow her to robustly gain more from AI, and characterize the DMs who derive the greatest and least value from that advice.

We first expand our symmetric classification problem by allowing the DM's signal to nominate a larger set of categories.

\subsection{Graded Expertise}\label{subsec:graded}

The
prescriptive and proscriptive experts are two ends of a spectrum: the former's signal nominates a favored category, the latter's excludes a disfavored category. We now allow the DM's signal to nominate a subset of $k$ categories and exclude the complementary $N-k$ categories. We asess the complementarity of these different types of experts by comparing their max-min value $V(u_\rho)$ under the same standalone performance $u_\rho$. 

\begin{definition}[Graded expertise]\label{def:graded}
Let $k\in\{1,\dots,N-1\}$ and precision $\uexpert\in (u_0,1/k]$. The
\emph{graded expert} $\rho_{k}$ has signal space $S=\binom{\Theta}{k}$, the
collection of all $k$-element subsets of $\Theta$, and
\[
  \rho_k(Q\mid\theta)=
  \begin{cases}
    \frac{N}{\binom Nk}\cdot\uexpert, & \theta\in Q,\\[4pt]
    \frac{N}{\binom Nk\cdot (N-k)}(1-k\,\uexpert), & \theta\notin Q .
  \end{cases}
\]
The prior is uniform, so each realization $Q$ induces the
posterior
\[
  p_Q(\theta)=\uexpert\ \text{ for }\theta\in Q,
  \qquad
  p_Q(\theta)=\frac{1-k\,\uexpert}{N-k}\ \text{ for }\theta\notin Q .
\]
\end{definition}

The signal partitions the categories into two groups: the $k$ admitted categories in the \emph{nominated set} $Q$ 
are equally likely, the $N-k$ excluded categories in the \emph{excluded set} are also equally likely, and the
former are strictly more likely than the latter. The parameter $k$ determines the relative size of the nominated set vs the excluded set: a small $k$ is a strong endorsement on a few categories; a large $k$ is a strong veto of a few excluded categories. When $k=1$ we obtain the prescriptive expert, who nominates a single category---``it is this one''---while $k=N-1$ corresponds to a proscriptive expert, who excludes a single category---``it is not this one.''

\begin{comment}
    Mimicking our previous analysis, let $\gamma_k$ and $v_k$ be

\begin{equation}\label{eq:Rk}
  \gamma_k\ \equiv\  \frac{\uexpert(N-k)}{1-k\uexpert}\ \ge\ 1,
  \qquad
  v_k\ \equiv\ \frac{\gamma_k}{\gamma_k+N-1}\ =\ \frac{\uexpert(N-k)}{N-1-\uexpert N(k-1)}.
\end{equation}
Thus, $\gamma_k$ is the nominate-to-veto likelihood ratio (with $\gamma_k\equiv\infty$ if $k\uexpert=1$) and $v_k$ represents the lowest payoff among the interim beliefs at which the DM foregoes its private information.\footnote{This would correspond to the payoff of a prescriptive DM if her prior were $e_\theta$---see Figure \ref{fig:prescriptive_H}---and a proscriptive DM's payoff if the prior were $\tilde{e}_\theta$---see Figure \ref{fig:proscriptive_f}}
\end{comment}

To introduce our results, define the ``\emph{defer-or-veto}'' decision rule: $f(Q;\hat{a})=\hat{a}$ if $\hat{a}\in Q$, and $f(Q;\hat{a})$ is drawn uniformly from $Q$ if $\hat{a}\notin Q$. That is, the DM delegates to the AI while reserving a veto: she lets the AI choose, unless her own signal excludes that choice in which case she selects a permitted one. ``Defer-or-veto'' turns out to be optimal for graded experts. 

\begin{proposition}\label{prop:expertise}
For a graded expert $\rho_k$ with performance $u_\rho$,
\begin{enumerate}
%\item \label{it.reliance_k}The reliance floor is 
%\begin{equation}\label{eq:gamma-k}
  %\Gamma(\lambda)=\min\bigl\{\,\uexpert-\lambda\,u_0,\ \ (1-%\lambda)\,v_k\,\bigr\},\space \lambda\in[0,1].
%\end{equation}
\item \label{it.thresholds_k} For $k=1$, $\vlow=\vhigh=u_\rho$, while for $k\geq2$, $\vlow=u_0$ and $\vhigh=v_k\equiv\frac{\uexpert(N-k)}{N-1-\uexpert N(k-1)}>u_\rho$.
\item \label{it.defer_k}The defer-or-veto rule is an optimal affine hedge for every $\ubar u\in[u_0,\vhigh]$.
\item \label{it.value_k}Letting $\lambda^*_k=\frac{\uexpert N(k-1)}{N-1}$, the value of AI is
\begin{equation}\label{eq:Vk}
  V_k(\ubar u)=\max\bigl\{\,\uexpert+\lambda^*_k(\ubar u-u_0),\ \ubar u\,\bigr\}.
\end{equation}
\end{enumerate}
\end{proposition}

A full analysis of graded experts can be found in Appendix \ref{app:expertise}; here we summarize the main insights. 
Part \ref{it.thresholds_k} shows that as soon as the DM can nominate at least
two categories \emph{AI is complementary}. Parts \ref{it.defer_k} and
\ref{it.value_k} establish that defer-or-veto is always optimal for $\ubar{u}
\in [u_0, \vhigh]$, implying that
the value function is linear in the combine region $\ubar{u}\in
(\vlow,\vhigh)$. Importantly, defer-or-veto is an affine hedge, so the DM is
guaranteed a fraction $\lambda^*_k$ of the obedience payoff of the AI's actual
recommendation rule.

When comparing graded experts with the same standalone performance, those whose signal features more veto and less nomination create more value with AI. In particular, the prescriptive expert gains the least, and the proscriptive expert the most from AI. 

\begin{figure}[t]
\centering
\begin{tikzpicture}[x=6cm, y=6cm]
  % ---- SCHEMATIC.  Coordinates are chosen for legibility, not computed:
  % ---- u_0 = 0, u_F = 1, u_rho = 0.28, and the upper thresholds are placed at
  % ---- vbar = 0.28 (k=1), 0.44 (k=2), 0.66 (k=3) and 1 (rho*).  Each ray runs
  % ---- from the common point (u_0,u_rho) to (vbar,vbar); its slope is therefore
  % ---- automatically (vbar-u_rho)/(vbar-u_0), increasing in vbar.
  \draw[->] (0,0) -- (1.10,0) node[right]{\scriptsize $\protect\ubar u$};
  \draw[->] (0,0) -- (0,1.10) node[above]{\scriptsize $V$};
  \draw[dashed,gray!80!black] (0,0) -- (0.28,0.28);
  \node[gray!80!black,anchor=north west,inner sep=1.5pt]
        at (0.10,0.10) {\scriptsize $V=\protect\ubar u$};
  % drop lines at the four thresholds
  \draw[dotted,gray] (0.28,0) -- (0.28,0.28);
  \draw[dotted,gray] (0.44,0) -- (0.44,0.44);
  \draw[dotted,gray] (0.66,0) -- (0.66,0.66);
  \draw[dotted,gray] (1,0)    -- (1,1) -- (0,1);
  % the four value functions, each drawn up to its own upper threshold
  \draw[thick,black]           (0,0.28) -- (0.28,0.28) -- (1,1);
  \draw[thick,violet!70!black] (0,0.28) -- (0.44,0.44);
  \draw[thick,teal!65!black]   (0,0.28) -- (0.66,0.66);
  \draw[thick,red!70!black]    (0,0.28) -- (1,1);
  % the common starting point and the four bends
  \fill (0,0.28) circle (0.8pt);
  \fill[black]           (0.28,0.28) circle (0.8pt);
  \fill[violet!70!black] (0.44,0.44) circle (0.8pt);
  \fill[teal!65!black]   (0.66,0.66) circle (0.8pt);
  \fill[red!70!black]    (1,1)       circle (0.8pt);
  % curve labels, placed directly on the rays
  \node[black,anchor=west,inner sep=2pt]           at (0.305,0.263) {\scriptsize $k=1$};
  \node[violet!70!black,anchor=west,inner sep=2pt] at (0.465,0.423) {\scriptsize $k=2$};
  \node[teal!65!black,anchor=west,inner sep=2pt]   at (0.685,0.643) {\scriptsize $k=3$};
  \node[red!70!black,anchor=south east,inner sep=2pt] at (0.87,0.906) {\scriptsize $\rho^{\star}$};
  % axis labels
  \node[left]  at (0,0.28){\scriptsize $\uexpert$};
  \node[left]  at (0,1){\scriptsize $u_F$};
  \node[below] at (0,-0.005){\scriptsize $u_0$};
  \node[below] at (0.28,-0.005){\scriptsize $\uexpert$};
  \node[below] at (0.44,-0.005){\scriptsize $v_2$};
  \node[below] at (0.66,-0.005){\scriptsize $v_3$};
  \node[below] at (1,-0.005){\scriptsize $u_F$};
\end{tikzpicture}
\caption{Value functions for the graded family, together with the \emph{specialized expert} $\rho^\star$ of Definition~\ref{def:conclusive}.}
\label{fig:fan}
\end{figure}
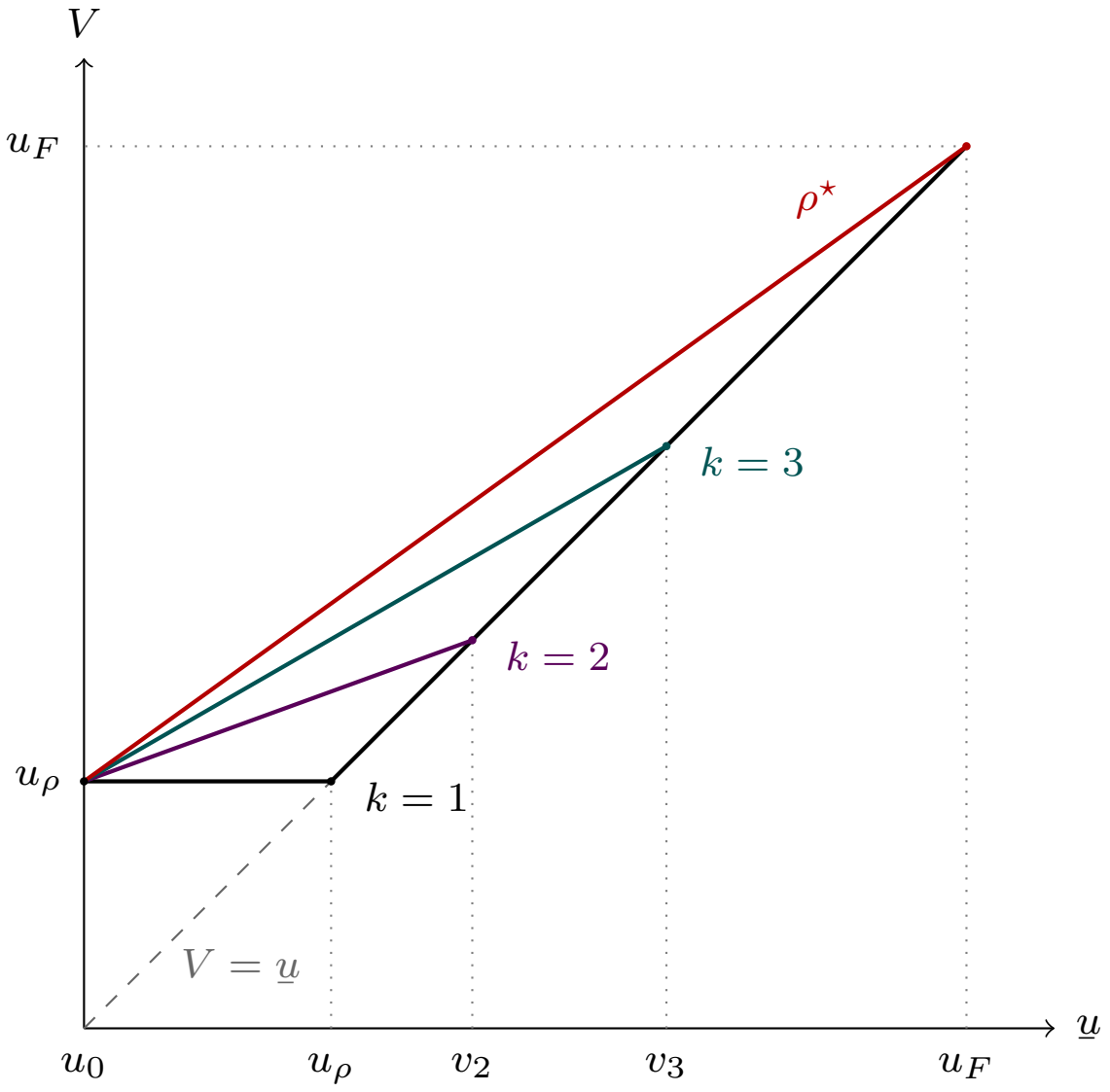

\begin{corollary}
\label{it.value_increasing_k}
   Consider two graded experts $\rho_{k'}$ and $\rho_{k}$ with the same standalone performance $u_\rho$. If $k'>k$, then for any guarantee $\ubar{u}$, $V_{k'} (\ubar{u}) \geq V_k (\ubar{u})$.
\end{corollary}
Figure~\ref{fig:fan} describes the value functions for each $k$.\footnote{The figure also includes the expert $\rho^*$ of Definition~\ref{def:conclusive} that is the best match for the AI----see Proposition \ref{prop:best-expertise}. Naturally, expert $\rho^*$ bounds the family from above.} To provide some intuition, note that the AI is built to name a favored category, so a nomination by the DM represents a rival claim. Because the DM cannot
observe how the AI reached its recommendation, she cannot weigh both
claims against each other. A veto
does not represent a rival claim; it reduces the set of admissible categories without ever having to be weighed against the AI's recommendation rule. Moreover, the DM vetoes the AI less often the larger is $k$, but such veto is stronger when the excluded set is smaller. %Therefore, a higher $k$ allows the DM to rely more on the AI while, simultaneously, making its veto more valuable. 

\subsection{Highest and Lowest Value from AI}\label{subsec:best-worst}

The preceding section illustrated our main insight: the value of AI depends on the form of expertise. We now examine which features of a DM's signal make her use AI more or less effectively by identifying the form of expertise that is the best/worst match for the AI.

\subsubsection{Best Expert}\label{subsec:Best-Expert}

For a finite decision problem $(A,\Theta,u,\pi)$ with $u_0<u_F$, we compare
expertise structures by fixing their standalone value. Thus, let
\[
  \mathcal E(u)\equiv\{\rho:\varphi_\rho(\pi)=u\},
\]
be the class of experts $\rho$ obtaining standalone value $u$, and $V_\rho(\ubar{u})$ the robust value of AI. 

A prescriptive expert was a poor match for the AI as both signals offered competing nominations which she found hard to compare. We now introduce a class of signals such that this comparison is made straightforward for the DM.

\begin{definition}[Reveal-or-nothing signal]\label{def:conclusive}
For $u\in[u_0,u_F]$, let $q\equiv\dfrac{u-u_0}{u_F-u_0}\in[0,1]$. The
\emph{reveal-or-nothing} signal $\rho^\star$ has signal space
$S=\Theta\cup\{s_\varnothing\}$ and, in every state $\theta$, reports $s=\theta$
with probability $q$ and the null message $s_\varnothing$ with probability
$1-q$.
\end{definition}

We can view a DM with a ``reveal-or-nothing'' signal as a \emph{specialized expert}: when facing a stream of independent problems, there is some observable characteristic $\chi\in \{Y,N\}$ linked to the DM's knowledge. If $\chi=Y$, the problem falls within her expertise and she perfectly learns the state, while if $\chi=N$ it falls outside her expertise and she learns nothing, with $\Pr[\chi=Y]=q$. The problem of merging both signals for a specialized expert is straightforward: when her signal is informative, it is actually conclusive and the AI's recommendation cannot improve her decision; when it is uninformative, she knows that delegating to the AI guarantees her $\ubar{u} \geq u_0$. That is, the two sources of information never have to be weighed against each other as it is clear which one she should follow. These features of specialized experts make them the best match for the AI for \emph{any} guarantee $\ubar{u}\in [u_0,u_F]$.

\begin{proposition}\label{prop:best-expertise} For every $u,\ubar u\in[u_0,u_F]$ and  $\rho\in\mathcal E(u)$, $V_\rho(\ubar u)\le V_{\rho^\star}(\ubar u)=q\,u_F+(1-q)\,\ubar u.$ 
    
\end{proposition}

The proposition confirms that the maximum value is achieved by a specialized expert: complementarity of a ``reveal-or-nothing'' signal with the ``certified but under-specified'' AI is maximum as the DM can lean for each realization $(s,\hat{a})$ on the one that is relatively more informative without needing to interpret the AI's recommendation. 
\begin{comment}
    The formal proof consists of two endpoint evaluations together with convexity: at
$\ubar u=u_0$ the guarantee constraint is vacuous and $V_\rho(u_0)=u$ for every
$\rho$, while at $\ubar u=u_F$ the constraint forces all posteriors into the
region in which private information is worthless, so that $V_\rho(u_F)=u_F$ for every
$\rho$. Every value function therefore runs between the same two endpoints and,
being convex, lies below the chord joining them. The specialized expert's value corresponds \emph{precisely} to this chord.

Note that any expert with the same standalone value that is Blackwell-more-informative than a specialized expert is also a best match for the AI. Since both experts deliver the same value, it must be that the more informative $\rho$ provides additional information that is worthless: every realization that does not reveal the state leaves every prior-optimal action optimal.

\end{comment}

Finally, the experts characterized by the proposition are a best match for \emph{any} possible guarantee by the AI. This has important implications: technological improvements leading to increases in $\ubar{u}$ may raise the value of AI, but not the characteristics of the best human match.

\subsubsection{Worst Expert}

Since $V_\rho\geq \max \{u_\rho,\ubar{u}\}$, the worst possible match for the AI is an expert that finds it substitutive---she either ignores the AI or delegates to the AI, but never combines both signals profitably. This was the case of the prescriptive expert with a uniform prior, but that expert may still profitably combine her signal with the AI for a different prior. Nevertheless, for any full-support prior we can always find an expert that finds AI substitutive.

\begin{proposition}\label{prop:worst-matching}
Let $A=\Theta=\{1,\dots,N\}$, $u(a,\theta)=\mathbf 1\{a=\theta\}$, and prior $\pi$ relabeled so
that $\pi_1\ge\pi_2\ge\cdots\ge\pi_N>0$. For every $u\in(u_0,u_F)$ there exists $\rho\in\mathcal E(u)$ with 
 \[
  V_\rho(\ubar u)=\max\{u,\ubar u\}\qquad\text{for all }\ubar u\in[u_0,u_F].
\]
This bound is achieved by an expert's signal $\rho$ with $S=\Theta$ and
\[
  \rho(j\mid\theta)=
  \begin{cases}
    w_j\,\dfrac{u}{\pi_j}, & \theta=j,\\[8pt]
    w_j\,\dfrac{1-u}{1-\pi_j}, & \theta\neq j,
  \end{cases}
  \qquad
  w_j:=\frac{\pi_j(1-\pi_j)/(u-\pi_j)}{\sum_k \pi_k(1-\pi_k)/(u-\pi_k)} ,
\]
so that $s=j$ induces the posterior
$p_j(j)=u$ and $p_j (\theta)=(1-u)\frac{\pi_\theta}{1-\pi_j}$ for
$\theta\neq j$. 
\end{proposition}

This proposition confirms that there is always an expert that finds AI substitutive in our classification problem when we allow any full-support prior. In fact, the worst possible partner for the AI is still ``prescriptive'': she nominates a single category at confidence exactly
$u$ and spreads what remains in proportion to the prior. This is the prescriptive
expert of Section \ref{subsec.pres_v_pro} with the prior folded in so that any nomination of a state leads to posterior $u$. 
Therefore, there would be no particular nomination by her signal that she would be more keen to follow or discard. Consequently, she either follows her own signal (when $u>\ubar{u}$) or fully delegates to the AI (when $u<\ubar{u}).$

\section{Revisiting Key Assumptions}\label{sec:extensions}

This section extends our basic framework by first allowing the AI recommendation and the DM's signal to be correlated conditional on the state, and then by allowing the AI's certificate to be based on a different payoff function, or on multiple criteria. We briefly discuss the main results here; formal proofs and derivations can be found in the Appendix.

\subsection{Correlated information sources}\label{subsec:correlated}

Our baseline model assumes that the AI's recommendation and the DM's signal are
conditionally independent. This assumption applies to settings in which DMs have contextual information that is either inaccessible to the AI, or has been averaged out during its training. We show that correlation reduces AI's robust value; in fact, allowing the recommendation to depend on the DM's signal in an arbitrary manner always makes the AI \emph{substitutive}.

We modify our baseline model by allowing the AI's recommendation rule $r:\Theta\times S\to\D(A)$ to condition on the DM's signal, generating a recommendation $\hat a$ from
$r(\cdot|\theta,s)$ once the pair $(\theta,s)$ has been realized.
\begin{comment}
    \footnote{%
Equivalently, the AI selects any joint distribution of $(\theta,s,\hat a)$
whose $(\theta,s)$-marginal is the one generated by $\pi$ and $\rho$. Since that
marginal is held fixed, the DM's expertise and her standalone value $\uexpert$
are unchanged, and only the relation between the AI's information and her own is
being varied.}
\end{comment}
Let $\mathcal R^{\mathrm c}(\ubar{u})$ describe the set of recommendation rules that satisfy the utility guarantee and allow an arbitrary correlation between $\hat{a}$ and $s$,
\[
  \mathcal R^{\mathrm c}(\ubar{u})\ \equiv\
  \bigl\{r:\Theta\times S\to\D(A)\ :\ \sum_{\theta\in\Theta}\sum_{s\in S}\sum_{\hat a\in A}
  \pi(\theta)\,\rho(s\mid\theta)\,r(\hat a\mid\theta,s)\,u(\hat a,\theta)\ge\ubar{u}\bigr\}.
\]

We next define $\mathcal R^{\mathrm c}_{\epsilon}(\ubar{u})$ by allowing the recommendation to depend on the signal only to a limited extent. Thus, for every $\epsilon\in[0,1]$, define\footnote{$\|\cdot\|_{TV}$ denotes the total-variation distance between two probability distributions.}
\[
  \mathcal R^{\mathrm c}_{\epsilon}(\ubar{u})\ \equiv\
  \bigl\{r\in \mathcal R^{\mathrm c}(\ubar{u}) :\ \max_{\theta,s,s'}\|r(\cdot\mid\theta,s)-r(\cdot\mid\theta,s')\|_{TV}\le\epsilon\}.
\]
For instance, we recover the conditionally-independent baseline case when $\epsilon=0$ as then $\mathcal R^{\mathrm c}_{0}(\ubar{u})=\mathcal R(\ubar{u})$, while any dependence is permitted when $\epsilon=1$ since $\mathcal R^c_{1}(\ubar{u})=\mathcal R^{\mathrm c}(\ubar{u})$.

With these modifications, the robust decision problem becomes
\begin{equation}\label{p:primal-c}
  V^{\mathrm c}_\epsilon(\ubar{u})
  =
  \max_{\sigma}\ \min_{r\in\mathcal R^{\mathrm c}_\epsilon(\ubar{u})}
  \sum_{\theta,s,\hat a,a}
  \pi(\theta)\,\rho(s\mid\theta)\,r(\hat a\mid\theta,s)\,\sigma(a\mid s,\hat a)\,u(a,\theta).
\end{equation}
\begin{comment}
    Program \eqref{p:primal-c} differs from \eqref{p:primal} in two respects. First,
the DM's payoff depends on $r$ through the entire joint distribution rather than the conditional law of $\hat a$ given $\theta$, so that her strategy
can no longer be summarized by a collection of payoff vectors
$(w^{\hat a})_{\hat a\in A}\in(W_\rho)^{|A|}$.\footnote{The reason is that the vector
$v_f$ averages $u(f(s),\theta)$ against $\rho(\cdot\mid\theta)$, which is the
conditional distribution of her signal given the state but is no longer its
conditional distribution given the state and the recommendation.} Second, since  any rule that does not depend on $s$ is admissible for every $\epsilon>0$, we have
$\mathcal R(\ubar{u})\subset\mathcal R^{\mathrm c}_\epsilon(\ubar{u})$ and therefore
$V^{\mathrm c}_\epsilon\le V$ pointwise.
\end{comment}

\begin{proposition}\label{prop:correlated}
For every expertise $\rho$ and every $\ubar{u}\in[u_0,u_F]$,
\begin{enumerate}
\item \label{it.corr.epsilon} $V^c_{\epsilon}(\ubar{u})$ is non-increasing in $\epsilon$, and for every
$\epsilon\in[0,1]$,
$\max\{\uexpert,\ubar{u}\}\le V^c_{\epsilon}(\ubar{u})\le V(\ubar{u})$.
\item \label{it.corr.substitutive} AI is substitutive if $\epsilon=1$, i.e.,  
  $V^{\mathrm c}_1(\ubar{u})=\max\{\uexpert,\ \ubar{u}\}$.
\end{enumerate}
\end{proposition}

Part \ref{it.corr.epsilon} shows that allowing correlation between signals reduces the robust value of using AI; more precisely, $V^c_{\epsilon}(\ubar{u})$ declines monotonically as
more dependence is allowed since the DM's strategy set does not
vary with $\epsilon$ while the inner minimization ranges over a larger set. In fact, allowing arbitrary correlation makes AI substitutive---this is Part \ref{it.corr.substitutive}. To see this, we derive two AI recommendation rules that hold the DM's payoff at $\max\{\uexpert,\ \ubar{u}\}$. When $\ubar{u}\le\uexpert$, the AI
\emph{echoes the DM}: it recommends the action her own signal endorses, making the AI's recommendation redundant.  When
$\ubar{u}>\uexpert$ the AI \emph{extends the DM}: with probability $t$, the AI recommends the fully informed optimal action while with probability $1-t$ it again echoes the DM, without revealing which of the two has occurred. 
%Obedience is then optimal at every pair $(s,\hat a)$ making the DM's signal redundant.
Neither construction is available under conditional
independence as they both require the recommendation to be built around the
realization of $s$. 
%In summary, allowing any dependence can make one of the signals redundant, so that the %DM optimally either ignores the AI, or delegates to the AI.

Proposition \ref{prop:correlated} identifies the settings in which human--AI robust complementarity is more or less likely to arise. Complementarity is more likely when the AI has limited access to recent or contextual information, or to information that is difficult to encode. Expertise, for example, often depends on contextual impressions formed through face-to-face interaction: a physician’s tactile assessment of a joint or abdomen; a client’s hesitation or tone in an in-person meeting; or a sound that a technician recognizes as abnormal before being able to explain why.\footnote{\cite{BattistonBlanesiVidalKirchmaier2021} show that face-to-face communication allows more payoff-relevant information to be transmitted than written communication.} In such settings, our conditionally independent baseline provides a more appropriate model of human--AI interaction. By contrast, when task inputs are readily standardized or fully captured in digital records—as in first-pass document review, transcript classification, or the triage of standardized forms—the human and AI process the same data, making the correlated-information assumption more appropriate.

\subsection{Misaligned AI}\label{subsec:misaligned}

Our view is that AI training is based on maximizing a widely-used performance metric for each particular application. In many cases, however, the DM's utility may differ from this commonly used metric.\footnote{ For instance, in medical diagnosis, the AI's recommendation bounds a minimum accuracy, sensitivity or specificity, while the physician may have her own evaluation of false positives and false negatives, or of the impact of treatment side effects. In credit underwriting and fraud detection, the AI may be certified according to predictive accuracy or a fairness criterion while the loan officer maximizes profits or, say, customer retention. In legal services, a language model may be evaluated according to factual accuracy while the lawyer cares about success probability or procedural risk.\label{fn:examples}} To study this possibility, suppose that the AI is trained to offer a recommendation guaranteeing a minimum performance $\underline{g}$ on the performance metric $g(a,\theta)\neq u(a,\theta)$. This restricts the AI's feasible recommendation rules to

\begin{equation}
\mathcal R_{g}(\underline{g}) \equiv \{ r:\Theta\to\D(A): \sum_{\theta \in \Theta,\hat{a}\in A} \pi (\theta) r(\hat{a}|\theta)g(\hat{a},\theta) \geq \underline{g}\}.
\label{eq:feasile-recommendations-multi}
\end{equation}

Changing the AI's performance metric does not change the strategy space of the DM, so the DM's robust decision problem is still given by \eqref{p:primal} if we replace $\mathcal R(\underline{u}) $ with $\mathcal R_{g}(\underline{g})$, and we can follow the same steps to derive the value function in terms of a set of admissible posterior distributions. To account for the AI misalignment, we define
\[
 \varphi_{0}^{g}(p):=\max_{a\in A}\sum_{\theta}p(\theta)g(a,\theta),
\]
which is the maximum expected performance at belief $p$.\footnote{A certificate is feasible if $\mathcal R_{g}(\underline{g})\neq\emptyset$, i.e., if $\underline{g}\le\sum_\theta\pi(\theta)\max_a g(a,\theta)$; we set $V_{u|g}(\underline{g})=+\infty$ otherwise.} We can then compute the DM's value in terms of a modified reliance floor, and characterize a modified ``Ignore'' threshold.

\begin{proposition}\label{prop:dual-misaligned}
    For every $\lambda\geq0$, define the \emph{misaligned} reliance floor,
    \begin{equation}\label{eq:reliance-floor-misaligned}
        \Gamma_{u|g}(\lambda)\equiv \mathrm{co}(\varphi_\rho-\lambda \varphi_{0}^{g}) (\pi).
    \end{equation}
    \begin{enumerate}
        \item The robust value of AI and the marginal value of its guarantee satisfy
    \begin{equation}\label{eq:value-misaligned}
        V_{u|g}(\underline{g})=\sup_{\lambda \geq0} \{\Gamma_{u|g}(\lambda)+\lambda \underline{g}\}, \: \partial V_{u|g} (\underline{g})=\{\lambda\geq0: -\underline{g}\in \partial\Gamma_{u|g}(\lambda)\}. 
    \end{equation}
    \item \label{thresholds-misaligned} The DM ignores the AI iff $\underline{g}\leq \vlow_{g}\equiv \cav_L\varphi_{0}^{g} (\pi)$.
     \end{enumerate} 
\end{proposition}

%The formal computation of the ``misaligned'' value function \eqref{eq:value-misaligned} follows a similar logic as that in Proposition \ref{prop:dual}, once we replace $\Gamma(\lambda)$ with the ``misaligned'' reliance floor $\Gamma_{u|g}(\lambda)$ defined by \eqref{eq:reliance-floor-misaligned}. 
As in the aligned case $u=g$, the value of AI is increasing and convex in its guarantee, and solves a concave problem---in this case \eqref{eq:value-misaligned}---with the optimal solution $\lambda^*$ providing the shadow value of marginally tightening the certificate---see \eqref{eq:value-misaligned}. Unlike the aligned case, however, these optimal coefficients cannot be interpreted as fractions of ``reliance'' on the AI's guarantee as we cannot ensure that $\lambda^*\in[0,1]$: $\lambda^*$ is simply the shadow conversion rate that translates the AI certificate into units of the DM's payoff. Moreover, as certification in units of $g$ cannot provide a guarantee in units of $u$, the guarantee $\underline{g}$ does not provide a bound on the DM's use of it---i.e., $V_{u|g} (\underline{g})\ngeq \underline{g}$---and we cannot establish a ``delegate'' threshold associated with $\underline{g}$. Nevertheless, as tightening the certificate can only increase $V_{u|g}$, any value of the certificate that can be attained in the ``no-rule-switch'' region $L$ must make the AI valueless, establishing the ``ignore/use'' threshold $\vlow_{g}$---see Part \ref{thresholds-misaligned}.

As the examples in footnote \ref{fn:examples} show, AI systems may be trained to simultaneously meet different performance requirements. In the Online Appendix we study robust advice from AI when the certificate $\bm{\underline{g}}=(\underline{g}_1,...,\underline{g}_K)$ incorporates multiple different criteria summarized by $K$ performance measures  $\bm{g}(a,\theta)=(g_1(a,\theta),...,g_K(a,\theta))$.

\section{Applications and Testable Implications}\label{sec:Applications}

While AI is deployed in an increasing number of sectors, we concentrate in two such environments in which professionals use AI advice to contrast our results with the findings in the empirical literature. We end by summarizing the key testable implications of our framework.

\paragraph{Medical diagnosis}

Consider a physician choosing a diagnosis or course of treatment. The AI uses an image, test, or digitized clinical record and recommends an action, while the physician can also draw on a physical examination, conversations with the patient, or other contextual information. The AI is certified on a validation population, but the physician typically does not know its complete recommendation rule.

The distinction between \emph{prescriptive} and \emph{proscriptive} experts yields a clear empirical prediction. A physician whose information mainly identifies the most likely diagnosis provides a second nomination, much like the AI. Holding standalone diagnostic ability fixed, such expertise creates relatively little complementarity. By contrast, expertise that identifies contraindications or treatments that should be avoided is naturally combined with AI advice. The corresponding robust strategy is simple: defer to the AI unless the physician's assessment rules out its recommendation. More generally, among experts with similar standalone performance, AI gains should be larger when expertise takes the form of selective vetoes rather than competing nominations.

This distinction provides a different interpretation of the radiology evidence in \citet{AgarwalMoehringRajpurkarSalz2023}. They find that contextual information improves radiologists' performance, while supplying in addition AI predictions does not improve performance on average.\footnote{They also document imperfect belief updating when the two sources are combined.} Our theory suggests that the value of context depends on \emph{what the context reveals}: clinical information that rules out diagnoses should be particularly complementary to image-based AI, whereas a second signal pointing toward the most likely diagnosis is more substitutable.

The model also predicts that complementarity should fall as the AI gains access to the physician's information---Section \ref{subsec:correlated} shows that allowing greater dependence between signals weakly lowers robust value at a given guarantee. Thus, multimodal systems incorporating clinical notes, patient history, and other information previously observed only by physicians need not monotonically increase the \emph{value of AI--human interaction}: improving the AI can simultaneously make the remaining human information more redundant. This suggests comparing human--AI gains across systems with different access to contextual information.

\paragraph{Legal services and legal aid}

The same logic applies when generative AI models propose legal arguments, draft documents, or generate analyses. The professional often knows facts that are absent from the prompt or difficult to encode: client objectives, institutional practices, previous interactions, or reputational considerations. The relevant question becomes how can the professional effectively \emph{combine} her expertise with the AI's output.

This distinction yields predictions across tasks and workers. AI is especially complementary when users can identify bad recommendations without knowing the best answer—for example, when a lawyer spots an inapplicable precedent or a programmer detects a constraint that the generated code violates. Following the analysis in Section \ref{sec:Expertise}, such users should optimally defer in many cases while vetoing recommendations that conflict with their private information.

Evidence from professional work is consistent with substantial heterogeneity of this kind. \cite{NoyZhang2023} find that generative AI reduces completion time and increases quality in professional writing tasks, with larger gains among initially weaker performers. In customer support, \cite{BrynjolfssonLiRaymond2025} find larger gains for less experienced and lower-skilled workers, and smaller—with some quality deterioration—for the most experienced. Our model cautions that these patterns need not reflect skill alone: a weaker expert with strong veto or specialized knowledge can extract more value from the same AI than a more skilled expert whose knowledge generates competing nominations. Empirically, researchers could classify workers’ private information by whether it helps them nominate, exclude, or conclusively identify alternatives, then compare the effects of identical AI assistance across groups. The model predicts larger gains as expertise shifts from competing nomination to selective veto, with the greatest complementarity arising from a specialized “reveal-or-nothing” expert, holding standalone value fixed.

Finally, these predictions also distinguish robust complementarity from simple level effects in productivity: generative AI produces substantial gains on professional writing tasks (\cite{NoyZhang2023}) and coding tasks (\cite{PengEtAl2023})---although such gains may be task-specific (\citet{DellAcquaEtAl2026})---but such treatment effects do not by themselves reveal whether AI is complementary. The theory instead suggests measuring how gains vary with the information available uniquely to the worker, whether that information supports nomination or veto, the overlap between human and AI inputs, and the availability of abstention.

\paragraph{Empirical predictions}

While our framework is primarily normative, there are several testable implications of our model. 
\begin{enumerate}
\item \emph{Complementarity is strongest when experts hold contextual information unavailable to the AI}. That is, information overlap erodes robust complementarity. This is highlighted by Section \ref{subsec:correlated}
in which conditional independence provided the largest gain from AI.

\begin{comment}
    \item The same model can accommodate \emph{variations in usage across tasks in human-AI interactions}. For instance, \citet{DellAcquaEtAl2026} study consultants and find large gains in productivity and quality on tasks within AI's frontier, but worse performance on tasks outside that frontier.  This \emph{jagged-edge} finding is consistent with a task-dependent guarantee, such that the same AI not only provides a different task-dependent guarantee, but our model predicts a different use by the same expert when moving across tasks.
\textcolor{red}{XXX among the four I think this one is a bit over-streched. As the main content of the finding (jagged-edge or task-dependent guarantee) has nothing to do with our model.}

\end{comment}

\item For a given form of expertise, \emph{less-skilled workers benefit more from improvements in AI}. An increase in the guarantee \(\ubar{u}\) raises value at rate \(\lambda^*\) (Proposition \ref{prop:V_u}); because less-skilled experts are more likely to delegate to the AI, \(\lambda^*=1\) for them. This prediction is consistent with \citet{BrynjolfssonLiRaymond2025}, who find that generative AI disproportionately benefits novice and low-skill workers. 

\item AI adoption can \emph{increase productivity dispersion of AI-assisted DMs}, even if they begin with the same skill level. This is the main implication of our key finding in Section \ref{sec:Expertise}---i.e., the form of expertise determines the value of AI.

\end{enumerate}

\section{Conclusion}\label{sec:Conclusion}

This paper develops a theory of how an informed decision maker should use recommendations from an under-specified AI system whose advice is certified to offer a minimum guaranteed payoff. This guarantee dictates the mode of human-AI interaction: when the guarantee is low, the decision maker ignores the AI; at intermediate guarantees, she combines the recommendation with her private information; and when the guarantee is sufficiently high, she delegates to the AI. The decision maker's problem can also be recast as one of optimal reliance: increasing reliance imports more of the AI's certified performance but reduces the recommendation-independent security tied to the decision maker's own expertise. Optimal reliance therefore measures the marginal value of improving the AI's guarantee.

A central finding is that the same AI can generate different productivity gains among experts who perform equally well without it. Experts that exercise more selective vetoes generate greater value, while specialized experts who receive conclusive information on some cases and no information on others provide the best match for the AI. This finding implies that AI adoption can increase the dispersion of productivity among otherwise similarly skilled professionals. These results suggest that the design and evaluation of human-AI systems should consider how workers' expertise complements the AI system, rather than comparing human and AI performance in isolation.

Several directions for further work appear promising. One is to endogenize certification by studying how performance metrics or guarantee levels are chosen when certification is costly or model providers have strategic incentives. Moreover, the theory invites empirical work that classifies expertise as nominative, veto-based, or specialized; measures information overlap between humans and AI; and tests whether these features predict adoption, reliance, and productivity gains. Such evidence could also inform how organizations assign AI systems to workers and redesign tasks to exploit human-AI complementarities.

\bibliographystyle{aer}
\bibliography{literature}

\appendix
\section*{Appendix}

\begin{proof}[Proof of Lemma \ref{lem:bp}]

Because the objective in \eqref{p:primal} is bilinear in $((w^{\hat a})_{\hat a \in A},r)$ and the feasible sets are convex and compact, Sion's minimax theorem allows the order of maximization and minimization to be interchanged. Thus, we obtain \eqref{p:persuasion} from \eqref{p:primal}.

To ease notation, define
\[
  J(r)\equiv \max_{(w^a)_{\hat a \in A}} \, \sum_{\theta, a} \pi(\theta) r(\hat
  a | \theta) w^{\hat a}(\theta),
\]
so that
$V(\ubar{u}) = \min_{r \in \mathcal{R}(\ubar{u})} J(r)$. We now show that
$V(\ubar{u})=B(\ubar{u})$. 

First, for every $r\in\mathcal R(\ubar{u})$, let
$q_a\equiv\sum_\theta\pi(\theta)r(a\mid\theta)$.
For each $a$ with $q_a>0$, define the posterior belief $p_a(\theta)\equiv
\frac{\pi(\theta)r(a\mid\theta)}{q_a}$. The recommendation rule $r$ induces the
Bayes-plausible distribution of posterior beliefs $
\mu_r\equiv\sum_{a:q_a>0}q_a\delta_{p_a}$,
and its best-response payoff satisfies $J(r)
=\sum_{a:q_a>0}q_a\varphi_\rho(p_a)
=\int\varphi_\rho(p)\,d\mu_r(p)$.
Since $\mu_r$ is Bayes plausible and $r$ meets the guarantee
$\ubar{u}$, we have
\[
\int\varphi_0(p)\,d\mu_r(p)
\geq
\sum_{\theta,a}\pi(\theta)r(a\mid\theta)u(a,\theta)
\geq\ubar{u},
\]
implying that $\mu_r$ is feasible for problem \eqref{eq:bp}.
Therefore, $B(\ubar{u})\leq V(\ubar{u})$.

Second, consider any $\mu$ feasible for \eqref{eq:bp}. To avoid ambiguity, fix an ordering of $A$ and let $\alpha(p)$ be the first action in $\argmax_{a\in A}\sum_\theta p(\theta)u(a,\theta)$. We can define
\[ C_a\equiv \{p:\alpha(p)=a\}, \quad q_a\equiv \int_{C_a} d\mu(p),
\]
as the set of beliefs at which $a$ is the first optimal action, and the
probability of that event according to $\mu$. If we let
$r_\mu(a|\theta)\equiv\int_{C_a}\frac{p(\theta)}{\pi(\theta)}d\mu(p)$, which is
well defined as $\pi$ has full support, then $\sum_a r_\mu(a|\theta)=\int
p(\theta)d\mu(p)/\pi(\theta)=1$ so $r_\mu$ is a recommendation rule. By
construction, for every $a$ with $q_a > 0$, action $a$ is optimal at the posterior $p_a(\theta)\equiv\int_{C_a}\frac{p(\theta)}{q_a}d\mu(p)$ so
\[
\sum_{\theta,a} \pi(\theta)r_\mu(a|\theta)u(a,\theta)=\int \varphi_0 (p)d\mu(p)\geq \ubar{u}.
\]
Hence, $r_\mu\in \mathcal R(\ubar{u})$. Since $\varphi_\rho$ is convex, applying Jensen's inequality we have 
\[
J(r_\mu)=\sum_a q_a\varphi_\rho (p_a)\leq \int\varphi_\rho (p) d\mu(p).
\]
Taking the infimum over all $\mu$ feasible under \eqref{eq:bp} shows that $V(\ubar{u})\leq B(\ubar{u})$.
\end{proof}

\begin{proof}[Proof of Proposition \ref{prop:ICD}]
By the definition of $\Delta_f$, for every $f$,
\begin{equation}\label{eq:phiell}
  \varphi_\rho(p)\ge p\cdot v_f,
  \qquad\text{with equality if and only if }p\in\Delta_f.
\end{equation}
For any Bayes-plausible $\mu$ and any $f$ with $\pi\in\Delta_f$,
$\int[\varphi_\rho(p)-p\cdot v_f]\,d\mu(p)
=\int\varphi_\rho(p)\,d\mu(p)-u_\rho$.
Since these integrands are nonnegative and $\mathcal F$ is finite,
\eqref{eq:phiell} implies that $\int\varphi_\rho\,d\mu=u_\rho$
if and only if $\supp\mu\subseteq L$.

The standard concavification and convexification representations
(\citealp{Rockafellar1970convex}, Thm.\ 17.1.5) give
\begin{align}
  \vlow&=\max_{\nu\in\Delta(L):\,\int p\,d\nu=\pi}
  \int\varphi_0(p)\,d\nu(p),\label{eq:concavification}\\
  \vhigh&=\min_{\nu\in\Delta(H):\,\int p\,d\nu=\pi}
  \int\varphi_0(p)\,d\nu(p).\label{eq:convexification}
\end{align}
Since $\varphi_0\le\varphi_\rho$ and $\varphi_\rho$ is convex, these
representations also give $\vlow\le u_\rho\le\vhigh$.
For Part~\ref{I}, Lemma~\ref{lem:bp} and the preceding equivalence show
that $V(\ubar u)=u_\rho$ if and only if there is a distribution feasible
for \eqref{eq:bp} supported on $L$. By \eqref{eq:concavification}, this
holds if and only if $\ubar u\le\vlow$.

For Part~\ref{D}, suppose $V(\ubar u)=\ubar u$ and let $\mu$ solve
\eqref{eq:bp}. Since $\varphi_\rho\ge\varphi_0$,
\[
  \ubar u=\int\varphi_\rho\,d\mu
  \ge\int\varphi_0\,d\mu\ge\ubar u.
\]
Thus $\supp\mu\subseteq H$ and $\int\varphi_0\,d\mu=\ubar u$, so
\eqref{eq:convexification} implies $\ubar u\ge\vhigh$.
Conversely, if $\ubar u\ge\vhigh$, mix a minimizer in
\eqref{eq:convexification} with the full-information distribution to
obtain a Bayes-plausible $\mu$ supported on $H$ with
$\int\varphi_0\,d\mu=\ubar u$; this is possible because
$\vhigh\le\ubar u\le u_F$. Since $\varphi_\rho=\varphi_0$ on $H$,
Lemma~\ref{lem:bp} gives $V(\ubar u)\le\int\varphi_\rho\,d\mu=\ubar u$.
Delegation gives the reverse inequality, proving
$V(\ubar u)=\ubar u$ if and only if $\ubar u\ge\vhigh$.

Finally, $V(\ubar u)\ge\max\{u_\rho,\ubar u\}$, so the two
equivalences imply $V(\ubar u)>\max\{u_\rho,\ubar u\}$ if and only if
$\vlow<\ubar u<\vhigh$, proving Part~\ref{C}.
\end{proof}

\begin{proof}[Proof of Proposition \ref{prop:comp-sub}]

 Our proof of Proposition \ref{prop:ICD}.\ref{C} showed that $V(\ubar{u})>\max\{\ubar{u},u_{\rho}\}$ if and only if $\vlow<\ubar{u}<\vhigh$. Therefore, AI is complementary if and only if this range is non-empty, i.e., if and only if $\vlow<\vhigh$.

$(i)\Rightarrow(ii)$: if the thresholds coincide, then because $\vlow\le \uexpert\le \vhigh$, we must have $\vlow=\uexpert=\vhigh$. By Proposition \ref{prop:ICD}, $V(\uexpert)=\uexpert$.

$(ii)\Rightarrow(iii)$: if $V(\uexpert)=\uexpert$, then by Proposition \ref{prop:ICD} we have $\vlow\ge \uexpert$, and since always $\vlow\le \uexpert$, equality follows. The concavification representation then expresses $\pi$ as a mixture of points in $L$ attaining the value $\uexpert$. Because $\varphi_0\le \varphi_\rho$ and $\varphi_\rho$ is affine on $L$, each point in that representation must satisfy $\varphi_0=\varphi_\rho$, hence must lie in $H$.

$(iii)\Rightarrow(i)$: Since
  $\pi \in \mathrm{co}(L \cap H)$, we can express $\pi = \sum_i
  \alpha_i p_i$ where each $p_i \in L \cap H$ and $\alpha_i \geq 0$
  with $\sum_i \alpha_i = 1$. Then, by definitions of $\ubar{v}$ and $\bar{v}$,
  we know $\ubar{v} \geq \sum_i \alpha_i \varphi_0(p_i) = \sum_i \alpha_i
  \varphi_{\rho}(p_i) \geq \bar{v}$. Since $\ubar{v} \leq \bar{v}$,
  \ref{itm:eq_thresholds} holds.
\end{proof}

\begin{proof} [Proof of Lemma \ref{lem:detailfree}]
Write
\begin{equation}\label{eq:standalone}
  u_{\mathrm{AI}}(r)\ \equiv\ \sum_{\theta\in\Theta}\sum_{a\in A}
  \pi(\theta)\,r(a\mid\theta)\,u(a,\theta),
\end{equation}
for the AI's \emph{standalone value} under rule $r$---i.e., the ex ante payoff from
mechanically following its recommendation. Its certificate can then be expressed as $u_{\mathrm{AI}}(r)\ge\ubar{u}$, so that
$\mathcal R(\ubar{u})=\{r:u_{\mathrm{AI}}(r)\ge\ubar{u}\}$. For \emph{every} recommendation rule
$r:\Theta\to\D(A)$,
\begin{equation}\label{eq:decomposition}
  \sum_{\theta\in\Theta,\,\hat a\in A}\pi(\theta)\,r(\hat a\mid\theta)\,w^{\hat a}(\theta)
  \ =\ \pi\cdot\kappa\ +\ \lambda\,u_{\mathrm{AI}}(r),
\end{equation}
and the inequality $\ge$ holds for every strategy clearing the $(\kappa,\lambda)$-hedge. Substituting $w^{\hat a}=\kappa+\lambda u^{\hat a}$ and using
$\sum_{\hat a}r(\hat a\mid\theta)=1$ for every $\theta$,
\[
  \sum_{\theta,\hat a}\pi(\theta)r(\hat a\mid\theta)w^{\hat a}(\theta)
  =\sum_{\theta}\pi(\theta)\kappa(\theta)\sum_{\hat a}r(\hat a\mid\theta)
  +\lambda\sum_{\theta,\hat a}\pi(\theta)r(\hat a\mid\theta)u(\hat a,\theta)
  =\pi\cdot\kappa+\lambda\,u_{\mathrm{AI}}(r);
\]
and replacing the first equality by \eqref{eq:clears} gives the inequality version.
The final claim follows from $\lambda\ge0$ and $u_{\mathrm{AI}}(r)\ge\ubar{u}$ on
$\mathcal R(\ubar{u})$.
\end{proof}

\begin{proof}[Proof of Proposition \ref{prop:dual}]
Monotonicity is immediate from \eqref{eq:bp}: as $\ubar{u}$ rises the
feasible set shrinks, so the minimum weakly increases. For convexity, if $\mu_i$
is feasible for $\ubar{u}_i$ then $\beta\mu_1+(1-\beta)\mu_2$ is feasible for
$\beta\ubar{u}_1+(1-\beta)\ubar{u}_2$ and the objective is linear in $\mu$, so
\[
  V\bigl(\beta\ubar{u}_1+(1-\beta)\ubar{u}_2\bigr)
  \le\beta V(\ubar{u}_1)+(1-\beta)V(\ubar{u}_2).
\]

To prove \eqref{p:dual}, fix a strategy $(w^{\hat a})_{\hat a\in A}\in(W_\rho)^{|A|}$ and
consider the inner minimization in \eqref{p:primal}. It is a linear program: it is linear in
$r$ with a linear payoff-guarantee constraint and linear normalizations
$\sum_{\hat a}r(\hat a\mid\theta)=1$. Assigning the multiplier $\lambda\ge0$ to
the former and $\pi(\theta)\kappa(\theta)$ to the latter, its dual is
\begin{equation}\label{eq:inner-dual}
  \max_{\kappa\in\R^{|\Theta|}, \lambda\ge0}
  \Bigl\{\ \pi\cdot\kappa+\lambda\ubar{u}\ :\
  \kappa(\theta)+\lambda\,u(\hat a,\theta)\le w^{\hat a}(\theta)\ \
  \forall(\theta,\hat a)\ \Bigr\},
\end{equation}
where for each $(\theta,\hat a)$ we divided the dual constraint by
$\pi(\theta)>0$. Therefore, the collection of these constraints implies that $(w^{\hat a})$ clears the hedge
$(\kappa,\lambda)$. Both programs are feasible with finite value, so strong
duality applies and their values coincide. Maximizing over
$(w^{\hat a})_{\hat a\in A}\in(W_\rho)^{|A|}$ on both sides, and noting that for
fixed $(\kappa,\lambda)$ some $(w^{\hat a})\in(W_\rho)^{|A|}$ clears the hedge if
and only if $\kappa+\lambda u^{\hat a}\in W_\rho^{-}$ for every $\hat a$---and,
since $W_\rho^{-}$ is convex and $W_0=\co\{u^{a}:a\in A\}$, some $(w^{\hat a})$ clears the hedge if and only if
$\kappa+\lambda W_0\subseteq W_\rho^{-}$---gives $V(\ubar{u})=\sup_{\lambda\ge0}\{\Gamma(\lambda)+\lambda\ubar{u}\}$.

Finally, we justify our restriction to $\lambda\leq1$ in \eqref{p:dual}. Let $M\equiv(M_\theta )_{\theta\in\Theta} $ with $M_\theta=\max_{a}u(a,\theta)$ the maximum utility achieved in state $\theta$ and $a^*(\theta)$ a maximizer. Feasibility of an affine hedge implies that $\kappa(\theta)+\lambda u(a,\theta)\leq M_\theta$, and, in particular, for every $\theta$
\[
\kappa(\theta)+\lambda u(a^*(\theta),\theta)=\kappa(\theta)+\lambda M_\theta\leq M_\theta \Longrightarrow \kappa(\theta)\leq (1-\lambda) M_\theta.
\]
Taking expectations, and noting that for a feasible guarantee $\ubar{u} \leq u_F$, then whenever $\lambda\geq 1$,
\[
\pi\cdot\kappa+\lambda \ubar{u} \leq (1-\lambda) u_F+\lambda \ubar{u}=\ubar{u}+(1-\lambda)(u_F-\ubar{u})\leq \ubar{u}. 
\]
Therefore, $\lambda\geq 1$ is weakly dominated by $\lambda=1$ when maximizing \eqref{p:dual}.

To see that the optimal affine hedge also solves \eqref{p:primal}, let $(w^{\hat a})$ be any maximizer of \eqref{p:primal}. By the displayed
duality its worst-case value $V(\ubar{u})$ equals the value of
\eqref{eq:inner-dual}; any maximizer $(\kappa,\lambda)$ of the latter is feasible and achieves value $V(\ubar{u})$, hence it is optimal. Conversely, if $(\kappa^{*},\lambda^{*})$ is an optimal hedge and $(w^{\hat a})\in(W_\rho)^{|A|}$ clears it, then
Lemma~\ref{lem:detailfree} gives a worst-case value of at least
$\pi\cdot\kappa^{*}+\lambda^{*}\ubar{u}=V(\ubar{u})$, so $(w^{\hat a})$ is
optimal. If $\kappa^{*}+\lambda^{*}u^{\hat a}\in W_\rho$ for every $\hat a$
then the affine hedge is itself an element of $(W_\rho)^{|A|}$, and it clears
itself. The payoff expression is \eqref{eq:decomposition}.

We now provide some properties of the reliance floor $\Gamma(\lambda)$. First, note that $\Gamma(\lambda)$ is concave, so that \eqref{p:dual} is a concave program. If $(\kappa_i,\lambda_i)$ is feasible in \eqref{eq:reliance_floor} for $i=1,2$ then for $\beta\in[0,1]$,
\[
  \bigl(\beta\kappa_1+(1-\beta)\kappa_2\bigr)
  +\bigl(\beta\lambda_1+(1-\beta)\lambda_2\bigr)u^{a}
  \in W_\rho^{-}\qquad\text{for every }a,
\]
because $W_\rho^{-}$ is convex; so the feasible set is convex in
$(\kappa,\lambda)$ and $\Gamma$, the value of a linear objective maximized over
its $\lambda$-sections, is concave.

Second, we describe its behavior at the endpoints. At $\lambda=0$ the constraint reads $\kappa\in W_\rho^{-}$, so
$\Gamma(0)=\max_{w\in W_\rho}\pi\cdot w=\uexpert$. At $\lambda=1$,
$\kappa=\mathbf 0$ is feasible because $W_0\subseteq W_\rho\subseteq W_\rho^{-}$,
so $\Gamma(1)\ge0$; and \eqref{p:dual} evaluated at $\ubar{u}=u_F$ gives
$\Gamma(1)+u_F\le V(u_F)=u_F$ by Proposition~\ref{prop:ICD}\ref{D}, so
$\Gamma(1)\le0$.

\end{proof}

\begin{proof}[Proof of Proposition \ref{prop:V_u}]
\emph{(i)} By \eqref{p:dual}, $V$ is the pointwise supremum over $\lambda\ge0$ of
the affine functions $\ubar{u}\mapsto\Gamma(\lambda)+\lambda\ubar{u}$, i.e.\ the
convex conjugate of $-\Gamma$ extended by $+\infty$ on $\lambda<0$. Note that the
derivative of $\Gamma(\lambda)+\lambda\ubar{u}$ in $\ubar{u}$ is $\lambda$. The subdifferential formula for supremum functions (Theorem 2.93 in \cite{MordukhovichNam2014}) gives $\partial V(\ubar{u})=\co\Lambda^{*}(\ubar{u})$ for $u_0<\ubar u<u_F$; and
$\Lambda^{*}(\ubar{u})$ is already convex because $\Gamma$ is concave, so
$\partial V(\ubar{u})=\Lambda^{*}(\ubar{u})$ there. At $u_0$ and $u_F$, the subdifferential of $V$ on $[u_0,u_F]$ also contains the normal directions $(-\infty,0)$ and $(1,\infty)$, respectively, which the intersection with $[0,1]$ removes.

\emph{(ii)} Since $\Gamma(0)=\uexpert$ and $\Gamma(1)=0$,
$0\in\Lambda^*(\ubar u)$ if and only if $V(\ubar u)=\uexpert$, and
$1\in\Lambda^*(\ubar u)$ if and only if $V(\ubar u)=\ubar u$.
The objective $\Gamma(\lambda)+\lambda\ubar u$ is concave on $[0,1]$,
so these conditions are equivalent to
$\ubar u\le-\Gamma'_+(0)$ and $\ubar u\ge-\Gamma'_-(1)$, respectively.
These cutoffs lie in $[u_0,u_F]$: optimality of $0$ at $u_0$ and of $1$
at $u_F$ gives the outer bounds, while concavity gives
$-\Gamma'_+(0)\le\uexpert\le-\Gamma'_-(1)$.
Proposition~\ref{prop:ICD} therefore identifies
$\vlow=-\Gamma'_+(0)$ and $\vhigh=-\Gamma'_-(1)$.

Finally, concavity implies that $\Gamma'_+(0)=\Gamma'_-(1)$ if and only
if $\Gamma$ is affine on $(0,1)$. Thus $\vlow=\vhigh$ if and only if
$\Gamma$ is affine there, and Proposition~\ref{prop:comp-sub} completes
the proof.
\end{proof}

\begin{proof}[Proof of Proposition \ref{prop:reliance_floor}]
Recall that $\varphi_0$ and $\varphi_\rho$ are the support functions of $W_0$ and
$W_\rho$. Because $W_\rho^{-}=W_\rho+\R_{-}^{|\Theta|}$, only nonnegative normals
matter and
\[
  W_\rho^{-}=\bigcap_{q\ge0}\bigl\{x\in\R^{|\Theta|}:q\cdot x\le\varphi_\rho(q)\bigr\}.
\]
Hence
\[
  \kappa+\lambda W_0\subseteq W_\rho^{-}
  \iff
  q\cdot\kappa+\lambda\,\varphi_0(q)\le\varphi_\rho(q)\quad\forall q\ge0,
\]
and normalizing $q$ to a belief $p\in\D(\Theta)$---all three terms are homogeneous
of degree one---yields
\[
\Gamma(\lambda)= \max_{\kappa\in \mathbb{R}^{|\Theta|}}\Bigl\{
\sum_{\theta \in \Theta} \pi(\theta)\kappa(\theta): 
p\cdot \kappa+\lambda \varphi_0 (p) \leq  \varphi_\rho (p), \forall p\in \Delta(\Theta) \Bigr\}.
\]
A feasible $\kappa$ is thus
exactly a linear minorant of $\varphi_\rho-\lambda\varphi_0$ on $\D(\Theta)$, so
the maximum of $\pi\cdot\kappa$ over feasible $\kappa$ is the value at $\pi$ of
the convex envelope of $\varphi_\rho-\lambda\varphi_0$. The final expression in
\eqref{eq:convex_envelope} is the standard representation of the convex envelope
of a continuous function on $\D(\Theta)$ as the infimum of its expectation over
Bayes-plausible distributions.
\end{proof}

\paragraph{Proofs for Section \ref{sec:Expertise}}\label{app:expertise}

Throughout, $\rho_k$ is the graded expert of \cref{def:graded} with
$k\in\{1,\dots,N-1\}$ and $\uexpert\in(u_0,1/k]$. Write
$h\equiv\uexpert$, $\ell\equiv(1-kh)/(N-k)$, and
$\eta\equiv N/\binom Nk$, so that $h>\ell\ge0$ and
$kh+(N-k)\ell=1$. The binomial identities give
$\sum_Q\rho_k(Q\mid\theta)=kh+(N-k)\ell=1$ and
$\Pr(Q)=1/\binom Nk$, verifying the signal structure and the posteriors in
\cref{def:graded}. Each posterior has maximal entry $h$, so
$\varphi_{\rho_k}(\pi)=h=\uexpert$.

\paragraph{The defer-or-veto rule.}
Write $d^*$ for the rule defined in the main text:
\begin{equation}\label{eq:dstar-k}
  d^{*}(\hat a,Q)=
  \begin{cases}
    \delta_{\hat a}, & \hat a\in Q,\\[4pt]
    \mathrm{Unif}(Q), & \hat a\notin Q.
  \end{cases}
\end{equation}

\begin{lemma}[Defer-or-veto is an affine hedge]\label{lem:hedge-k}
The strategy $d^{*}$ of \eqref{eq:dstar-k} induces the payoff vectors
$w^{\hat a}=\kappa_k+\lambda^{*}_k u^{\hat a}$, where
\begin{equation}\label{eq:kappalambda-k}
  \kappa_k=\frac{\uexpert(N-k)}{N-1}\,\mathbf 1,
  \qquad
  \lambda^{*}_k=\frac{\uexpert N(k-1)}{N-1}\ \in[0,1).
\end{equation}
\end{lemma}

\begin{proof}[Proof of \cref{lem:hedge-k}]
Counting the sets containing $\hat a$, and those containing $\theta$ but
not $\hat a$, gives
\[
  w^{\hat a}(\hat a)=\tbinom{N-1}{k-1}\eta h=kh,
  \qquad
  w^{\hat a}(\theta)=\tbinom{N-2}{k-1}\frac{\eta h}{k}
  =\frac{h(N-k)}{N-1}\quad(\theta\ne\hat a).
\]
Their difference gives $\lambda_k^*$, and $h\le1/k$ implies
$\lambda_k^*\le N(k-1)/(k(N-1))<1$. Since these vectors are implemented
by $d^*$, it is an exact affine hedge. Moreover,
$\pi\cdot\kappa_k=h-\lambda_k^*u_0$, so \cref{lem:detailfree} gives the
guarantee $h+\lambda_k^*(\ubar u-u_0)$.
\end{proof}

\begin{proof}[Proof of \cref{prop:expertise}]
\emph{The reliance floor.} We first show that
\begin{equation}\label{eq:gamma-k}
  \Gamma(\lambda)=\min\bigl\{\,\uexpert-\lambda u_0,\ (1-\lambda)v_k\,\bigr\},
  \qquad \lambda\in[0,1].
\end{equation}
Note that $v_k=h/(h+(N-1)\ell)\in(u_0,1]$. For each category $a$, define
the belief $p^a$ by $p^a(a)=v_k$ and
$p^a(\theta)=(1-v_k)/(N-1)$ for $\theta\ne a$.
Since $v_k\ell=h(1-v_k)/(N-1)$, for every $Q$ and $\theta\ne a$,
\[
  p^a(a)\rho_k(Q\mid a)\ge\eta v_k\ell
  =\eta h\frac{1-v_k}{N-1}
  \ge p^a(\theta)\rho_k(Q\mid\theta).
\]
Thus, choosing $a$ is optimal regardless of the private signal, and
$\varphi_{\rho_k}(p^a)=\varphi_0(p^a)=v_k$.
The distributions $\delta_\pi$ and $N^{-1}\sum_a\delta_{p^a}$ are both
Bayes plausible. Evaluating \eqref{eq:convex_envelope} at these
distributions gives
\[
  \Gamma(\lambda)\le
  \min\{h-\lambda u_0,\ (1-\lambda)v_k\}.
\]
By \cref{lem:hedge-k} and the identity
$\pi\cdot\kappa_k=h-\lambda_k^*u_0=(1-\lambda_k^*)v_k$, this bound is
attained at $\lambda=\lambda_k^*$. Since $\Gamma$ is concave,
$\Gamma(0)=h$, and $\Gamma(1)=0$, it lies above the chords joining
these three points. These chords are precisely the two branches on the
right-hand side of \eqref{eq:gamma-k}, proving the formula. When $k=1$,
$\lambda_k^*=0$ and the first branch reduces to a point; when $kh=1$,
$\ell=0$ and $v_k=1$, and the same argument applies.

\emph{Value function and optimality of $d^*$.} By \cref{prop:dual}, we
maximize $\Gamma(\lambda)+\lambda\ubar u$ over $\lambda\in[0,1]$.
On $[0,\lambda_k^*]$ the objective is
$h+\lambda(\ubar u-u_0)$, which is nondecreasing. On
$[\lambda_k^*,1]$ it is $v_k+\lambda(\ubar u-v_k)$.
Hence $\lambda_k^*$ is optimal for $\ubar u\le v_k$, while $\lambda=1$
is optimal for $\ubar u\ge v_k$, giving \eqref{eq:Vk}.
By \cref{lem:hedge-k}, $d^*$ attains the first value and is therefore
an optimal affine hedge for every $\ubar u\in[u_0,v_k]$.

\emph{Thresholds.} For $k=1$, $\lambda_1^*=0$ and $v_1=h$, so
\eqref{eq:Vk} becomes $V_1(\ubar u)=\max\{h,\ubar u\}$ and
$\vlow=\vhigh=h$. For $k\ge2$, $\lambda_k^*>0$ and
$v_k-h=\lambda_k^*(v_k-u_0)>0$. The value in \eqref{eq:Vk} exceeds
$h$ whenever $\ubar u>u_0$, and exceeds $\ubar u$ exactly when
$\ubar u<v_k$. Thus $\vlow=u_0$ and $\vhigh=v_k$.
Optimal reliance is $\partial V_k(\ubar u)=\{\lambda_k^*\}$ on
$(\vlow,\vhigh)$ by \cref{prop:V_u}(i).
\end{proof}

\begin{proof}[Proof of Corollary~\ref{it.value_increasing_k}]
  \emph{monotonicity in $k$.}
Holding $\uexpert$ fixed,
$\lambda^{*}_k=\uexpert N(k-1)/(N-1)$ is strictly increasing
in $k$. Hence, for $k'>k$, we have
$\lambda^{*}_{k'}>\lambda^{*}_k$.
Since $\ubar u\geq u_0$, \eqref{eq:Vk} gives
\[
V_{k'}(\ubar u)
=\max\bigl\{
\uexpert+\lambda^{*}_{k'}(\ubar u-u_0),\,
\ubar u
\bigr\}
\geq\max\bigl\{
\uexpert+\lambda^{*}_k(\ubar u-u_0),\,
\ubar u
\bigr\}
=V_k(\ubar u).\qedhere
\]
\end{proof}

Define the \emph{full-information value function},
\[
  \varphi_F(p)\equiv \sum_{\theta\in\Theta}p(\theta)\max_{a\in A}u(a,\theta),
\]
which pointwise dominates any other value function $\varphi_0\le\varphi_\rho\le\varphi_F$.

\begin{lemma}[Value of conclusive expertise]\label{lem:conclusive-value}
$\varphi_{\rho^\star}=q\,\varphi_F+(1-q)\,\varphi_0$, and for all
$\ubar u\in[u_0,u_F]$,
\[
  V_{\rho^\star}(\ubar u)=q\,u_F+(1-q)\,\ubar u .
\]
\end{lemma}
\begin{proof}[Proof of \cref{lem:conclusive-value}]
At any belief $p$, message $\theta$ (probability $q\,p(\theta)$) reveals the
state and yields $\max_a u(a,\theta)$, while $s_\varnothing$ (probability
$1-q$) leaves the belief at $p$ and yields $\varphi_0(p)$. Hence
$\varphi_{\rho^\star}(p)=q\sum_\theta p(\theta)\max_a u(a,\theta)+(1-q)\varphi_0(p)
=q\,\varphi_F(p)+(1-q)\varphi_0(p)$; evaluating at $\pi$ gives
$\varphi_{\rho^\star}(\pi)=q\,u_F+(1-q)u_0=u$, so $\rho^\star\in\mathcal E(u)$.
For any Bayes-plausible $\mu$, linearity of $\varphi_F$ gives
$\int\varphi_F\,d\mu=\varphi_F(\pi)=u_F$. Therefore
\[
  V_{\rho^\star}(\ubar u)=\min_{\mu}\Bigl\{q\,u_F+(1-q)\textstyle\int\varphi_0\,d\mu:\ \int\varphi_0\,d\mu\ge\ubar u\Bigr\}
  =q\,u_F+(1-q)\,\ubar u,
\]
since $1-q\ge 0$ drives $\int\varphi_0\,d\mu$ to its lower bound $\ubar u$, which
is attainable by mixing $\delta_\pi$ (value $u_0$) and the full-information
distribution $\mu_F\equiv\sum_\theta\pi(\theta)\,\delta_{\theta}$ (value $u_F$).
\end{proof}

\begin{proof}[Proof of \cref{prop:best-expertise}]

Fix $\rho\in\mathcal E(u)$. The function $V_\rho$ is convex
(see \cref{prop:dual}). We evaluate its endpoints.

\emph{Left endpoint.} For $\ubar u=u_0$ the guarantee constraint is vacuous:
$\int\varphi_0\,d\mu\ge\varphi_0(\pi)=u_0$ holds for every Bayes-plausible $\mu$
by convexity of $\varphi_0$. Hence
$V_\rho(u_0)=\min_{\mu:\,\bar\mu=\pi}\int\varphi_\rho\,d\mu=\varphi_\rho(\pi)=u$,
the minimum being attained at $\mu=\delta_\pi$.

\emph{Right endpoint.} Let $H_F\equiv\{p:\varphi_0(p)=\varphi_F(p)\}$. For
$\ubar u=u_F$, any feasible $\mu$ satisfies
$u_F\le\int\varphi_0\,d\mu\le\int\varphi_F\,d\mu=u_F$, so $\varphi_0=\varphi_F$
$\mu$-a.e., i.e.\ $\supp\mu\subseteq H_F$. On $H_F$ the sandwich
$\varphi_0\le\varphi_\rho\le\varphi_F$ collapses to $\varphi_\rho=\varphi_F$, so
$\int\varphi_\rho\,d\mu=u_F$ for every feasible $\mu$; as $\mu_F$ is feasible,
$V_\rho(u_F)=u_F$.

A convex function lies weakly below the chord joining any two points of its
graph. Applying this to the endpoints $(u_0,u)$ and $(u_F,u_F)$ and using
\cref{lem:conclusive-value} gives $V_\rho(\ubar u)\le q\,u_F+(1-q)\,\ubar u=V_{\rho^\star}(\ubar u)$.
\end{proof}

The construction is the \emph{asymmetric prescriptive simplex}. Write
$r_\theta:=\frac{1-u}{u}\cdot\frac{\pi_\theta}{1-\pi_\theta}\in(0,1)$, the bound
holding because $\pi_\theta\le\pi_1<u$. The DM's expertise is the direct signal
recommending $j\in\{1,\dots,N\}$ according to
\[
  \rho(j\mid\theta)=
  \begin{cases}
    w_j\,\dfrac{u}{\pi_j}, & \theta=j,\\[8pt]
    w_j\,\dfrac{1-u}{1-\pi_j}, & \theta\neq j,
  \end{cases}
  \qquad
  w_j:=\frac{\pi_j(1-\pi_j)/(u-\pi_j)}{\sum_k \pi_k(1-\pi_k)/(u-\pi_k)} .
\]
Recommendation $j$ induces the posterior $f^{(j)}$ with $f^{(j)}_j=u$ and
$f^{(j)}_\theta=(1-u)\frac{\pi_\theta}{1-\pi_j}$ for $\theta\neq j$: a belief that
nominates $j$ at confidence exactly $u$ and spreads the residual mass in proportion
to the prior. At a uniform prior the valleys equalize and this is precisely the
symmetric prescriptive signal of \cref{sec:model}.
\begin{proof}[Proof of \cref{prop:worst-matching}]
\emph{Step 1 (well posed, value $u$).} Each $w_j>0$ because $u>\pi_k$ for all $k$,
and $\sum_j w_j f^{(j)}=\pi$, so $\{f^{(j)},w_j\}$ is Bayes-plausible and the columns
of $\rho$ sum to one. Each $f^{(j)}$ peaks at state $j$: indeed, for every
$\theta\neq j$, the inequality
$u>(1-u)\pi_\theta/(1-\pi_j)$ follows from
$u>\pi_1\geq\pi_\theta$. Hence
$\varphi_0(f^{(j)})=u$ and $u_\rho=\sum_j w_j\varphi_0(f^{(j)})=u$, i.e., $\rho\in\mathcal E(u)$.

\emph{Step 2 (the worthless region).} Write $a_j=\rho(j\mid j)$ and
$b_j=\rho(j\mid\theta)$ for $\theta\neq j$, so $b_j/a_j=r_j$. At belief $p$,
recommendation $j$ leaves action $a$ optimal iff
$p_a\rho(j\mid a)\ge p_\theta\rho(j\mid\theta)$ for all $\theta$. For $j=a$ this
reads $p_\theta\le p_a/r_a$; for $j\neq a$ it reads $p_j\le r_j p_a$ together with
$p_a\ge p_\theta$. As $r_\theta<1<1/r_a$, the binding constraint on each
$\theta\neq a$ is $p_\theta\le r_\theta p_a$, which already implies $a$ is modal.
Therefore
\[
  H=\bigcup_a\Delta_a,\qquad
  \Delta_a=\{p:\ p_\theta\le r_\theta\,p_a\ \ \forall\theta\neq a\}.
\]

\emph{Step 3 (the worst-case AI).} For each state $a$ take the inner vertex of
$\Delta_a$,
\[
  g^{(a)}_a=\Bigl(1+\textstyle\sum_{\theta\neq a}r_\theta\Bigr)^{-1},\qquad
  g^{(a)}_\theta=r_\theta\,g^{(a)}_a\ \ (\theta\neq a),
\]
and let $\mu=\sum_a\omega_a\,\delta_{g^{(a)}}$ with $\omega_a:=u\,\pi_a/g^{(a)}_a$.
Each $g^{(a)}\in\Delta_a\subseteq H$ (its cone constraints hold with equality) and
$\varphi_0(g^{(a)})=g^{(a)}_a$ since $r_\theta<1$. The atom masses obey
$\omega_a g^{(a)}_a=u\pi_a$, so for every state $\gamma$,
\[
  \sum_a\omega_a g^{(a)}_\gamma
  =\underbrace{\omega_\gamma g^{(\gamma)}_\gamma}_{u\pi_\gamma}
   +\sum_{a\neq\gamma}\omega_a\,r_\gamma g^{(a)}_a
  =u\pi_\gamma+r_\gamma\,u(1-\pi_\gamma)
  =u\pi_\gamma+(1-u)\pi_\gamma=\pi_\gamma,
\]
where the last line uses $r_\gamma\,u(1-\pi_\gamma)=(1-u)\pi_\gamma$. Hence $\mu$ is
Bayes-plausible (summing over $\gamma$ gives $\sum_a\omega_a=1$, with each
$\omega_a>0$), and its mean value is
\[
  \int\varphi_0\,d\mu=\sum_a\omega_a\,\varphi_0(g^{(a)})=\sum_a\omega_a g^{(a)}_a
  =\sum_a u\pi_a=u.
\]

\emph{Step 4 (conclusion).} Any $\mu$ feasible for $V_\rho(u)$ obeys
$\int\varphi_\rho\,d\mu\ge\int\varphi_0\,d\mu\ge u$, since $\varphi_\rho\ge\varphi_0$
pointwise; so $V_\rho(u)\ge u$. The $\mu$ just constructed is feasible, is
supported on $H$ where $\varphi_\rho=\varphi_0$, and has
$\int\varphi_\rho\,d\mu=\int\varphi_0\,d\mu=u$, so $V_\rho(u)=u$. Since $V_\rho$ is
convex with $V_\rho(u)=u$ and $V_\rho(u_F)=u_F$, and $V_\rho(\ubar u)\ge\ubar u$
everywhere, it equals the $45^\circ$ line on $[u,u_F]$ and is flat at $u$ on
$[u_0,u]$: that is, $V_\rho(\ubar u)=\max\{u,\ubar u\}$.
\end{proof}

\begin{proof}[Proof of Proposition \ref{prop:correlated}]
Let
\[
  U(\sigma,r)\ \equiv\ \sum_{\theta,s,\hat a,a}
  \pi(\theta)\rho(s\mid\theta)r(\hat a\mid\theta,s)\sigma(a\mid s,\hat a)u(a,\theta)
\]
represent the objective in \eqref{p:primal-c}. Let $f_\rho\in\mathcal F$ satisfy
$f_\rho(s)\in\argmax_{a\in A}\sum_\theta\pi(\theta)\rho(s\mid\theta)u(a,\theta)$
for every $s\in S$ and let $f_F:\Theta\to A$ satisfy
$f_F(\theta)\in\argmax_{a\in A}u(a,\theta)$. Thus, $f_\rho$ and $f_F$ are optimal standalone and full-information decision rules, so that $\uexpert=\sum_{\theta,s}\pi(\theta)\rho(s\mid\theta)
u(f_\rho(s),\theta)$ and $u_F=\sum_\theta\pi(\theta)u(f_F(\theta),\theta)$.

Part \ref{it.corr.epsilon}. First, selecting $f_\rho$ provides $\uexpert$ while following the AI recommendation guarantees $\ubar{u}$ for every $r\in\mathcal R^{\mathrm c}(\ubar{u})$. This proves the lower bound. To prove the upper bound, note that for any $0<\epsilon\leq1$, $\mathcal R(\ubar{u})=\mathcal R^{\mathrm c}_{0}(\ubar{u}) \subseteq \mathcal R^{\mathrm c}_{\epsilon}$. As the DM's strategy set does not change with the set of feasible AI's recommendation rule, we must then have that $V^c_{\epsilon}(\ubar{u})\le V^c_{0}(\ubar{u})=V(\ubar{u})$ for any $0<\epsilon\leq1$.

Part \ref{it.corr.substitutive}. Suppose first that $\ubar{u}\le\uexpert$ and consider the \emph{echo}
$r^{\mathrm e}(\hat a\mid\theta,s)=\mathbf 1\{\hat a=f_\rho(s)\}$, under which the
AI reproduces the action that the DM's own signal would optimally generate. It is
admissible because blindly following this recommendation yields $\uexpert\ge\ubar{u}$. As $\rho$ makes the AI recommendation redundant, we must have that $V^{\mathrm c}(\ubar{u})\le\uexpert$. Formally, for any
$\sigma$, and letting $g(a\mid s)\equiv\sigma(a\mid s,f_\rho(s))$,  we have
\[
  U(\sigma,r^{\mathrm e})
  =\sum_{\theta,s,a}\pi(\theta)\rho(s\mid\theta)g(a\mid s)u(a,\theta)
  \ \le\ \sum_{s}\max_{a\in A}\sum_{\theta}\pi(\theta)\rho(s\mid\theta)u(a,\theta)
  \ =\ \uexpert ,
\]
and therefore $V^{\mathrm c}(\ubar{u})\le\uexpert$.

Suppose now that $u_F\geq \ubar{u}>\uexpert$. In this case $\uexpert<u_F$, and for
$t\in[0,1]$ consider the \emph{extension}
\[
  r^{t}(\hat a\mid\theta,s)
  = t\,\mathbf 1\{\hat a=f_F(\theta)\}+(1-t)\,\mathbf 1\{\hat a=f_\rho(s)\},
\]
under which the AI echoes the DM's standalone choice with probability $1-t$ and recommends the full-information optimal action with probability $t$ without disclosing which of the two has occurred. Its standalone value
is $u_{\mathrm{AI}}(r^{t})=t\,u_F+(1-t)\,\uexpert$, so that
$t^{*}\equiv(\ubar{u}-\uexpert)/(u_F-\uexpert)\in(0,1]$ yields
$u_{\mathrm{AI}}(r^{t^{*}})=\ubar{u}$ and $r^{t^{*}}$ is admissible. It is straightforward to show that it is also obedient: if $\hat{a} \neq f_\rho(s)$ then $\hat{a}$
must be the optimal action given the state, while if $\hat{a} = f_\rho(s)$, $\hat{a}$ must be optimal given the definition of $f_\rho(s)$ and $r^t$. Therefore, we must have $V^{\mathrm c}(\ubar{u})\le\ubar{u}$. Combining these two bounds
with part \ref{it.corr.epsilon} proves part \ref{it.corr.substitutive}.
\end{proof}

\begin{proof}[Proof of Proposition \ref{prop:dual-misaligned}]
Fix $(w^a)_{a\in A}\in W_\rho^{|A|}$.  Replacing $\mathcal R(\ubar{u})$ with $\mathcal R_g(\underline g)$ in \eqref{p:primal}, the inner minimization over
$r\in\mathcal R_g(\underline g)$ is a linear program.  Its dual is
\begin{equation}\label{dual_misaligned}
 \max_{\kappa\in\R^{|\Theta|},\,\lambda\geq0}
 \left\{
   \pi\mathbin{\cdot}\kappa+\lambda\underline g:
   \kappa(\theta)+\lambda g(a,\theta)\leq w^a(\theta)
   \quad\forall(a,\theta)
 \right\}.                                      
\end{equation}
The primal is feasible and bounded whenever the certificate is feasible, i.e., whenever $\underline{g}\leq \sum_\theta \pi(\theta) \max_a g(a,\theta)$, so
strong duality applies.  Maximizing \eqref{dual_misaligned} over $(w^a)_a$ gives
\begin{equation}
 V_{u\mid g}(\underline g)
 =\sup_{\lambda\geq0}
   \{\Gamma_{u\mid g}(\lambda)
      +\lambda\underline g\},                   
\end{equation}
where, as in Proposition \ref{prop:reliance_floor}, we have the equivalence in
terms of support-functions, $ \Gamma_{u\mid g}(\lambda)
 =\co(\varphi_\rho-\lambda\varphi_0^g)(\pi)$.
Substituting back into the expression for $V_{u\mid g}$ proves (\ref{eq:value-misaligned}).

The function $\Gamma_{u\mid g}$ is concave in $\lambda$.  Let
\[
 \Lambda^*(\underline g)
 \equiv \argmax_{\lambda\geq0}
   \{\Gamma_{u\mid g}(\lambda)+\lambda\underline g\}.
\]
The joint dual is a finite-dimensional linear program with finite value, so
the optimum is attained. Since $V_{u\mid g}$ is the convex conjugate of
$-\Gamma_{u\mid g}$, extended by $+\infty$ for $\lambda<0$, conjugate duality
\citep[Theorem~23.5]{Rockafellar1970convex} implies $ \partial V_{u\mid
g}(\underline g) =\co\Lambda^*(\underline g)=\Lambda^*(\underline g)$,
which establishes (\ref{eq:value-misaligned}) once we realize that $\lambda\in\Lambda^*(\underline g)
 \Longleftrightarrow
 -\underline g\in\partial\Gamma_{u\mid g}(\lambda)$.

Finally, an analogue of Lemma \ref{lem:bp} is
\begin{equation}\label{eq:value_misaligned_belief}
 V_{u\mid g}(\underline g)
 =\min_{\mu}
   \left\{
      \int\varphi_\rho(p)\,d\mu(p):
      \int p\,d\mu(p)=\pi,\quad
      \int\varphi_0^g(p)\,d\mu(p)\geq\underline g
   \right\}.                                   
\end{equation}

If we let $\underline v_g\equiv\cav_L\varphi_0^g(\pi)$, then for any $\underline g\leq\underline v_g$, there is a posterior distribution supported on $L$ that is
feasible for \eqref{eq:value_misaligned_belief}, so $V_{u\mid g}(\underline g)\leq u_\rho$. Since the DM can always ignore the AI,
$V_{u\mid g}(\underline g)=u_\rho$.

Conversely, if $\underline g>\underline v_g$, every feasible posterior distribution must assign positive probability outside $L$.  Since
$L=\bigcap_{f:\,\pi\in\Delta_f}\Delta_f$, some prior-optimal $f$ satisfies
$\mu(\Delta(\Theta)\setminus\Delta_f)>0$.  Thus
\[
 \int\varphi_\rho(p)\,d\mu(p)
 >\int p\mathbin{\cdot}v_f d\mu(p)
 =\pi\mathbin{\cdot}v_f=u_\rho.\qedhere
\]
\end{proof}

\newpage

\section{Online Appendix}
In this Online Appendix, we analyze two extensions of the baseline model: (i) we allow for the certificate to incorporate multiple criteria, and (ii) we allow for a safe action in the symmetric classification examples.

\subsection{Multicriteria AI certification}\label{subsec:multicriteria}

As the examples offered in Section \ref{subsec:misaligned} show, AI systems may be trained to simultaneously meet different performance requirements--- medical systems may be certified by both sensitivity and specificity; a compliance and fraud screening system may provide guaranteed bounds on true violations and a cap on false alerts; and a legal language model may be calibrated to satisfy bounds on responsiveness, privilege, and performance on high-risk clauses. In this Section we study robust advice from AI when the certificate incorporates multiple different criteria.

Consider the following multi-criteria extension of our basic framework. There are $K$ performance measures, $g_k(a,\theta),k\in\{1,..,K\}$, summarized by $\bm{g}(a,\theta)=(g_1(a,\theta),...,g_K(a,\theta))$. We write $\bm{g}(a,p)=\sum_{\theta}p(\theta)\bm{g}(a,\theta)$ for the vector of expected performances at belief $p$ and action $a$. A certificate $\bm{\underline{g}}=(\underline{g}_1,...,\underline{g}_K)$ restricts the AI's admissible recommendation rules to

\begin{equation}
\mathcal R_{\bm{g}}(\bm{\underline{g}}) \equiv \{ r: \sum_{\theta \in \Theta,\hat{a}\in A} \pi (\theta) r(\hat{a}|\theta)\bm{g}(\hat{a},\theta) \geq \bm{\underline{g}}\}.
\label{eq:feasible-recommendations-multi}
\end{equation}

Again, we can express the DM's robust decision problem by \eqref{p:primal} if we replace $\mathcal R(\underline{u}) $ with $\mathcal R_{\bm{g}}(\bm{\underline{g}})$.
However, when translating this problem into an ``optimal reliance'' problem there is one important caveat: the AI offers a single recommendation $\hat{a}$ and its certificate is computed  for every performance metric on the basis of this \emph{common} recommendation. Therefore, we cannot appeal to the collection of support functions $\varphi_{g_k}(p)=\max_{a\in A} g_k(a,p),k\in{1,..,K},$ to summarize the set of feasible distributions; instead we define the $\bm{\lambda}$-weighted support function
\begin{equation} \label{eq:multicriteria-support}
    \varphi_{\bm{g},\bm{\lambda}} (p) \equiv \max_{a\in A} \bm{\lambda}\cdot\bm{g}(a,p).
\end{equation}

With this modification, we can express the DM's value in terms of an
appropriately modified reliance floor. A certificate $\bm{\underline{g}}$ is
feasible if $\mathcal R_{\bm{g}}(\bm{\underline{g}})\neq\emptyset$; we set
$V_{\bm{g}}(\bm{\underline{g}})=+\infty$ otherwise.

\begin{proposition}\label{prop:dual-multicriteria}
    For every $\bm{\lambda} \in \mathbb{R}_+^K$, define the \emph{multicriteria reliance floor},
    \begin{equation}
        \Gamma_{\bm{g}}(\bm{\lambda})\equiv \mathrm{co}(\varphi_\rho-\varphi_{\bm{g},\bm{\lambda}}) (\pi).
    \end{equation}
    \begin{enumerate}
        \item The robust value of AI satisfies
    \begin{equation}\label{eq:value-multicriteria}
        V_{\bm{g}}(\bm{\underline{g}})=\sup_{\bm{\lambda} \in \mathbb{R}_+^K} \{\Gamma_{\bm{g}}(\bm{\lambda})+\bm{\lambda}\cdot \bm{\underline{g}} \}.
    \end{equation}
    \item The subdifferential of the value function with respect to the guarantee satisfies
    \begin{equation}\label{eq:marginal-multicriteria}
    \partial V_{\bm{g}} (\bm{\underline{g}})=\{\bm{\lambda}\in\mathbb{R}_{+}^K: -\bm{\underline{g}} \in \partial \Gamma_{\bm{g}}(\bm{\lambda}) \}.   \end{equation}
    \end{enumerate} 
\end{proposition}

The formal computation of the multicriteria value function follows a similar logic as that of the single-criterion case in Proposition \ref{prop:dual}. The key change is that, to compute the reliance floor, we replace $\lambda \varphi_0$ with the weighted joint-performance support function $\varphi_{\bm{g},\bm{\lambda}}$. Proposition \ref{prop:dual-multicriteria} highlights the parallels between the single-criteria and multi-criteria case: the increasing and convex value of AI solves an optimal reliance problem---in this case \eqref{eq:value-multicriteria}---and the optimal reliance $\bm{\lambda}^*$ provides the shadow value of marginally tightening each performance requirement---see \eqref{eq:marginal-multicriteria}. As in the misaligned case in Section \ref{subsec:misaligned}, these optimal coefficients cannot be interpreted as fractions of ``reliance'' on the AI's guarantee as each $\lambda^*_k$ may exceed 1, and $\bm{\lambda}^*=\bm{1}$ can no longer be interpreted as delegation to the AI.

\subsection{The role of abstention in using AI advice}
\label{subsec:safe-action}

Our classification example forces the DM to commit to one of $N$
categories. However, many expert-facing systems do not always force a
hard recommendation but instead allow for a default or abstention---order
a further test, decline to file, escalate to a manager---that yields a
safe payoff regardless of the state. We show that adding such a safe
action changes how the prescriptive expert uses AI, while keeping our
main nomination-versus-exclusion logic from
Section~\ref{subsec:graded} intact.

In our classification example, augment the action set to
$A=\{0,1,\ldots,N\}$, keeping
$u(a,\theta)=\mathbf{1}\{a=\theta\}$ for $a\geq1$ and setting
$u(0,\theta)=c$ for all $\theta$. Thus, $a=0$ represents the safe
action with known payoff $c$. The presence of a safe action may allow
the prescriptive expert to effectively use both signals.

\begin{proposition}[Prescriptive expert with a safe action]
\label{prop:safe}
Consider a prescriptive expert, so that $1-\alpha>\frac{\alpha}{N-1}>0$, with a
uniform prior. Define
\[
  \underline c\equiv
  \frac{(N-1)(1-\alpha)}{2(N-1)-\alpha N}.
\]
Then, AI is complementary if and only if $\underline c<c<1-\alpha$.
\end{proposition}

Abstention restores a ``combine'' region for a prescriptive expert,
but only if its payoff is intermediate. If abstention is too
attractive, $c\geq 1-\alpha$, it is optimal at the prior regardless
of the signal, so $\underline v=\overline v=c$ and AI is
substitutive. When it is moderately attractive, the expert's
effective decision becomes ``nominate or abstain'' and abstention
represents an exclusion-like instrument. The complementarity arises
because abstention is easier to calibrate (as it provides a known
safe payoff $c$) rather than offering two competing nominations.
Finally, when abstention is weak ($c\leq\underline c$), AI is
substitutive, as in the pure-nomination baseline. We also provide full
characterizations of the optimal strategies in Lemmas
\ref{lem:safe-intermediate} and \ref{lem:safe-strong}.

\subsection{Proof of Proposition \ref{prop:dual-multicriteria}}

\begin{proof}[Proof of Proposition \ref{prop:dual-multicriteria}]
For fixed $(w^a)_{a\in A}$, replacing $\mathcal R(\ubar{u})$ with $\mathcal R_{\bm{g}}(\bm{\underline{g}})$ in \eqref{p:primal}, the
dual of the inner minimization in \eqref{p:primal} is
\begin{equation}\label{eq:dual_multicriteria}
 \max_{\kappa\in\R^{|\Theta|},\,\boldsymbol\lambda\in\R_+^K}
 \left\{
   \pi\mathbin{\cdot}\kappa
   +\boldsymbol\lambda\mathbin{\cdot}\underline{\mathbf g}:
   \kappa(\theta)+
   \boldsymbol\lambda\mathbin{\cdot}\mathbf g(a,\theta)
   \leq w^a(\theta)\quad\forall(a,\theta)
 \right\}.                                     
\end{equation}
For every feasible $\bm{\underline g}$, the primal is
feasible and bounded, so strong duality applies and the
dual optimum is attained.
Strong duality and maximization over $(w^a)_{a\in A}$ gives
\[
 V_{\mathbf g}(\underline{\mathbf g})
 =\max_{\boldsymbol\lambda\in\R_+^K}
   \left\{
      \Gamma_{\mathbf g}(\boldsymbol\lambda)
      +\boldsymbol\lambda\mathbin{\cdot}\underline{\mathbf g}
   \right\},
\]
where $\Gamma_{\mathbf g}(\boldsymbol\lambda)
 =\co\bigl(\varphi_\rho-
        \varphi_{\mathbf g,\boldsymbol\lambda}\bigr)(\pi),$ which proves \eqref{eq:value-multicriteria}. Finally, $\Gamma_{\mathbf g}$ is concave on $\R_+^K$.  If
\[
 \Lambda^*(\underline{\mathbf g})
 =\argmax_{\boldsymbol\lambda\in\R_+^K}
   \{\Gamma_{\mathbf g}(\boldsymbol\lambda)
      +\boldsymbol\lambda\mathbin{\cdot}\underline{\mathbf g}\},
\]
then the same conjugacy and concave-optimality arguments as in the proof of Proposition \ref{prop:dual-misaligned} give
\[
 \partial V_{\mathbf g}(\underline{\mathbf g})
 =\Lambda^*(\underline{\mathbf g})
 =\{\boldsymbol\lambda\in\R_+^K:
      \underline{\mathbf g}\in
      -\partial\Gamma_{\mathbf g}(\boldsymbol\lambda)\},
\]
which is \eqref{eq:marginal-multicriteria}. 
\end{proof}

\subsection{Proofs for Section \ref{subsec:safe-action}}
\label{app:safe}

\begin{lemma}\label{lem:safe-thresholds}
Let $\bar c$ be the smaller root of
\[
  (2(N-1)-\alpha N)c
  =(N-1-\alpha N)c^2+(N-1)(1-\alpha),
\]
and define
\[
  \zeta\equiv
  \frac{c\alpha}
  {(1-c)(1-\alpha)(N-1)+c\alpha}.
\]
Then the two thresholds $\vlow$ and $\vhigh$ are given by
\[
  \underline v=
  \begin{cases}
    1-\alpha, & c\leq\underline c,\\
    1-(N-1)\zeta, & \underline c<c<\bar c,\\
    c, & c \geq \bar c,\\
  \end{cases}
  \quad\text{and}\quad
  \overline v=
  \begin{cases}
    1-\alpha, & c\leq\underline c,\\
    \frac{c(1-\frac{\alpha}{N-1})}
    {c(1-\frac{\alpha}{N-1})+\alpha(1-c)},
    & \underline c<c<1-\alpha,\\
    c, & c\geq1-\alpha.
  \end{cases}
\]
\end{lemma}

\begin{proof}[Proof of \cref{lem:safe-thresholds}]
Notice that if $c\geq1-\alpha$, the safe action is optimal at the prior
regardless of the private signal. Hence $\varphi_\rho(\pi)=\varphi_0(\pi)=c$,
so $\underline v=\overline v=c$. In what follows, we focus on $c < 1 - \alpha$.

We first calculate $\underline v$. Since the decision rule
$f(s)\equiv s$ is uniquely optimal at $\pi$, the set of beliefs
at which $f$ is optimal is
\[
  \Delta_f =
  \left\{p\in\Delta(\Theta)\,\middle|\,
  \begin{array}{ll}
    1)&
    \frac{p_i(1-\alpha)}
    {p_i(1-\alpha)+(1-p_i)\frac{\alpha}{N-1}}
    \geq c,\quad\forall i,\\[9pt]
    2)&
    p_i(1-\alpha)\geq
    p_j\frac{\alpha}{N-1},\quad\forall i,j.
  \end{array}
  \right\}.
\]
By the definition of $\underline v$, we have
$\underline v=\cav_{\Delta_f}\varphi_0(\pi)$, where
$\varphi_0(p)=\max\{p_1,\ldots,p_N,c\}$.
For any $p\in\Delta_f$ and any $i$, condition 1) requires
\begin{equation}
  \label{eq:zeta}
  \forall j\neq i,\quad
  p_j\geq\zeta\equiv
  \frac{c\alpha}
  {(1-c)(1-\alpha)(N-1)+c\alpha}
  \quad\Longrightarrow\quad
  p_i\leq1-(N-1)\zeta,
\end{equation}
while condition 2) requires
\[
  \forall j\neq i,\quad
  p_j\geq
  \frac{\alpha}{(1-\alpha)(N-1)}p_i
  \quad\Longrightarrow\quad
  p_i\leq1-\alpha.
\]
Therefore, $\max_{p\in\Delta_f}\varphi_0(p) \leq
\min\{1-(N-1)\zeta,1-\alpha\}$,
where we also use $\varphi_0(p)\geq c$.

Let $\underline c$ be defined as in
Proposition~\ref{prop:safe}, and let $\bar c$ be as in the
statement of this lemma. It can be verified that $\frac1N<\underline c<\bar
c<1-\alpha$. Moreover,
\[
\begin{aligned}
  1-\alpha\leq1-(N-1)\zeta
  &\iff c\leq\underline c,\\
  c<1-(N-1)\zeta<1-\alpha
  &\iff \underline c<c<\bar c,\\
  1-(N-1)\zeta\leq c<1-\alpha
  &\iff \bar c\leq c<1-\alpha.
\end{aligned}
\]
Consequently,
\[
  \max_{p\in\Delta_f}\varphi_0(p)
  \leq
  \begin{cases}
    1-\alpha, & c\leq\underline c,\\
    1-(N-1)\zeta, & \underline c<c<\bar c,\\
    c, & \bar c\leq c<1-\alpha.
  \end{cases}
\]

We show that these bounds are attainable. When
$c\leq\underline c$, for any $i$, let $p^i$ satisfy
$p^i_i=1-\alpha$ and $p^i_j=\frac{\alpha}{N-1}$ for
$j\neq i$. Then $p^i\in\Delta_f$ and
$\varphi_0(p^i)=1-\alpha$. Since
$\pi=\frac1N\sum_i p^i$, we obtain $\cav_{\Delta_f}\varphi_0(\pi)=1-\alpha$.
When $\underline c<c<\bar c$, for any $i$, let $q^i$ be
defined by
\begin{equation}
  \label{eq:vubarp}
  q^i_i=1-(N-1)\zeta,\qquad
  q^i_j=\zeta,\quad\forall j\neq i.
\end{equation}
Then $q^i\in\Delta_f$ and
$\varphi_0(q^i)=1-(N-1)\zeta$. Since
$\pi=\frac1N\sum_i q^i$, we obtain $\cav_{\Delta_f}\varphi_0(\pi)
=1-(N-1)\zeta$.
Finally, when $\bar c\leq c<1-\alpha$, we have
$\varphi_0(\pi)=c$. Hence
$\cav_{\Delta_f}\varphi_0(\pi)=c$.
Combining these observations gives
\[
  \underline v=
  \begin{cases}
    1-\alpha, & c\leq\underline c,\\
    1-(N-1)\zeta, & \underline c<c<\bar c,\\
    c, & \bar c\leq c<1-\alpha.
  \end{cases}
\]

Next, we calculate $\vhigh$. Recall that $u_\rho=\varphi_\rho(\pi)=1-\alpha$.
Hence, when $c\leq\underline c$, we have $\underline v=\overline v=u_\rho$.  We
therefore consider $c>\underline c$.
For $a\in\{1,\ldots,N\}$, let
\[
  \Delta_a\equiv
  \left\{p\in\Delta(\Theta)\,\middle|\,
  \begin{array}{ll}
    1)&
    p_a\frac{\alpha}{N-1}
    \geq p_i(1-\alpha),\quad\forall i\neq a,\\[5pt]
    2)&
    \frac{p_a\frac{\alpha}{N-1}}
    {p_a\frac{\alpha}{N-1}
    +p_i(1-\alpha)
    +\sum_{j\neq a,i}p_j\frac{\alpha}{N-1}}
    \geq c,\quad\forall i\neq a.
  \end{array}
  \right\}
\]
be the set of beliefs at which it is optimal for the DM to
choose action $a$ regardless of her private signal.
Condition 1) requires $p_a\geq1-\alpha$, while condition 2)
requires
\[
  p_a\geq
  \frac{c(1-\frac{\alpha}{N-1})}
  {c(1-\frac{\alpha}{N-1})+\alpha(1-c)}.
\]
Since $c>\underline c$, the latter lower bound is higher
than the former. Therefore,
\[
  \min_{p\in\Delta_a}\varphi_0(p)
  \geq
  \frac{c(1-\frac{\alpha}{N-1})}
  {c(1-\frac{\alpha}{N-1})+\alpha(1-c)}.
\]
This lower bound is attained by $p^a$ defined as
\begin{equation}
  \label{eq:vbarp}
  p^a_a=
  \frac{c(1-\frac{\alpha}{N-1})}
  {c(1-\frac{\alpha}{N-1})+\alpha(1-c)},
  \qquad
  p^a_i=\frac{1-p^a_a}{N-1},
  \quad\forall i\neq a.
\end{equation}

Notice that there is no belief $p$ at which it is optimal
for the DM to take action $0$ regardless of her private
signal. Indeed, there must exist some $i$ such that
$p_i\geq\frac1N$, which implies that after observing
$s=i$, it is optimal for the DM to choose action $i$
rather than action $0$. Therefore,
$H=\bigcup_{a=1}^N\Delta_a$.
Since $\pi=\frac1N\sum_a p^a$, we obtain
\[
  \overline v=
  \frac{c(1-\frac{\alpha}{N-1})}
  {c(1-\frac{\alpha}{N-1})+\alpha(1-c)}.
\]
Combining this expression with the case
$c\leq\underline c$ gives
\[
  \overline v=
  \begin{cases}
    1-\alpha, & c\leq\underline c,\\[5pt]
    \frac{c(1-\frac{\alpha}{N-1})}
    {c(1-\frac{\alpha}{N-1})+\alpha(1-c)},
    & c>\underline c,
  \end{cases}
\]
as desired.\qedhere
\end{proof}

\begin{proof}[Proof of Proposition \ref{prop:safe}]
By Proposition \ref{prop:comp-sub}, AI is complementary if and only if
$\underline v<\overline v$. By Lemma \ref{lem:safe-thresholds},
the two thresholds coincide at $1-\alpha$ when
$c\leq\underline c$, and at $c$ when $c\geq1-\alpha$.
For $\underline c<c<1-\alpha$, we have
$\underline v<\overline v$. Therefore, AI is complementary
if and only if $\underline c<c<1-\alpha$.
\end{proof}

\begin{lemma}[Optimal strategies when $\underline{c} < c < \overline{c}$]
\label{lem:safe-intermediate}
Suppose $\underline c<c<\bar c$.  Let $\lambda\equiv \frac{\overline v-(1-\alpha)}{\overline v-\underline v}$. For any
$\ubar u\in(\underline v,\overline v)$, a strategy $d^*$
is optimal if and only if it takes the following form:
\[
  d^*(a,s)=
  \begin{cases}
    \delta_a, & a=s\in\{1,\ldots,N\},\\
    \delta_0, & a\in\{1,\ldots,N\},\ s\neq a,\\
    \nu^s, & a=0,
  \end{cases}
\]
where the lotteries $\nu^s\in\Delta(A)$ satisfy $
  \sum_s\rho(s\mid\theta)
  \bigl(\nu^s(\theta)+c\nu^s(0)\bigr)
  \geq
  \left(1-\frac{\alpha}{N-1}\right)c+\lambda c$ for every $\theta$.
In particular, the strategy
\[
  d^*(a,s)=
  \begin{cases}
    \delta_a, & a=s\in\{1,\ldots,N\},\\
    \delta_0, & a\in\{1,\ldots,N\},\ s\neq a,\\
    \delta_s, & a=0
  \end{cases}
\]
is optimal.
\end{lemma}

\begin{proof}[Proof of \cref{lem:safe-intermediate}]
For every $\theta$, set $\kappa(\theta)= \left(1-\frac{\alpha}{N-1}\right)c$.

We first establish sufficiency. Consider a strategy of the
form specified in the lemma. Its induced payoff vectors satisfy
\[
  w^a(\theta)=
  \begin{cases}
    1-\alpha+\alpha c, & a=\theta,\\
    \left(1-\frac{\alpha}{N-1}\right)c,
       & a\neq\theta,
  \end{cases}
  \qquad a\in\{1,\ldots,N\},
\]
and $w^0(\theta)= \sum_s\rho(s\mid\theta) \bigl(\nu^s(\theta)+c\nu^s(0)\bigr)$.
By the definition of $\lambda$ and the threshold formulas,
we have $ w^a=\kappa+\lambda u^a, \qquad a\in\{1,\ldots,N\}$,
The condition imposed on $(\nu^s)_s$ ensures that $w^0\geq\kappa+\lambda
c\mathbf 1$.
Consequently, $w^a\geq\kappa+\lambda u^a$ for every
recommendation $a\in A$. Thus, $d^*$ is an affine hedge
with baseline $\kappa$ and reliance $\lambda$. By
\cref{lem:detailfree}, it guarantees $\pi\cdot\kappa+\lambda\ubar u$.

We next show that this guarantee is tight. Let
$\beta\in(0,1)$ satisfy $(1-\beta)\underline v+\beta\overline v=\ubar u$.
Consider the Bayes-plausible distribution $ \mu^*= \frac1N\sum_{a=1}^N
\bigl[(1-\beta)\delta_{q^a} +\beta\delta_{p^a}\bigr]$,
where $q^a$ and $p^a$ are defined in
\eqref{eq:vubarp} and \eqref{eq:vbarp}, respectively.
Since
$\frac1N\sum_a q^a=\frac1N\sum_a p^a=\pi$,
the distribution $\mu^*$ is Bayes plausible.
The corresponding recommendation rule is
\[
  r^*(a\mid\theta)=
  \begin{cases}
    (1-\beta)q^a(\theta)+\beta p^a(\theta),
       &a\in\{1,\ldots,N\},\\
    0, &a=0.
  \end{cases}
\]
Its obedience payoff is $(1-\beta)\underline v+\beta\overline v=\ubar u$,
so it satisfies the AI's guarantee.
At both $q^a$ and $p^a$, the strategy specified in the
lemma is a best response: it follows the AI when the
private signal agrees with its recommendation and chooses
the safe action when they disagree. Hence $r^*$ holds the
DM to $(1-\beta)(1-\alpha)+\beta\overline v =\pi\cdot\kappa+\lambda\ubar u$.
It follows that the affine-hedge guarantee is tight, and
the proposed strategy is optimal.

For necessity, consider any optimal strategy. Since $r^*$
is least favorable, every optimal strategy must be a best
response to $r^*$. Moreover, by complementary slackness,
it must clear an optimal affine hedge $(\kappa',\lambda')$
with equality wherever $r^*(a\mid\theta)>0$.
For every recommendation $a$, the posterior
induced by $r^*$ lies strictly between $q^a$ and $p^a$.
At these intermediate posteriors, the unique best response
is to choose $a$ when $s=a$ and the safe action when
$s\neq a$. Since $r^*(a\mid\theta)>0$ for every
$a\in\{1,\ldots,N\}$ and every $\theta$, this pins down
the payoff vector $w^a$ for every category recommendation.
The resulting equalities imply $ \kappa'=\kappa$ and $\lambda'=\lambda$.
The remaining payoff constraints, corresponding to the
safe recommendation $a=0$, are precisely
\[
  \sum_s\rho(s\mid\theta)
  \bigl(\nu^s(\theta)+c\nu^s(0)\bigr)
  \geq
  \left(1-\frac{\alpha}{N-1}\right)c+\lambda c,
  \qquad\forall\theta.
\]
This establishes the necessity and completes the proof.
\end{proof}

\begin{lemma}[Optimal strategy when $\overline{c} \leq c < 1 - \alpha$]
\label{lem:safe-strong}
Suppose $\bar c\leq c<1-\alpha$. Let $\lambda= \frac{\overline
v-(1-\alpha)}{\overline v-c}$. For any $\ubar u\in(\underline v,\overline v)$,
the following strategy is uniquely optimal:
\[
  d^*(a,s)=
  \begin{cases}
    \delta_a, & a=s\in\{1,\ldots,N\},\\
    t\delta_a+(1-t)\delta_0,
       & a\in\{1,\ldots,N\},\ s\neq a,\\
    \delta_s, & a=0,
  \end{cases}
\]
where $t \in [0, 1)$ is uniquely determined by
\begin{equation}
  \label{eq:AIindifference}
  1-\alpha-\lambda c
  =
  1-\alpha+\alpha\bigl(t+(1-t)c\bigr)-\lambda
  =
  \left(1-\frac{\alpha}{N-1}\right)(1-t)c.
\end{equation}
\end{lemma}

\begin{proof}[Proof of \cref{lem:safe-strong}]
Define $\kappa(\theta)=1-\alpha-\lambda c$ for every $\theta\in\Theta$.
We first establish optimality. Under the proposed strategy,
the induced payoff vectors are, for $a \in \{1, \ldots, N\}$,
\[
  w^a(\theta)=
  \begin{cases}
    1-\alpha+\alpha(t+(1-t)c),
       &a=\theta,\\[3pt]
    \left(1-\frac{\alpha}{N-1}\right)(1-t)c,
       &a\neq\theta,
  \end{cases}
\]
and $w^0(\theta)=1-\alpha$ for all $\theta$.
By \eqref{eq:AIindifference}, these payoff vectors satisfy $w^a=\kappa+\lambda
u^a$ for all $a \in A$, where $u^0=c\mathbf 1$. Thus, $d^*$ is an affine hedge
with baseline $\kappa$ and reliance $\lambda$. By
\cref{lem:detailfree}, it guarantees $\pi\cdot\kappa+\lambda\ubar u
=1-\alpha-\lambda c+\lambda\ubar u$.

We next show that this guarantee is tight. Let
$\beta\in(0,1)$ satisfy $ (1-\beta)c+\beta\overline v=\ubar u$.
Consider the Bayes-plausible distribution $\mu^*=(1-\beta)\delta_\pi+
\frac{\beta}{N}\sum_{a=1}^N\delta_{p^a}$,
where $p^a$ is defined in \eqref{eq:vbarp}. Since
$\frac1N\sum_a p^a=\pi$, the distribution $\mu^*$
is Bayes plausible. The corresponding recommendation rule is
\[
  r^*(a\mid\theta)=
  \begin{cases}
    \beta p^a(\theta),&a\in\{1,\ldots,N\},\\
    1-\beta,&a=0.
  \end{cases}
\]
Its obedience payoff is $(1-\beta)c+\beta\overline v=\ubar u$,
so it satisfies the AI's guarantee.

At the posterior $\pi$, the DM uniquely chooses her
private-signal nomination, since $1-\alpha>c$.
At the posterior $p^a$, she chooses $a$ when $s=a$
and is indifferent between $a$ and the safe action when
$s\neq a$. Therefore, the proposed strategy is a best
response at every posterior in the support of $\mu^*$.
Its expected payoff against $r^*$ is $(1-\beta)(1-\alpha)+\beta\overline v
=1-\alpha-\lambda c+\lambda\ubar u$,
where we use
$\lambda=(\overline v-(1-\alpha))/(\overline v-c)$.
Thus, the affine-hedge guarantee is tight, and $d^*$
is optimal.

We now establish uniqueness. Since $r^*$ is least favorable,
every optimal strategy must be a best response to $r^*$.
Moreover, by complementary slackness, it must clear an
optimal affine hedge $(\tilde{\kappa},\tilde{\lambda})$ with equality
wherever $r^*(a\mid\theta)>0$.
Because $r^*(0\mid\theta)>0$ for every $\theta$, the
posterior following recommendation $0$ is $\pi$.
The DM uniquely follows her private signal at $\pi$.
Consequently, for any optimal strategy, $w^0(\theta)=1-\alpha
=\tilde{\kappa}(\theta)+\tilde{\lambda}c$ for every $\theta$.
Hence $\tilde{\kappa}(\theta)=1-\alpha-\tilde{\lambda}c$ for every $\theta$.

Now fix a recommendation $a$. Since
$r^*(a\mid\theta)>0$ for every $\theta$, complementary
slackness requires equality in every state for this
recommendation. At the posterior $p^a$, the DM uniquely
chooses $a$ when $s=a$. When $s\neq a$, she can only
randomize between $a$ and the safe action, since these
are the only optimal actions.

Let $z_{a,s}$ denote the probability of choosing the safe
action when the recommendation is $a$ and the private
signal is $s\neq a$. For every $\theta\neq a$, the
payoff equality gives
\[
  c\left[
    \frac{\alpha}{N-1}
       \sum_{s\neq a,\theta}z_{a,s}
    +(1-\alpha)z_{a,\theta}
  \right]
  =\tilde{\kappa}(\theta).
\]
Writing $Z_a=\sum_{s\neq a}z_{a,s}$, this becomes
\[
  c\left[
    \frac{\alpha}{N-1}Z_a
    +\left(1-\alpha-\frac{\alpha}{N-1}\right)
       z_{a,\theta}
  \right]
  =\tilde{\kappa}(\theta).
\]
Since $1-\alpha-\frac{\alpha}{N-1}>0$, all
$z_{a,\theta}$ are equal across $\theta\neq a$.
Write their common value as $z_a$.
The off-diagonal equality then reduces to
$c\left(1-\frac{\alpha}{N-1}\right)z_a =1-\alpha-\tilde{\lambda}c$.
Since the right-hand side does not depend on $a$,
$z_a$ must also be independent of $a$. Denote the
common value by $z$. The diagonal equality is $1-\alpha+\alpha(1-z+zc)
=\tilde{\kappa}(a)+\tilde{\lambda} =1-\alpha-\tilde{\lambda}c+\tilde{\lambda}$.
Consequently, every optimal strategy must satisfy
\[
  \begin{aligned}
    1-\alpha-\tilde{\lambda}c
    &=\left(1-\frac{\alpha}{N-1}\right)zc,\\
    1-\alpha-\tilde{\lambda}c+\tilde{\lambda}
    &=1-\alpha+\alpha(1-z+zc).
  \end{aligned}
\]
These two equations uniquely determine $(z,\tilde{\lambda})$.
By \eqref{eq:AIindifference}, their unique solution is
$z=1-t$ and $\tilde{\lambda}=\lambda$. Therefore, every
optimal strategy has the stated form, establishing
uniqueness.
\end{proof}

\end{document}